\documentclass[12pt]{amsart}
\usepackage[T1]{fontenc}
\usepackage[utf8]{inputenc}
\usepackage{stix}
\usepackage[a4paper,hmargin=2cm,top=2.4cm,bottom=2.2cm]{geometry}
\usepackage{xcolor}
\usepackage{graphicx}
\usepackage[numbers,sort&compress]{natbib}
\usepackage[colorlinks=true,linkcolor=blue!50!black,citecolor=blue!50!black,urlcolor=blue!50!black]{hyperref}
\hypersetup{hypertexnames=false}
\allowdisplaybreaks[1]

\newtheorem{theorem}{Theorem}[section]
\newtheorem{definition}{Definition}[section]
\newtheorem{proposition}{Proposition}[section]
\newtheorem{remark}{Remark}[section]
\newtheorem{corollary}{Corollary}[section]
\newtheorem{lemma}{Lemma}[section]
\def\nn{\nonumber}
\newcommand{\fq}{\mathfrak{q}}
\newcommand{\pn}[1]{[#1]_{\mathcal{R}(p,q)}}
\newcommand{\pf}[1]{[#1]!_{\mathcal{R}(p,q)}}

\newcommand{\BR}{\mathfrak{B}_{\mathcal{R}(p,q)}}
\newcommand{\BB}{\mathcal{B}_{\mathcal{R}(p,q)}}

\newcommand{\Kq}{K_{\mathfrak{q}}}
\newcommand{\Hphi}{\textnormal{(H}_{\phi}\textnormal{)}}
\newcommand{\Pch}[2]{\big(#1\big)_{#2}}

\newcommand{\EE}{\mathbb{E}}
\newcommand{\PP}{\mathbb{P}}

\newcommand{\ZF}[2]{Z^{\mathrm{F}}_{#1}(#2)}

\newcommand{\Hgauge}{\textnormal{(H}^{c}_{\phi}\textnormal{)}}
\newcommand{\qbin}[2]{\bigg[\begin{array}{c} #1 \\ #2\end{array}\bigg]_{\fq}}
\newcommand{\Rbin}[2]{\bigg[\begin{array}{c} #1 \\ #2\end{array}\bigg]_{\mathcal{R}(p,q)}}
\newcommand{\qbins}[2]{\big[\begin{smallmatrix} #1 \\ #2\end{smallmatrix}\big]_{\fq}}
\newcommand{\Rbins}[2]{\big[\begin{smallmatrix} #1 \\ #2\end{smallmatrix}\big]_{\mathcal{R}(p,q)}}
\newcommand{\ket}[1]{|#1\rangle}
\newcommand{\bra}[1]{\langle#1|}
\newcommand{\braket}[2]{\langle#1|#2\rangle}
\newcommand{\DS}[2]{\ket{D_{#1,#2}}}
\newcommand{\DB}[2]{\bra{D_{#1,#2}}}
\newcommand{\sn}{\mathsf{n}}
\newcommand{\sip}{\mathsf{s}^{+}}
\newcommand{\sidn}{\mathsf{s}^{-}}
\newcommand{\sx}{\sigma^{x}}
\newcommand{\sy}{\sigma^{y}}
\newcommand{\sz}{\sigma^{z}}
\newcommand{\SN}{\mathsf{N}}
\newcommand{\SP}{\mathsf{S}_{+}}
\newcommand{\SM}{\mathsf{S}_{-}}
\newcommand{\SPM}{\mathsf{S}_{\pm}}
\newcommand{\ww}{\mathsf{w}}
\newcommand{\KK}{\mathcal{K}}
\newcommand{\QQ}{\mathcal{Q}}
\newcommand{\SW}{S_{\mathrm{W}}}

\newcommand{\SR}{S_{\mathcal{R}(p,q)}}

\newcommand{\qhyp}[5]{{}_{#1}\phi_{#2}\left(\begin{matrix}#3\\ #4\end{matrix}\,\middle|\,\fq;\,#5\right)}

\newcommand{\Rhyp}[5]{{}_{#1}F_{#2}^{\mathcal{R}(p,q)}\left(\begin{matrix}#3\\ #4\end{matrix}\,\middle|\,#5\right)}

\makeatletter
\@namedef{subjclassname@2020}{\textup{2020} Mathematics Subject Classification}
\makeatother

\begin{document}
\everymath{\displaystyle}

\title[Deformed coherent states and Dicke chain]{$\mathcal{R}(p,q)-$deformed coherent states and Dicke hypergeometric chain of spin $\left(\frac{1}{2}\right)$: matrix representation of the quantum optical density operator, reproducing kernel and quantum entanglement}

\author{Kawèyim Lankpetre}
\address{Laboratoire de Physique des Matériaux et des Composants à Semi-conducteurs (LPMCS), Department of Physics, Faculty of Sciences, University of Lomé, 01 B.P. 1515, Lomé 01, Togo}
\email{lankpetre.kaweyim.myhal@gmail.com}

\author{Isiaka Aremua}
\address{Laboratoire de Physique des Matériaux et des Composants à Semi-conducteurs (LPMCS), Department of Physics, Faculty of Sciences, University of Lomé, 01 B.P. 1515, Lomé 01, Togo}
\address{International Chair of Mathematical Physics and Applications (ICMPA-UNESCO Chair), University of Abomey-Calavi, 072 B.P. 50, Cotonou, Republic of Benin}
\email{claudisak@gmail.com}

\author{Joseph Désiré Bukweli Kyemba}
\address{International Chair of Mathematical Physics and Applications (ICMPA-UNESCO Chair), University of Abomey-Calavi, 072 B.P. 50, Cotonou, Republic of Benin}
\address{Department of Mathematics, Statistics and Computer Science, Faculty of Sciences and Technology, University of Kinshasa, Kinshasa, Democratic Republic of the Congo}
\email{desire.bukweli@unikin.ac.cd}


\begin{abstract}
Our previous studies associated with the $\mathcal{R}(p,q)-$deformed beta functions a Fermi gas with random fugacity. In this article, we realize this gas by a chain of spins $\left(\frac{1}{2}\right)$. At fixed particle number, it is the measurement of a deformed Dicke state, a ground state of an anisotropic chain. We then construct the coherent states of this chain and the density operators derived from them. The beta law of the second kind supplies a positive measure that resolves the identity, and the multiplet becomes a Hilbert space with an explicit reproducing kernel. We introduce the two-point density operator $\rho_{n}(z,z')$, normalized by this kernel: it is an oblique projector of trace one, whose symbols are those of a gas with complex fugacity $\bar{z}'z$. Every density operator is deduced from it by a double deformed derivative, or by an average whose marginals are the Husimi function. The kernel is a ${}_{1}\phi_{0}$ series, the density function a ${}_{3}\phi_{2}$ series, the purity a ${}_{4}\phi_{3}$ series, and the limit of an infinite chain brings out a deformed Bessel function. Two spins are entangled if and only if their occupations have strictly negative covariance, and a mixture of Dicke states is separable if and only if two Hankel matrices are positive. The superposition of two distinct coherent states is always entangled, and its concurrence is expressed by three values of the kernel. We compute the entanglement, coherence, von Neumann and Wehrl entropies of these states. Finally, we construct their Berezin-Klauder-Toeplitz quantization. The spin operators are there quantized bounded functions, the mean values and dispersions of position and momentum are exact, with a boundary term due to exclusion, and the coherent state becomes an intelligent state in the bosonic limit. The covariant symbols are ${}_{3}\phi_{2}$ series, and the spectrum of the bounded position is described by dual $q-$Krawtchouk polynomials.
\end{abstract}

\maketitle

\section{Introduction}\label{sec:B-intro}

A Dicke state \cite{Dicke1954} distributes a given number of up spins among several sites, without saying which ones. This indeterminacy makes it a resource for precision measurement \cite{PezzeSmerziOberthalerSchmiedTreutlein2018}, and it is now understood that entanglement informs us about the structure of many-body systems \cite{AmicoFazioOsterlohVedral2008, HorodeckiQE2009}. Few families, however, allow it to be computed completely for a chain of arbitrary length at nonzero temperature. The Fermi gas with random fugacity of \cite{PA} supplies such a family. A fermionic level has only two states. The sequence of levels is therefore a chain of spins $\left(\frac{1}{2}\right)$, and the weight $\fq^{\sum_{i}ie_{i}}$ of a configuration is, up to a constant, the squared amplitude in a representation of the deformed algebra $\mathfrak{su}(2)$, the symmetry of the XXZ chain with boundary fields \cite{PasquierSaleur1990}. Fermi-Dirac statistics at fixed particle number can thus be read off a pure quantum state, a deformed Dicke state.

To study these states, one needs product states that span the multiplet. These are the coherent states. Perelomov attached them to a Lie group \cite{Perelomov1972}, and Aronszajn's theory \cite{Aronszajn1950} translates their inner products into a reproducing kernel. A coherent state depends on one point $z$, and the projector $\ket{z}\bra{z}$ is the usual density operator. The reproducing kernel, however, depends on two points. In \cite{LankpetreAremuaBukweliAdewi2026}, the density operator of super-coherent states is obtained by the deformed derivative and its density function is evaluated between $z'$ and $z$. We take this idea one step further: with each pair $(z,z')$ we associate an operator $\rho_{n}(z,z')$ of trace one, built with the kernel, whose value on the diagonal is the ordinary operator. It describes a preparation at $z$ followed by a selection at $z'$, as in the theory of weak values \cite{AharonovAlbertVaidman1988}, and it suffices to reconstruct all the others, entangled or not.

A family of coherent states that resolves the identity does more: it turns functions on the plane into operators. Klauder laid down the principle of these continuous representations \cite{Klauder1963}, Berezin drew from them a quantization with its two symbols \cite{Berezin1975}, and the same procedure reads as a compression of multiplication operators, that is, as a theory of Toeplitz operators \cite{AliEnglis2005, Schlichenmaier2010}. In \cite{LankpetreAremuaBukweliAdewi2026}, this Berezin-Klauder-Toeplitz quantization is applied to the bosonic sector of the super-coherent states, with the dispersions of position and momentum and the property of intelligent states \cite{Aragone1974}. For a spin chain, the space is finite-dimensional, and a monomial of too high a degree no longer has a moment. One must then choose the symbols, and measure the effect of the boundary.

Kernels of coherent states are often hypergeometric functions, and the orthogonal polynomials attached to quantum groups are finite basic series \cite{GasperRahman, KoekoekLeskySwarttouw2010}. For the chain studied here, the hierarchy is simple. The kernel is a ${}_{1}\phi_{0}$ series. The density function of the beta mixture adds two parameters in the numerator and two in the denominator, the purity doubles them, and the quantization of a bounded radial symbol changes only one on each side. This form has two advantages: it gives a $\fq-$difference equation for the density function, and it makes the limits readable, among them that of an infinite chain, where the entanglement spectrum has a deformed Bessel function as generating function. The group $\mathrm{Spin}\left(\frac{1}{2}\right)$ has already been brought together with the $\mathcal{R}(\rho,q)-$deformed gamma and beta functions, in a $p-$adic setting, by Hounkonnou, Atta Howard and Kangni \cite{Honkonnou_Kangni_Padic}. Our route is different: it goes through tensor products of $\mathbb{C}^{2}$ and quantum information. On the information side, coherence in the sense of \cite{BaumgratzCramerPlenio2014} and entanglement entropy will be computed from the very laws of the gas.

\subsection*{Problem and contributions}

Two mechanisms correlate the sites of the chain: exclusion, when the particle number is fixed, and ignorance of the fugacity, when it is drawn at random. In the first case the state is pure, in the second it is a mixture. Three questions then arise. The first is to know which of these correlations is entanglement, and how this can be recognized from the classical data of the gas. The second concerns the measure: the delicate step, for a deformed algebra, is to find a positive measure that resolves the identity, and the beta function of the second kind gives it here without further assumption. The third concerns the observables: which operators does this measure associate with functions on the plane, are the spin operators found among them, and what becomes of the uncertainty relation when the chain is finite?

The present article answers these three questions under the hypothesis $\Hphi$, which expresses the deformed numbers by means of two functions $\phi_{1}>\phi_{2}>0$. The main results are the following.
\begin{enumerate}
\item[\textnormal{(a)}] The deformed Dicke states form the spin $\left(\frac{n}{2}\right)$ multiplet and the ground space of a ferromagnetic XXZ chain with anisotropy $\cosh(\beta\delta/2)$ (Theorems~\ref{thm:spin-alg} and~\ref{thm:parent}).
\item[\textnormal{(b)}] The beta law of the second kind with parameters $(1,1)$ resolves the identity (Theorems~\ref{thm:coherent} and~\ref{thm:omega}), and the deformed derivative extracts the density operator from the coherent projector, with beta coefficients (Theorem~\ref{thm:diag-rep}).
\item[\textnormal{(c)}] The kernel and the density operator determine each other (Theorem~\ref{thm:ker-rho}). The operator $\rho_{n}(z,z')$ is an oblique projector (Theorem~\ref{thm:two-point}), its symbols are those of a gas with complex fugacity (Theorem~\ref{thm:weak}), and it generates all density operators (Theorem~\ref{thm:tp-rec}).
\item[\textnormal{(d)}] The kernel, the density function, the traces of powers and the entanglement spectra have explicit hypergeometric representations (Theorems~\ref{thm:hyp-ker}, \ref{thm:hyp-eq} and~\ref{thm:hyp-pur}).
\item[\textnormal{(e)}] The sign of the covariance decides the entanglement of two spins (Theorem~\ref{thm:entangle}). The separable mixtures of Dicke states are exactly the gases with random fugacity, which gives an entanglement threshold (Theorem~\ref{thm:hankel} and Corollary~\ref{cor:threshold}). A superposition of two coherent states is always entangled (Theorem~\ref{thm:cat}).
\item[\textnormal{(f)}] The conditional entropy of the gas is the coherence of the chain (Theorem~\ref{thm:coherence}), and the Husimi function of a Dicke state is a deformed beta law, whence its Wehrl entropy (Theorems~\ref{thm:husimi} and~\ref{thm:wehrl}).
\item[\textnormal{(g)}] The Berezin-Klauder-Toeplitz quantization reaches all operators of the multiplet (Proposition~\ref{prop:bk-prop}). It respects antinormal ordering (Theorem~\ref{thm:bk-z}), and the spin operators are the quantized operators of three bounded functions (Theorem~\ref{thm:bk-spin}).
\item[\textnormal{(h)}] The mean values, the dispersions and the defect in the uncertainty relation are exact for a finite chain (Theorems~\ref{thm:bk-mean} and~\ref{thm:bk-disp}), and the coherent states become intelligent in the bosonic limit (Theorem~\ref{thm:bk-lim}). The Berezin transforms are ${}_{3}\phi_{2}$ series (Theorem~\ref{thm:bk-hyp}), and the spectrum of the bounded position consists of the numbers $\sinh\big((j-\frac n2)\beta\delta\big)/\sinh(\beta\delta/2)$, with $\fq-$Krawtchouk eigenvectors (Theorem~\ref{thm:bk-pos}).
\end{enumerate}

\subsection*{Organization of the article}

Section~\ref{sec:frame} gathers the tools. Section~\ref{sec:spin} establishes the structure of the chain and of its Dicke states. Section~\ref{sec:B-coh} is devoted to the coherent states and the density operator, and Section~\ref{sec:B-ker} to the kernel, the two-point operator and their series. The entanglement of blocks is studied in Section~\ref{sec:B-ent}, and the entropies in Section~\ref{sec:entropy}. Section~\ref{sec:II-gauge} treats the gauged hypothesis and the usual deformations. Section~\ref{sec:bkt} develops the Berezin-Klauder-Toeplitz quantization, with its own gauged form, and Section~\ref{sec:II-concl} concludes.

\begingroup\everymath{\displaystyle}
\section{Tools: numbers, laws and Fermi gas}\label{sec:frame}

\emph{Here we fix the notation and state without proof what we borrow from \cite{PI, PA}. Each borrowed statement carries the reference of the article where it is proved. The vertical representation of hypergeometric series, used throughout the article, is introduced at the end of the first subsection.}

\subsection{Deformed calculus and beta laws}\label{subsec:B-calc}

\begin{definition}[Two-root hypothesis]\label{def:Hphi}
The meromorphic structure function $\mathcal{R}$ \cite{HounkBuk, Mahouton_Kyemba_Rpq_calculs} satisfies $\Hphi$ if $\mathcal{R}(p^{n},q^{n})=(\phi_{1}^{n}-\phi_{2}^{n})/(\phi_{1}-\phi_{2})$ for $n\in\mathbb{N}\cup\{0\}$, where $\phi_{1}=\phi_{1}(p,q)$ and $\phi_{2}=\phi_{2}(p,q)$ are two deformation functions meromorphic in $(p,q)$ like the function $\mathcal{R}(p,q)$ itself, whose values at the pair $(p,q)$ under consideration are real and satisfy $\phi_{1}>\phi_{2}>0$. For $a\in\mathbb{C}$, $r\in\mathbb{N}\cup\{0\}$ and $0\leq k\leq n$, set
\begin{align}
\fq&:=\frac{\phi_{2}}{\phi_{1}},\qquad \pn{a}:=\frac{\phi_{1}^{a}-\phi_{2}^{a}}{\phi_{1}-\phi_{2}},\qquad [a]_{\fq}:=\frac{1-\fq^{a}}{1-\fq},\qquad \pf{n}:=\prod_{j=1}^{n}\pn{j},\label{eq:II-num}\\
\Pch{\pn{a}}{r}&:=\prod_{i=0}^{r-1}\pn{a+i},\qquad [a]_{r,\mathcal{R}(p,q)}:=\prod_{i=0}^{r-1}\pn{a-i},\nn\\
[a]_{r,\fq}&:=\prod_{i=0}^{r-1}[a-i]_{\fq},\qquad (1\oplus b)^{n}_{\mathcal{R}(p,q)}:=\prod_{k=0}^{n-1}(\phi_{1}^{k}+\phi_{2}^{k}b),\label{eq:II-pow}\\
\Rbin{n}{k}&:=\frac{\pf{n}}{\pf{k}\,\pf{n-k}},\qquad \qbin{n}{k}:=\frac{(\fq;\fq)_{n}}{(\fq;\fq)_{k}\,(\fq;\fq)_{n-k}},\nn
\end{align}
where $(b;\fq)_{n}=\prod_{k=0}^{n-1}(1-b\fq^{k})$, $(b;\fq)_{\infty}=\prod_{k\geq0}(1-b\fq^{k})$ and $(b;\fq)_{-n}=1/(b\fq^{-n};\fq)_{n}$. The gap $\beta\delta=\log(1/\fq)$ is the excitation energy between two neighbouring levels, in units of temperature. The deformed derivative is the operator \cite{HounkBuk, Mahouton_Kyemba_Rpq_calculs}
\begin{align*}
\partial_{\mathcal{R}(p,q)}&:=\partial_{p,q}\,\frac{p-q}{P-Q}\,\mathcal{R}(P,Q)=\frac{p-q}{p^{P}-q^{Q}}\,\mathcal{R}\big(p^{P},q^{Q}\big)\,\partial_{p,q},\qquad
\partial_{p,q}f(t):=\frac{f(pt)-f(qt)}{(p-q)\,t},
\end{align*}
where $P$ and $Q$ denote here the dilations $Pf(t)=f(pt)$ and $Qf(t)=f(qt)$, with $p^{P}:=pP$ and $q^{Q}:=qQ$. It maps $t^{k}$ to $\mathcal{R}(p^{k},q^{k})\,t^{k-1}$ and annihilates constants. Under $\Hphi$, it reads
\begin{align}
\partial_{\mathcal{R}(p,q)}f(t)&=\frac{f(\phi_{1}t)-f(\phi_{2}t)}{(\phi_{1}-\phi_{2})\,t},\qquad \partial_{\mathcal{R}(p,q)}\,t^{k}=\pn{k}\,t^{k-1},\label{eq:def-deriv}
\end{align}
a formula which serves as the definition for every function $f$ defined at $\phi_{1}t$ and $\phi_{2}t$.
\end{definition}

\begin{lemma}[{Deformed numbers and powers \cite{PA}}]\label{lem:powers}
Suppose $\Hphi$, $a,b\in\mathbb{C}$, $n,r\in\mathbb{N}\cup\{0\}$ and $0\leq k\leq n$. Then
\begin{align}
\pn{a+b}&=\phi_{1}^{b}\,\pn{a}+\phi_{2}^{a}\,\pn{b},\nn\\
(1\oplus b)^{n}_{\mathcal{R}(p,q)}&=\phi_{1}^{\binom{n}{2}}(-b;\fq)_{n}=\sum_{k=0}^{n}\phi_{1}^{\binom{n-k}{2}}\phi_{2}^{\binom{k}{2}}\,\Rbin{n}{k}\,b^{k},\label{eq:B-add}\\
\Pch{\pn{a}}{r}&=\phi_{1}^{r(a-1)+\binom{r}{2}}\,\frac{(\fq^{a};\fq)_{r}}{(1-\fq)^{r}},\qquad
\Rbin{n}{k}=\phi_{1}^{k(n-k)}\,\qbin{n}{k} .\label{eq:conv-binom}
\end{align}
\end{lemma}

The deformed beta functions of the first and second kind $\BR$ and $\BB$ are those of \cite{PI}. We use only their shift rules and the theta quotient attached to the second.

\begin{proposition}[{Shift rules \cite{PA}}]\label{prop:II-beta}
Suppose $\Hphi$, $x,y>0$, $k,u\in\mathbb{N}\cup\{0\}$ and $z\in\mathbb{R}$. Then
\begin{align}
\frac{\BR(x+k,y+u)}{\BR(x,y)}&=\phi_{1}^{\,k(y-1)+u(x+y)+ku+\frac{u(u-3)}{2}}\,\frac{\Pch{\pn{x}}{k}\,\Pch{\pn{y}}{u}}{\Pch{\pn{x+y}}{k+u}},\label{eq:moments1}\\
\frac{\BB(x+k,y+u)}{\BB(x,y)}&=\phi_{1}^{-k-uy-\frac{u(u-1)}{2}}\,\phi_{2}^{-kx-\frac{k(k-1)}{2}}\,\frac{\Pch{\pn{x}}{k}\,\Pch{\pn{y}}{u}}{\Pch{\pn{x+y}}{k+u}},\label{eq:II-shift2}\\
\Kq(z)&:=\frac{(-\fq^{z},-\fq^{1-z};\fq)_{\infty}}{(-1,-\fq;\fq)_{\infty}},\qquad \Kq(z+k)=\fq^{-kz-\binom{k}{2}}\,\Kq(z) .\label{eq:II-K}
\end{align}
\end{proposition}

The two deformed beta laws $\mu^{(1)}_{x,y}$ and $\mu^{(2)}_{x,y}$ are described by two integer indices $J=J_{x,y}\geq0$ and $L=L_{x,y}\in\mathbb{Z}$. The variables $T=\fq^{J}/\phi_{1}$ and $T'=\fq^{L}/\phi_{1}$ have laws $\mu^{(1)}_{x,y}$ and $\mu^{(2)}_{x,y}$, and $\EE[T^{r}]=\BR(x+r,y)/\BR(x,y)$. The first carries the fugacity $w=\fq^{y+J}=\phi_{2}^{y}\phi_{1}^{1-y}T$, the second the fugacity $\zeta=\zeta(T')=\fq^{x+y+L}$.

\begin{theorem}[{Indices and P\'olya law \cite{PA}}]\label{thm:polya}
Suppose $\Hphi$, $x,y>0$, $n\in\mathbb{N}$, $0\leq k\leq n$, $j\in\mathbb{N}\cup\{0\}$, $l\in\mathbb{Z}$, $-x<u<y$, $0\leq w\leq1$ and $\zeta\geq0$. Then
\begin{align}
\PP(J_{x,y}=j)&=\frac{(\fq^{x};\fq)_{\infty}}{(\fq^{x+y};\fq)_{\infty}}\,\frac{(\fq^{y};\fq)_{j}}{(\fq;\fq)_{j}}\,\fq^{jx},\qquad
\PP(L_{x,y}=l)=\frac{1}{\psi_{x,y}}\,\frac{(-1;\fq)_{l}}{(-\fq^{x+y};\fq)_{l}}\,\fq^{lx},\label{eq:J-law-q}\\
\EE\big[\fq^{uL}\big]&=\frac{\Kq(x+u)}{\Kq(x)}\,\frac{(\fq^{x},\fq^{y};\fq)_{\infty}}{(\fq^{x+u},\fq^{y-u};\fq)_{\infty}},\label{eq:L-mellin}\\
b^{(1)}_{n,w}(k)&:=\qbin{n}{k}\,w^{k}\,(w;\fq)_{n-k},\qquad
b^{(2)}_{n,\zeta}(k):=\qbin{n}{k}\,\frac{\fq^{\binom{k}{2}}\zeta^{k}}{(-\zeta;\fq)_{n}}=\Rbin{n}{k}\,\frac{\phi_{1}^{\binom{n-k}{2}}\phi_{2}^{\binom{k}{2}}\zeta^{k}}{(1\oplus\zeta)^{n}_{\mathcal{R}(p,q)}},\label{eq:bin2}\\
\pi_{n;x,y}(k)&:=\qbin{n}{k}\,\fq^{yk}\,\frac{(\fq^{x};\fq)_{k}\,(\fq^{y};\fq)_{n-k}}{(\fq^{x+y};\fq)_{n}}
=\EE\big[b^{(1)}_{n,\fq^{y+J}}(k)\big]=\EE\big[b^{(2)}_{n,\fq^{x+y+L}}(k)\big],\label{eq:polya-q}
\end{align}
where $\psi_{x,y}>0$ is the normalization constant.
\end{theorem}

\emph{Vertical representation.} Hypergeometric series occur in \cite{PI, PA}. We denote them with a vertical bar before the variable; for $r\in\mathbb{N}\cup\{0\}$, $r'\in\mathbb{N}\cup\{0\}$ in the first line and $r\in\mathbb{N}$ in the second,
\begin{align}
\qhyp{r}{r'}{\alpha_{1},\ldots,\alpha_{r}}{\gamma_{1},\ldots,\gamma_{r'}}{w}&:=\sum_{k\geq0}\frac{(\alpha_{1};\fq)_{k}\cdots(\alpha_{r};\fq)_{k}}{(\gamma_{1};\fq)_{k}\cdots(\gamma_{r'};\fq)_{k}}\,\Big((-1)^{k}\fq^{\binom{k}{2}}\Big)^{1+r'-r}\,\frac{w^{k}}{(\fq;\fq)_{k}},\label{eq:hB-def1}\\
\Rhyp{r}{r-1}{a_{1},\ldots,a_{r}}{c_{1},\ldots,c_{r-1}}{w}&:=\sum_{k\geq0}\frac{\Pch{\pn{a_{1}}}{k}\cdots\Pch{\pn{a_{r}}}{k}}{\Pch{\pn{c_{1}}}{k}\cdots\Pch{\pn{c_{r-1}}}{k}}\,\frac{w^{k}}{\pf{k}}\nn\\
&=\qhyp{r}{r-1}{\fq^{a_{1}},\ldots,\fq^{a_{r}}}{\fq^{c_{1}},\ldots,\fq^{c_{r-1}}}{\phi_{1}^{\,\sum_{i}a_{i}-\sum_{i}c_{i}-1}\,w},\label{eq:hB-conv}
\end{align}
a dash denoting an empty line. The conversion \eqref{eq:hB-conv} is proved in \cite{PA}; the series \eqref{eq:hB-def1} are those of \cite{GasperRahman, KoekoekLeskySwarttouw2010}.

\subsection{Fermi gas with random fugacity}\label{subsec:B-gas}

For $e\in\{0,1\}^{n}$, $\mathrm{inv}(e)$ is the number of pairs $i<i'$ with $e_{i}=0$ and $e_{i'}=1$. If $e\in\{0,1\}^{n}$ has $k$ components equal to $1$ and $ee'$ is the concatenation of $e$ and $e'$, the latter with $k'$ components equal to $1$,
\begin{align}
\mathrm{inv}(ee')&=\mathrm{inv}(e)+\mathrm{inv}(e')+(n-k)\,k',\qquad \sum_{e:\ \sum_{i}e_{i}=k}\fq^{\mathrm{inv}(e)}=\qbin{n}{k} .\label{eq:inv-concat}
\end{align}

\begin{theorem}[{Deformed Fermi gas \cite{PA}}]\label{thm:FD-urn}
Suppose $\Hphi$, $x,y>0$, $n\in\mathbb{N}$, and let $\xi_{0},\xi_{1},\ldots,\xi_{n-1}\in\{0,1\}$ be the occupations of the levels of energy $\mathcal{E}_{i}=\mathcal{E}_{0}+i\delta$, independent given $\zeta=\fq^{x+y+L}$, with $\PP(\xi_{i}=1|\zeta)=\rho_{i}(\zeta):=\zeta\phi_{2}^{i}/(\phi_{1}^{i}+\zeta\phi_{2}^{i})$. Then, for $e\in\{0,1\}^{n}$, $k=\sum_{i}e_{i}$ and $i\neq i'$,
\begin{align}
\PP(\xi=e)&=\fq^{\mathrm{inv}(e)}\,\frac{\pi_{n;x,y}(k)}{\qbins{n}{k}}=\phi_{1}^{(x+k)(n-k)-\mathrm{inv}(e)}\,\phi_{2}^{yk+\mathrm{inv}(e)}\,\frac{\Pch{\pn{x}}{k}\,\Pch{\pn{y}}{n-k}}{\Pch{\pn{x+y}}{n}},\label{eq:FD-config}\\
\PP\big(\xi=e\,\big|\,\textstyle{\sum_{i}\xi_{i}}=k\big)&=\frac{\fq^{\sum_{i}ie_{i}-\binom{k}{2}}}{\qbins{n}{k}}=\frac{\fq^{\mathrm{inv}(e)}}{\qbins{n}{k}},\label{eq:FD-uniform}\\
\ZF{n}{k}&:=\sum_{e:\ \sum_{i}e_{i}=k}\fq^{\sum_{i}ie_{i}}=\fq^{\binom{k}{2}}\,\qbin{n}{k},\label{eq:def-ZF}\\
\PP\big(\xi_{i}=1\,\big|\,\xi_{0},\ldots,\xi_{i-1}\big)&=\phi_{2}^{\,y+i-k_{i}}\,\frac{\pn{x+k_{i}}}{\pn{x+y+i}},\qquad \mathrm{Cov}(\xi_{i},\xi_{i'})>0,\label{eq:FD-cov}
\end{align}
where $k_{n}:=\sum_{i=0}^{n-1}\xi_{i}$, with law $\pi_{n;x,y}$. We write $\mathcal{F}_{n}=\sigma(\xi_{0},\ldots,\xi_{n-1})$.
\end{theorem}

\begin{theorem}[{Conditioning \cite{PA}}]\label{thm:FD-bayes}
Suppose $\Hphi$, $x,y>0$, $n,m\in\mathbb{N}$, $0\leq k\leq n$, $u=n-k$ and $l\in\mathbb{Z}$, then $0\leq k\leq n+m$ and $\max(0,k-m)\leq j\leq\min(n,k)$ for \eqref{eq:retro}. Then
\begin{align}
\PP(L_{x,y}=l\,|\,k_{n}=k)&=\PP\big(L_{x+k,y+n-k}=l\big),\label{eq:FD-posterior}\\
\pi_{n;x,y}(k)&=\phi_{1}^{\,k(1-y)-u(y+k)-\frac{u(u-3)}{2}}\,\phi_{2}^{\,yk}\,\Rbin{n}{k}\,\frac{\BR(x+k,y+u)}{\BR(x,y)}\label{eq:bayes1}\\
&=\phi_{1}^{\,u(x+y)+k+\binom{u}{2}}\,\phi_{2}^{\,k(x+y)+\binom{k}{2}}\,\Rbin{n}{k}\,\frac{\BB(x+k,y+u)}{\BB(x,y)},\label{eq:bayes2}\\
\mathfrak{h}_{n,m;k}(j)&:=\PP(k_{n}=j\,|\,k_{n+m}=k)=\frac{\fq^{(n-j)(k-j)}\,\qbins{n}{j}\,\qbins{m}{k-j}}{\qbins{n+m}{k}}\nn\\
&=\phi_{1}^{\,j(m-k+j)}\,\phi_{2}^{\,(n-j)(k-j)}\,\frac{\Rbins{n}{j}\,\Rbins{m}{k-j}}{\Rbins{n+m}{k}},\label{eq:retro}\\
\mathrm{Var}[k_{n}]&=\sum_{i=0}^{n-1}\EE[\xi_{i}]-\sum_{i=0}^{n-1}\EE\big[\rho_{i}(\zeta)^{2}\big]+\mathrm{Var}\Big[\sum_{i=0}^{n-1}\rho_{i}(\zeta)\Big] .\label{eq:var-superF}
\end{align}
Given $\mathcal{F}_{n}$, with $k_{n}=k$, the occupations of the following levels have the law of the gas with parameters $(x+k,y+n-k)$.
\end{theorem}

\begin{theorem}[{Classical entropies \cite{PA}}]\label{thm:B-ent}
Suppose $\Hphi$, $x,y>0$, $n\in\mathbb{N}$ and $0\leq k\leq n$, and write $h(p):=-p\log p-(1-p)\log(1-p)$, $\iota_{n,k}:=\EE[\mathrm{inv}(\xi)\,|\,k_{n}=k]$, $\varrho(a):=\fq^{a}/(1+\fq^{a})$ and $D(\cdot\|\cdot)$ for the relative entropy, with $x',y'>0$ and $x'+y'=x+y$. Then
\begin{align}
S[\xi\,|\,k_{n}=k]&=\log\qbin{n}{k}+\beta\delta\,\iota_{n,k},\label{eq:cent-F}\\
S[\xi]&=\sum_{i=0}^{n-1}\EE\Big[h\Big(\phi_{2}^{\,y+i-k_{i}}\,\frac{\pn{x+k_{i}}}{\pn{x+y+i}}\Big)\Big],\label{eq:chain-level}\\
D\big(\mu^{(2)}_{x,y}\,\big\|\,\mu^{(2)}_{x',y'}\big)&=\log\frac{\BB(x',y')}{\BB(x,y)}-(x'-x)\,\frac{\partial}{\partial u}\log\BB(x+u,y-u)\Big|_{u=0},\label{eq:breg2}\\
\frac{\fq^{jx+ky+jk}}{(\fq;\fq)_{j}(\fq;\fq)_{k}}&=\frac{\phi_{1}^{\binom{j+1}{2}+\binom{k+1}{2}-jx-ky-jk}\,\phi_{2}^{\,jx+ky+jk}}{(\phi_{1}-\phi_{2})^{j+k}\,\pf{j}\,\pf{k}},\qquad j,k\in\mathbb{N}\cup\{0\} .\label{eq:pair-weight}
\end{align}
\end{theorem}

\section{\texorpdfstring{$\mathcal{R}(p,q)-$}{R(p,q)-}deformed Dicke states and spin \texorpdfstring{$\left(\frac{1}{2}\right)$}{(1/2)} chain}\label{sec:spin}

\emph{A fermionic level is empty or occupied: it is a spin $\left(\frac{1}{2}\right)$. We realize the deformed Fermi gas by a chain of $n$ spins $\left(\frac{1}{2}\right)$. The conditional law \eqref{eq:FD-uniform} becomes the squared amplitude of a deformed Dicke state, and the quantum symmetry is that of the deformed algebra $\mathfrak{su}(2)$. The coherent states and the entanglement of this chain are studied in the following sections.}

\subsection{Deformed Dicke states and quantum symmetry}\label{subsec:spin-alg}

Let $\mathfrak{H}_{n}=(\mathbb{C}^{2})^{\otimes n}$, with sites numbered from $0$ to $n-1$. The basis of $\mathbb{C}^{2}$ is $\ket{0}$ (spin down, empty level), $\ket{1}$ (spin up, occupied level), and $\ket{e}=\ket{e_{0}}\otimes\ket{e_{1}}\otimes\cdots\otimes\ket{e_{n-1}}$ for $e\in\{0,1\}^{n}$. Let $\sn_{i}$ be the projector onto $\ket{1}$ at site $i$, $\sip_{i}$ and $\sidn_{i}$ the raising and lowering operators ($\sip\ket{0}=\ket{1}$, $\sidn\ket{1}=\ket{0}$), $\sz_{i}=2\sn_{i}-1$, $\sx_{i}=\sip_{i}+\sidn_{i}$, $\sy_{i}=-\mathrm{i}(\sip_{i}-\sidn_{i})$ and $\SN=\sum_{i=0}^{n-1}\sn_{i}$; the total spin component is $\SN-\frac{n}{2}$.

\begin{definition}[Deformed Dicke states and spin operators]\label{def:dicke}
Suppose $\Hphi$, $n\in\mathbb{N}$ and $0\leq k\leq n$. The deformed Dicke state with $k$ up spins and the deformed spin operators are
\begin{align}
\DS{n}{k}&:=\qbin{n}{k}^{-1/2}\sum_{e:\ \sum_{i}e_{i}=k}\fq^{\frac{\mathrm{inv}(e)}{2}}\,\ket{e}
=\phi_{1}^{\frac{k(n-k)}{2}}\,\Rbin{n}{k}^{-1/2}\sum_{e:\ \sum_{i}e_{i}=k}\Big(\frac{\phi_{2}}{\phi_{1}}\Big)^{\frac{\mathrm{inv}(e)}{2}}\ket{e},\label{eq:def-dicke}\\
\SP&:=\sum_{i=0}^{n-1}\Big(\prod_{l<i}\phi_{1}^{\frac{\sn_{l}}{2}}\phi_{2}^{\frac{1-\sn_{l}}{2}}\Big)\,\sip_{i}\,\Big(\prod_{l>i}\phi_{1}^{\frac{1-\sn_{l}}{2}}\phi_{2}^{\frac{\sn_{l}}{2}}\Big),\qquad \SM:=(\SP)^{*} .\label{eq:def-S}
\end{align}
\end{definition}

For $\phi_{1}=\phi_{2}=1$, formally, one recovers the symmetric Dicke states \cite{Dicke1954} and the total spin. The form of $\SP$, in which each site carries two different factors to its left and to its right, is that of the coproduct of quantum groups \cite{ChaPres, Drinfeld, Jimbo}; realizations by deformed oscillators go back to \cite{Biedenharn1989, ChakrabartiJagannathan, Macfarlane1989}.

\begin{theorem}[Deformed spin algebra and spin $\left(\frac{n}{2}\right)$ multiplet]\label{thm:spin-alg}
Suppose $\Hphi$ and $n\in\mathbb{N}$. Then, on $\mathfrak{H}_{n}$, and for $0\leq k\leq n$,
\begin{align}
[\SN,\SPM]&=\pm\,\SPM,\qquad [\SP,\SM]=(\phi_{1}\phi_{2})^{n-\SN}\,\pn{2\SN-n},\label{eq:su2}\\
\braket{D_{n,k}}{D_{n,k'}}&=\delta_{k,k'},\qquad |\braket{e}{D_{n,k}}|^{2}=\PP(\xi=e\,|\,k_{n}=k),\qquad \textstyle{\sum_{i}e_{i}=k},\label{eq:dicke-law}\\
\SP\,\DS{n}{k}&=\sqrt{\pn{k+1}\,\pn{n-k}}\;\DS{n}{k+1},\label{eq:Splus}\\
\SM\,\DS{n}{k}&=\sqrt{\pn{k}\,\pn{n-k+1}}\;\DS{n}{k-1},\label{eq:Sminus}\\
(\SP)^{k}\,\ket{0\cdots0}&=\sqrt{\frac{\pf{n}\,\pf{k}}{\pf{n-k}}}\;\DS{n}{k} .\label{eq:Spower}
\end{align}
In particular, $\mathfrak{D}_{n}:=\mathrm{Span}(\DS{n}{0},\DS{n}{1},\ldots,\DS{n}{n})$ is stable under $\SP$, $\SM$ and $\SN$, and irreducible: it is the spin $\left(\frac{n}{2}\right)$ multiplet, with $k=\frac{n}{2}+m$, $-\frac{n}{2}\leq m\leq\frac{n}{2}$.
\end{theorem}
{\it Proof.}
\emph{Commutation relation.} The first relation of \eqref{eq:su2} is immediate. For the second, we argue by induction on $n$. For $n=1$, $[\sip,\sidn]=\sz$, and the right-hand side equals $\pn{1}=1$ on $\ket{1}$ and $\phi_{1}\phi_{2}\,\pn{-1}=\phi_{1}\phi_{2}\,\frac{\phi_{1}^{-1}-\phi_{2}^{-1}}{\phi_{1}-\phi_{2}}=-1$ on $\ket{0}$. For the step from $n$ to $n+1$, put
\begin{align*}
A&=\phi_{1}^{\frac{\SN}{2}}\phi_{2}^{\frac{n-\SN}{2}},\qquad B=\phi_{1}^{\frac{1-\sn}{2}}\phi_{2}^{\frac{\sn}{2}},\qquad
\SP^{(n+1)}=\SP^{(n)}\otimes B+A\otimes\sip .
\end{align*}
The cross terms of $[\SP^{(n+1)},\SM^{(n+1)}]$ are $\SP^{(n)}A\otimes B\sidn-A\SP^{(n)}\otimes\sidn B$ and its adjoint up to sign. Now $A\,\SP^{(n)}=\big(\phi_{1}/\phi_{2}\big)^{1/2}\SP^{(n)}A$, $B\sidn=\phi_{1}^{1/2}\sidn$ and $\sidn B=\phi_{2}^{1/2}\sidn$, so
\begin{align*}
\SP^{(n)}A\otimes B\sidn-A\SP^{(n)}\otimes\sidn B&=\Big(\phi_{1}^{\frac12}-\Big(\frac{\phi_{1}}{\phi_{2}}\Big)^{\frac12}\phi_{2}^{\frac12}\Big)\,\SP^{(n)}A\otimes\sidn=0 .
\end{align*}
There remains $[\SP^{(n)},\SM^{(n)}]\otimes B^{2}+A^{2}\otimes\sz$. On a vector with $k$ up spins among the first $n$ sites, with $a=2k-n$, this operator equals, according to whether the last spin is up or down,
\begin{align*}
(\phi_{1}\phi_{2})^{n-k}\,\pn{a}\,\phi_{2}+\phi_{1}^{k}\phi_{2}^{n-k}
&=(\phi_{1}\phi_{2})^{n-k}\big(\phi_{2}\,\pn{a}+\phi_{1}^{a}\big)\\
&=(\phi_{1}\phi_{2})^{(n+1)-(k+1)}\,\pn{2(k+1)-(n+1)},\\
(\phi_{1}\phi_{2})^{n-k}\,\pn{a}\,\phi_{1}-\phi_{1}^{k}\phi_{2}^{n-k}
&=(\phi_{1}\phi_{2})^{n-k}\big(\phi_{1}\,\pn{a}-\phi_{1}^{a}\big)\\
&=(\phi_{1}\phi_{2})^{(n+1)-k}\,\pn{2k-(n+1)},
\end{align*}
where we used the addition formula $\pn{a+1}=\phi_{1}^{a}\pn{1}+\phi_{2}\pn{a}$, and then $\pn{a}=\phi_{1}^{a-1}+\phi_{2}\pn{a-1}$, that is $\phi_{1}\pn{a}-\phi_{1}^{a}=\phi_{1}\phi_{2}\pn{a-1}$. This is \eqref{eq:su2} at rank $n+1$.

\emph{Dicke states.} Orthonormality and \eqref{eq:dicke-law} follow from \eqref{eq:inv-concat} and \eqref{eq:FD-uniform}, since $\sum_{i}ie_{i}-\binom{k}{2}=\mathrm{inv}(e)$. Let $e$ have $k$ up spins, let $i$ be a site with $e_{i}=0$, $a$ the number of $0$ before $i$, $b$ the number of $1$ after $i$, and $e'$ the configuration in which $e_{i}$ is replaced by $1$. The pairs $(0_{i},1)$ lost are $b$ in number and the pairs $(0,1_{i})$ gained are $a$ in number:
\begin{align*}
\mathrm{inv}(e')&=\mathrm{inv}(e)+a-b,\\
\SP\text{: weight of }e\to e'&=\phi_{2}^{\frac{a}{2}}\phi_{1}^{\frac{i-a}{2}}\,\phi_{2}^{\frac{b}{2}}\phi_{1}^{\frac{n-1-i-b}{2}}=\phi_{1}^{\frac{n-1}{2}}\,\fq^{\frac{a+b}{2}} .
\end{align*}
The coefficient of $\ket{e'}$ in $\SP\sum_{e}\fq^{\mathrm{inv}(e)/2}\ket{e}$ is the sum over the $k+1$ up sites of $e'$ of $\phi_{1}^{(n-1)/2}\fq^{(a+b)/2}\,\fq^{(\mathrm{inv}(e')-a+b)/2}=\phi_{1}^{(n-1)/2}\fq^{\mathrm{inv}(e')/2}\,\fq^{b}$, and $b$ runs over $\{0,1,\ldots,k\}$. Hence
\begin{align*}
\SP\,\qbin{n}{k}^{\frac12}\DS{n}{k}&=\phi_{1}^{\frac{n-1}{2}}\Big(\sum_{b=0}^{k}\fq^{b}\Big)\,\qbin{n}{k+1}^{\frac12}\DS{n}{k+1}\\
&=\phi_{1}^{\frac{n-1}{2}}\,[k+1]_{\fq}\,\qbin{n}{k+1}^{\frac12}\DS{n}{k+1},\\
\SP\,\DS{n}{k}&=\phi_{1}^{\frac{n-1}{2}}\,[k+1]_{\fq}\,\Big(\frac{[n-k]_{\fq}}{[k+1]_{\fq}}\Big)^{\frac12}\DS{n}{k+1}\\
&=\phi_{1}^{\frac{n-1}{2}}\,\sqrt{[k+1]_{\fq}\,[n-k]_{\fq}}\;\DS{n}{k+1}\\
&=\sqrt{\pn{k+1}\,\pn{n-k}}\;\DS{n}{k+1},
\end{align*}
because $\pn{k+1}\pn{n-k}=\phi_{1}^{k+(n-k-1)}[k+1]_{\fq}[n-k]_{\fq}$. For $\SM$, one removes an up spin: if $e'$ has $k$ up spins and $e$ is obtained from it by lowering site $i$, the same weight $\phi_{1}^{(n-1)/2}\fq^{(a+b)/2}$ and $\mathrm{inv}(e')=\mathrm{inv}(e)+a-b$ give, for the coefficient of $\ket{e}$, the sum $\phi_{1}^{(n-1)/2}\fq^{\mathrm{inv}(e)/2}\sum_{a=0}^{n-k}\fq^{a}$ over the $n-k+1$ down sites of $e$, whence
\begin{align*}
\SM\,\DS{n}{k}&=\phi_{1}^{\frac{n-1}{2}}\,[n-k+1]_{\fq}\,\Big(\qbin{n}{k-1}\Big/\qbin{n}{k}\Big)^{\frac12}\DS{n}{k-1}\\
&=\phi_{1}^{\frac{n-1}{2}}\,\sqrt{[k]_{\fq}\,[n-k+1]_{\fq}}\;\DS{n}{k-1}\\
&=\sqrt{\pn{k}\,\pn{n-k+1}}\;\DS{n}{k-1}.
\end{align*}
Iterating \eqref{eq:Splus} from $\DS{n}{0}=\ket{0\cdots0}$ gives $\prod_{r=0}^{k-1}\sqrt{\pn{r+1}\pn{n-r}}$, which is \eqref{eq:Spower}. The coefficients in \eqref{eq:Splus} and \eqref{eq:Sminus} vanish only at the ends of the multiplet, whence irreducibility. \hfill\(\Box\)

\medskip\noindent\textbf{Examples.} For two and three spins, \eqref{eq:def-dicke} gives
\begin{align*}
\DS{2}{1}&=\frac{\sqrt{\phi_{1}}\,\ket{10}+\sqrt{\phi_{2}}\,\ket{01}}{\sqrt{\pn{2}}},\qquad
\DS{3}{1}=\frac{\phi_{1}\,\ket{100}+\sqrt{\phi_{1}\phi_{2}}\,\ket{010}+\phi_{2}\,\ket{001}}{\sqrt{\pn{3}}},\\
\DS{3}{2}&=\frac{\phi_{1}\,\ket{110}+\sqrt{\phi_{1}\phi_{2}}\,\ket{101}+\phi_{2}\,\ket{011}}{\sqrt{\pn{3}}},
\end{align*}
with $\pn{2}=\phi_{1}+\phi_{2}$ and $\pn{3}=\phi_{1}^{2}+\phi_{1}\phi_{2}+\phi_{2}^{2}$. The state $\DS{2}{1}$ and the orthogonal vector $(\sqrt{\phi_{2}}\,\ket{10}-\sqrt{\phi_{1}}\,\ket{01})/\sqrt{\pn{2}}$ are the deformed triplet and singlet of two spins $\left(\frac{1}{2}\right)$. The amplitudes are those of the monomials in the expansion of the deformed numbers: each number $\pn{n}$ is the squared norm of an $n-$spin state.

\begin{theorem}[Casimir operator and lower spins]\label{thm:casimir}
Suppose $\Hphi$ and $n\in\mathbb{N}$, and put
\begin{align}
\mathsf{C}_{n}&:=\SM\SP+\frac{\phi_{1}^{\SN+1}\phi_{2}^{\,n-\SN}+\phi_{2}^{\SN+1}\phi_{1}^{\,n-\SN}}{(\phi_{1}-\phi_{2})^{2}} .\label{eq:def-casimir}
\end{align}
Then $\mathsf{C}_{n}$ commutes with $\SP$, $\SM$ and $\SN$. If $\psi\neq0$ satisfies $\SM\psi=0$ and $\SN\psi=k_{0}\psi$, the subspace spanned by the $(\SP)^{r}\psi$ has spin $j=\frac n2-k_{0}\geq0$, dimension $2j+1$, and
\begin{align}
\mathsf{C}_{n}\,(\SP)^{r}\psi&=(\phi_{1}\phi_{2})^{\frac n2-j}\,\frac{\phi_{1}^{2j+1}+\phi_{2}^{2j+1}}{(\phi_{1}-\phi_{2})^{2}}\;(\SP)^{r}\psi,\qquad 0\leq r\leq2j,\label{eq:casimir}\\
\SM(\SP)^{r+1}\psi&=(\phi_{1}\phi_{2})^{\frac n2-j}\,\pn{r+1}\,\pn{2j-r}\,(\SP)^{r}\psi .\label{eq:casimir-ladder}
\end{align}
\end{theorem}
{\it Proof.}
Let $f(k)=(\phi_{1}\phi_{2})^{n-k}\pn{2k-n}$ be the value of $[\SP,\SM]$ on $\SN=k$, and $c(k)$ that of the second term of \eqref{eq:def-casimir}. Then
\begin{align*}
c(k+1)-c(k)&=\frac{\phi_{1}^{k+2}\phi_{2}^{n-k-1}-\phi_{1}^{k+1}\phi_{2}^{n-k}+\phi_{2}^{k+2}\phi_{1}^{n-k-1}-\phi_{2}^{k+1}\phi_{1}^{n-k}}{(\phi_{1}-\phi_{2})^{2}}\\
&=\frac{\phi_{1}^{k+1}\phi_{2}^{n-k-1}(\phi_{1}-\phi_{2})-\phi_{2}^{k+1}\phi_{1}^{n-k-1}(\phi_{1}-\phi_{2})}{(\phi_{1}-\phi_{2})^{2}}\\
&=\frac{\phi_{1}^{k+1}\phi_{2}^{n-k-1}-\phi_{2}^{k+1}\phi_{1}^{n-k-1}}{\phi_{1}-\phi_{2}}\\
&=(\phi_{1}\phi_{2})^{n-k-1}\,\pn{2k+2-n}=f(k+1).
\end{align*}
With $\SM\SP=\SP\SM-f(\SN)$ and $\SP\,g(\SN)=g(\SN-1)\SP$,
\begin{align*}
\mathsf{C}_{n}\SP-\SP\mathsf{C}_{n}&=(\SM\SP-\SP\SM)\SP+c(\SN)\SP-\SP c(\SN)\\
&=-f(\SN)\SP+\big(c(\SN)-c(\SN-1)\big)\SP\\
&=0,
\end{align*}
and, $\mathsf{C}_{n}$ being self-adjoint, it also commutes with $\SM$. On $\psi$, $\SM\SP\psi=-f(k_{0})\psi$, so
\begin{align*}
\mathsf{C}_{n}\psi&=\big(c(k_{0})-f(k_{0})\big)\psi=c(k_{0}-1)\,\psi\\
&=\frac{\phi_{1}^{k_{0}}\phi_{2}^{n-k_{0}+1}+\phi_{2}^{k_{0}}\phi_{1}^{n-k_{0}+1}}{(\phi_{1}-\phi_{2})^{2}}\,\psi\\
&=(\phi_{1}\phi_{2})^{k_{0}}\,\frac{\phi_{2}^{2j+1}+\phi_{1}^{2j+1}}{(\phi_{1}-\phi_{2})^{2}}\,\psi,
\end{align*}
because $n-k_{0}+1=k_{0}+2j+1$. The same eigenvalue holds on every $(\SP)^{r}\psi$. On this vector, $\SN=k_{0}+r$, and $\SM\SP=\mathsf{C}_{n}-c(k_{0}+r)$ has the value
\begin{align*}
&\frac{(\phi_{1}\phi_{2})^{k_{0}}}{(\phi_{1}-\phi_{2})^{2}}\Big(\phi_{1}^{2j+1}+\phi_{2}^{2j+1}-\phi_{1}^{r+1}\phi_{2}^{2j-r}-\phi_{2}^{r+1}\phi_{1}^{2j-r}\Big)\\
&\qquad=(\phi_{1}\phi_{2})^{k_{0}}\,\frac{(\phi_{1}^{r+1}-\phi_{2}^{r+1})(\phi_{1}^{2j-r}-\phi_{2}^{2j-r})}{(\phi_{1}-\phi_{2})^{2}}\\
&\qquad=(\phi_{1}\phi_{2})^{k_{0}}\,\pn{r+1}\,\pn{2j-r} .
\end{align*}
The norm $\|(\SP)^{r+1}\psi\|^{2}=(\phi_{1}\phi_{2})^{k_{0}}\pn{r+1}\pn{2j-r}\|(\SP)^{r}\psi\|^{2}$ is nonnegative and the sequence of nonzero vectors is finite: hence $2j-r$ must vanish for some integer $r\geq0$, whence $j\geq0$ and the dimension $2j+1$. \hfill\(\Box\)

For $j=\frac{n}{2}$ one recovers \eqref{eq:Splus}. The multiplets of spin $j<\left(\frac{n}{2}\right)$ carry the factor $(\phi_{1}\phi_{2})^{n/2-j}$ and are orthogonal to $\mathfrak{D}_{n}$: by Theorem~\ref{thm:parent}, they are the excited states of the chain. The deformed Fermi gas occupies only the maximal spin sector, which explains why a single counting statistic, that of $\mathrm{inv}$, appears there.

The conditional Fermi-Dirac law is thus the law of the measurement of the $\sz_{i}$ in a pure state, that of the maximal spin multiplet. The next theorem identifies the Hamiltonian whose ground space is this multiplet.

\begin{theorem}[Parent Hamiltonian: anisotropic ferromagnetic chain]\label{thm:parent}
Suppose $\Hphi$ and $n\geq2$, and put $H_{n}:=\sum_{i=0}^{n-2}h_{i}$ with
\begin{align}
h_{i}&:=\frac{1}{\pn{2}}\Big(\phi_{2}\,\sn_{i}(1-\sn_{i+1})+\phi_{1}\,(1-\sn_{i})\sn_{i+1}-\sqrt{\phi_{1}\phi_{2}}\,\big(\sip_{i}\sidn_{i+1}+\sidn_{i}\sip_{i+1}\big)\Big).\label{eq:def-h}
\end{align}
Then:
\begin{enumerate}
\item[\textnormal{(i)}] each $h_{i}$ is a rank-one orthogonal projector on the pair $(i,i+1)$, and $\ker H_{n}=\mathfrak{D}_{n}$;
\item[\textnormal{(ii)}] $[H_{n},\SP]=[H_{n},\SM]=[H_{n},\SN]=0$;
\item[\textnormal{(iii)}] with $\Delta:=\frac{\pn{2}}{2\sqrt{\phi_{1}\phi_{2}}}=\cosh\frac{\beta\delta}{2}>1$,
\begin{align}
H_{n}&=\frac{n-1}{4}-\frac{1}{4\Delta}\sum_{i=0}^{n-2}\Big(\sx_{i}\sx_{i+1}+\sy_{i}\sy_{i+1}+\Delta\,\sz_{i}\sz_{i+1}\Big)-\frac{\phi_{1}-\phi_{2}}{4\,\pn{2}}\,\big(\sz_{0}-\sz_{n-1}\big);\label{eq:XXZ}
\end{align}
\item[\textnormal{(iv)}] with $\Lambda:=\fq^{\frac12\sum_{i}i\sn_{i}}$, $-\pn{2}\,\Lambda H_{n}\Lambda^{-1}$ is the generator of an exclusion process in which a particle jumps from $i$ to $i+1$ with rate $\phi_{2}$ and from $i+1$ to $i$ with rate $\phi_{1}$, if the target site is empty; this process is reversible for the laws \eqref{eq:FD-uniform}.
\end{enumerate}
\end{theorem}
{\it Proof.}
(i) In the basis $(\ket{10},\ket{01})$ of the pair $(i,i+1)$, the matrix of $h_{i}$ is
\begin{align*}
\frac{1}{\phi_{1}+\phi_{2}}\begin{pmatrix}\phi_{2}&-\sqrt{\phi_{1}\phi_{2}}\\-\sqrt{\phi_{1}\phi_{2}}&\phi_{1}\end{pmatrix}
&=\ket{\alpha}\bra{\alpha},\qquad \ket{\alpha}=\frac{\sqrt{\phi_{2}}\,\ket{10}-\sqrt{\phi_{1}}\,\ket{01}}{\sqrt{\phi_{1}+\phi_{2}}},
\end{align*}
and $h_{i}\ket{00}=h_{i}\ket{11}=0$. Since the $h_{i}$ are nonnegative, $H_{n}\psi=0$ is equivalent to $h_{i}\psi=0$ for all $i$, that is, for $\psi=\sum_{e}\psi(e)\ket{e}$, to
\begin{align*}
\psi(\ldots01\ldots)&=\fq^{\frac12}\,\psi(\ldots10\ldots)\qquad\text{for all neighbouring sites.}
\end{align*}
Passing from $10$ to $01$ increases $\mathrm{inv}$ by $1$, and neighbour transpositions connect all configurations with the same number of up spins. The condition is therefore equivalent to $\psi(e)=c_{k}\,\fq^{\mathrm{inv}(e)/2}$ for $\sum_{i}e_{i}=k$, that is $\psi\in\mathfrak{D}_{n}$.

(ii) Conservation of $\SN$ is clear. For $n=2$, $\SP$ and $\SM=(\SP)^{*}$ leave $\mathfrak{D}_{2}$ stable, hence also its orthogonal complement $\mathbb{C}\ket{\alpha}$; since $\SPM$ change $\SN$ by one unit, $\SPM\ket{\alpha}=0$, and $h_{0}=\ket{\alpha}\bra{\alpha}$ commutes with $\SPM$. For general $n$, isolating the pair $(i,i+1)$,
\begin{align*}
\SP^{(n)}&=\SP^{(i)}\otimes B^{(2)}\otimes B^{(n-i-2)}+A^{(i)}\otimes\SP^{(2)}\otimes B^{(n-i-2)}+A^{(i)}\otimes A^{(2)}\otimes\SP^{(n-i-2)},
\end{align*}
where $A^{(r)}=\phi_{1}^{\SN/2}\phi_{2}^{(r-\SN)/2}$ and $B^{(r)}=\phi_{1}^{(r-\SN)/2}\phi_{2}^{\SN/2}$ are functions of the number of up spins of the block. The operator $h_{i}$ commutes with $A^{(2)}$, $B^{(2)}$ and $\SP^{(2)}$, hence with $\SP^{(n)}$, and, by taking adjoints, with $\SM^{(n)}$.

(iii) With $\sn=(1+\sz)/2$ and $\sip_{i}\sidn_{i+1}+\sidn_{i}\sip_{i+1}=\frac12(\sx_{i}\sx_{i+1}+\sy_{i}\sy_{i+1})$,
\begin{align*}
\phi_{2}\,\sn_{i}(1-\sn_{i+1})+\phi_{1}\,(1-\sn_{i})\sn_{i+1}
&=\frac{\phi_{2}}{4}(1+\sz_{i})(1-\sz_{i+1})+\frac{\phi_{1}}{4}(1-\sz_{i})(1+\sz_{i+1})\\
&=\frac{\phi_{1}+\phi_{2}}{4}\,\big(1-\sz_{i}\sz_{i+1}\big)-\frac{\phi_{1}-\phi_{2}}{4}\,\big(\sz_{i}-\sz_{i+1}\big),
\end{align*}
and the sum over $i$ of the last term telescopes. Since $\pn{2}=\phi_{1}+\phi_{2}$, one obtains \eqref{eq:XXZ} with $\frac{\sqrt{\phi_{1}\phi_{2}}}{2\pn{2}}=\frac{1}{4\Delta}$, and $\Delta=\frac12(\fq^{1/2}+\fq^{-1/2})=\cosh\frac{\beta\delta}{2}$.

(iv) Passing from $10$ to $01$ multiplies $\Lambda$ by $\fq^{1/2}$. The off-diagonal elements of $-\pn{2}\Lambda h_{i}\Lambda^{-1}$ are therefore $\sqrt{\phi_{1}\phi_{2}}\,\fq^{1/2}=\phi_{2}$ from $10$ to $01$ and $\sqrt{\phi_{1}\phi_{2}}\,\fq^{-1/2}=\phi_{1}$ from $01$ to $10$, and the diagonal elements are $-\phi_{2}$ and $-\phi_{1}$: the columns sum to zero. Reversibility is the detailed balance equation $\phi_{2}\,\PP(\ldots10\ldots)=\phi_{1}\,\PP(\ldots01\ldots)$, satisfied by \eqref{eq:FD-uniform}. \hfill\(\Box\)

The chain \eqref{eq:XXZ} is, in our gauge and with the ferromagnetic sign, the XXZ chain with boundary fields that is invariant under the quantum group, studied by Pasquier and Saleur \cite{PasquierSaleur1990}; its ground states describe domain walls \cite{AlcarazSalinasWreszinski1995}. The two deformation functions acquire a dynamical meaning there: they are the upward and downward jump rates, and their ratio is the Boltzmann factor.

\section{Coherent states and density operator}\label{sec:B-coh}

\emph{We construct product states that span the multiplet $\mathfrak{D}_{n}$, and then the density operator obtained by drawing their parameter at random according to the beta law of the second kind. The sign of the covariances of the gas decides the entanglement of two spins.}

\subsection{Coherent states, beta law of the second kind and entanglement}\label{subsec:spin-coh}

\begin{definition}[Deformed spin coherent states]\label{def:coherent}
Suppose $\Hphi$ and $n\in\mathbb{N}$. For $z\in\mathbb{C}$, put
\begin{align}
\ket{z}_{n}&:=\bigotimes_{i=0}^{n-1}\frac{\phi_{1}^{\frac i2}\,\ket{0}+z\,\phi_{2}^{\frac i2}\,\ket{1}}{\sqrt{\phi_{1}^{i}+|z|^{2}\phi_{2}^{i}}} .\label{eq:def-coh}
\end{align}
\end{definition}

\begin{theorem}[Expansion and resolution of the identity]\label{thm:coherent}
Suppose $\Hphi$, $n\in\mathbb{N}$, $z,z'\in\mathbb{C}$ and $x,y>0$. Then
\begin{align}
\ket{z}_{n}&=\frac{1}{\sqrt{(1\oplus|z|^{2})^{n}_{\mathcal{R}(p,q)}}}\sum_{k=0}^{n}\phi_{1}^{\frac12\binom{n-k}{2}}\phi_{2}^{\frac12\binom{k}{2}}\,\Rbin{n}{k}^{\frac12}\,z^{k}\,\DS{n}{k},\label{eq:coh-exp}\\
|\braket{D_{n,k}}{z}|^{2}&=b^{(2)}_{n,|z|^{2}}(k),\qquad
\braket{z}{z'}=\frac{(1\oplus\bar{z}z')^{n}_{\mathcal{R}(p,q)}}{\sqrt{(1\oplus|z|^{2})^{n}_{\mathcal{R}(p,q)}\,(1\oplus|z'|^{2})^{n}_{\mathcal{R}(p,q)}}},\label{eq:coh-overlap}\\
\rho_{n;x,y}&:=\EE\Big[\frac{1}{2\pi}\int_{0}^{2\pi}\big|\sqrt{\zeta}\,e^{\mathrm{i}\theta}\big\rangle\big\langle\sqrt{\zeta}\,e^{\mathrm{i}\theta}\big|\,d\theta\Big]=\sum_{k=0}^{n}\pi_{n;x,y}(k)\,\DS{n}{k}\DB{n}{k},\label{eq:rho}\\
\bra{e}\rho_{n;x,y}\ket{e}&=\PP(\xi=e),\label{eq:rho-diag}\\
\rho_{n;1,1}&=\frac{\phi_{1}^{\,n}}{\pn{n+1}}\;\fq^{\SN}\,P_{\mathfrak{D}_{n}},\qquad\text{that is}\quad
\frac{\pn{n+1}}{\phi_{1}^{\,n}}\;\fq^{-\SN}\rho_{n;1,1}=P_{\mathfrak{D}_{n}},\label{eq:resolution}
\end{align}
where $\zeta=\zeta(T')=\fq^{x+y+L}$, $T'$ with law $\mu^{(2)}_{x,y}$, $\xi$ is the Fermi gas of Theorem~\ref{thm:FD-urn} and $P_{\mathfrak{D}_{n}}$ the orthogonal projector onto $\mathfrak{D}_{n}$.
\end{theorem}
{\it Proof.}
Dividing numerator and denominator of \eqref{eq:def-coh} by $\phi_{1}^{i/2}$ and expanding the tensor product, with $\sum_{i}ie_{i}=\mathrm{inv}(e)+\binom{k}{2}$,
\begin{align*}
\ket{z}_{n}&=\frac{1}{\sqrt{(-|z|^{2};\fq)_{n}}}\sum_{e\in\{0,1\}^{n}}z^{\sum_{i}e_{i}}\,\fq^{\frac12\sum_{i}ie_{i}}\,\ket{e}\\
&=\frac{1}{\sqrt{(-|z|^{2};\fq)_{n}}}\sum_{k=0}^{n}z^{k}\,\fq^{\frac12\binom{k}{2}}\sum_{e:\ \sum_{i}e_{i}=k}\fq^{\frac12\mathrm{inv}(e)}\ket{e}\\
&=\frac{1}{\sqrt{(-|z|^{2};\fq)_{n}}}\sum_{k=0}^{n}z^{k}\,\fq^{\frac12\binom{k}{2}}\,\qbin{n}{k}^{\frac12}\,\DS{n}{k} .
\end{align*}
The conversion $\fq^{\binom{k}{2}}\qbins{n}{k}/(-|z|^{2};\fq)_{n}=\phi_{1}^{\binom{n-k}{2}}\phi_{2}^{\binom{k}{2}}\Rbins{n}{k}/(1\oplus|z|^{2})^{n}_{\mathcal{R}(p,q)}$ from \eqref{eq:bin2} gives \eqref{eq:coh-exp} and the first relation of \eqref{eq:coh-overlap}. The scalar product is the product over the sites of $\frac{1+\bar{z}z'\fq^{i}}{\sqrt{(1+|z|^{2}\fq^{i})(1+|z'|^{2}\fq^{i})}}$. Integration over $\theta$ kills the terms $\DS{n}{k}\DB{n}{k'}$ with $k\neq k'$, so that
\begin{align*}
\rho_{n;x,y}&=\sum_{k=0}^{n}\EE\big[b^{(2)}_{n,\zeta(T')}(k)\big]\,\DS{n}{k}\DB{n}{k}\\
&=\sum_{k=0}^{n}\pi_{n;x,y}(k)\,\DS{n}{k}\DB{n}{k},
\end{align*}
by \eqref{eq:polya-q}. With \eqref{eq:dicke-law}, $\bra{e}\rho_{n;x,y}\ket{e}=\pi_{n;x,y}(k)\,\fq^{\mathrm{inv}(e)}/\qbins{n}{k}$, which is \eqref{eq:FD-config}. Finally, for $x=y=1$,
\begin{align*}
\pi_{n;1,1}(k)&=\frac{(\fq;\fq)_{n}}{(\fq;\fq)_{k}(\fq;\fq)_{n-k}}\,\fq^{k}\,\frac{(\fq;\fq)_{k}\,(\fq;\fq)_{n-k}}{(\fq^{2};\fq)_{n}}\\
&=\fq^{k}\,\frac{(\fq;\fq)_{n}\,(1-\fq)}{(\fq;\fq)_{n+1}}\\
&=\frac{\fq^{k}}{[n+1]_{\fq}}\\
&=\frac{\phi_{1}^{\,n}\,\fq^{k}}{\pn{n+1}} .
\end{align*}
\hfill\(\Box\)

The deformed beta law of the second kind, with $x=y=1$, thus plays on the deformed Bloch sphere the role of the invariant measure: the coherent states generate the whole multiplet, with a resolution of the identity carried by the geometric lattice $|z|^{2}\in\fq^{\mathbb{Z}}$. For $|z|^{2}=\fq^{-i_{0}}$, the polarization
\begin{align*}
\bra{z}\sz_{i}\ket{z}&=\frac{\fq^{i-i_{0}}-1}{\fq^{i-i_{0}}+1}=-\tanh\frac{\beta\delta\,(i-i_{0})}{2}
\end{align*}
is the profile of a domain wall centred at $i_{0}$, of width $1/(\beta\delta)$.

\begin{theorem}[Deformed exponential and vectors of the multiplet]\label{thm:coh-exp}
Suppose $\Hphi$, $n\in\mathbb{N}$, $z\in\mathbb{C}$, and, for $\psi=\sum_{k=0}^{n}\psi_{k}\DS{n}{k}\in\mathfrak{D}_{n}$, put
\begin{align}
\widehat{\psi}(z)&:=\sum_{k=0}^{n}\phi_{1}^{\frac12\binom{n-k}{2}}\phi_{2}^{\frac12\binom{k}{2}}\,\Rbin{n}{k}^{\frac12}\,\psi_{k}\,z^{k} .\label{eq:bargmann}
\end{align}
Then, with $\zeta=\fq^{2+L}$ and $L$ with law $L_{1,1}$,
\begin{align}
\ket{z}_{n}&=\frac{1}{\sqrt{(1\oplus|z|^{2})^{n}_{\mathcal{R}(p,q)}}}\sum_{k=0}^{n}\phi_{1}^{\frac12\binom{n-k}{2}}\phi_{2}^{\frac12\binom{k}{2}}\,\frac{z^{k}}{\pf{k}}\,(\SP)^{k}\,\ket{0\cdots0},\label{eq:coh-gen}\\
\braket{\bar{z}}{\psi}&=\frac{\widehat{\psi}(z)}{\sqrt{(1\oplus|z|^{2})^{n}_{\mathcal{R}(p,q)}}},\label{eq:bargmann2}\\
\sum_{k=0}^{n}\fq^{k}\,|\psi_{k}|^{2}&=\frac{\pn{n+1}}{\phi_{1}^{\,n}}\;\EE\Big[\frac{1}{2\pi}\int_{0}^{2\pi}\frac{|\widehat{\psi}(\sqrt{\zeta}\,e^{\mathrm{i}\theta})|^{2}}{(1\oplus\zeta)^{n}_{\mathcal{R}(p,q)}}\,d\theta\Big] .\label{eq:plancherel}
\end{align}
\end{theorem}
{\it Proof.}
By \eqref{eq:Spower}, $(\SP)^{k}\ket{0\cdots0}/\pf{k}=\Big(\frac{\pf{n}}{\pf{k}\pf{n-k}}\Big)^{1/2}\DS{n}{k}=\Rbins{n}{k}^{1/2}\DS{n}{k}$, and \eqref{eq:coh-exp} gives \eqref{eq:coh-gen}. The scalar product being antilinear on the left,
\begin{align*}
\braket{\bar{z}}{\psi}&=\frac{1}{\sqrt{(1\oplus|z|^{2})^{n}_{\mathcal{R}(p,q)}}}\sum_{k=0}^{n}\phi_{1}^{\frac12\binom{n-k}{2}}\phi_{2}^{\frac12\binom{k}{2}}\,\Rbin{n}{k}^{\frac12}\,z^{k}\,\psi_{k} .
\end{align*}
Finally, \eqref{eq:resolution} applied to $\psi$ reads
\begin{align*}
\bra{\psi}\fq^{\SN}\ket{\psi}&=\frac{\pn{n+1}}{\phi_{1}^{n}}\,\bra{\psi}\rho_{n;1,1}\ket{\psi}\\
&=\frac{\pn{n+1}}{\phi_{1}^{n}}\,\EE\Big[\frac{1}{2\pi}\int_{0}^{2\pi}\big|\langle\sqrt{\zeta}\,e^{\mathrm{i}\theta}|\psi\rangle\big|^{2}\,d\theta\Big],
\end{align*}
and \eqref{eq:bargmann2}, with the change $\theta\mapsto-\theta$, concludes. \hfill\(\Box\)

Each vector of the multiplet thus becomes a polynomial of degree at most $n$, and the beta law of the second kind with parameters $(1,1)$ defines the norm of this space of polynomials: this is the deformed version of the Bargmann representation of spin.

\begin{theorem}[Cut into two blocks, reduction and measurement]\label{thm:schmidt}
Suppose $\Hphi$, $n,m\in\mathbb{N}$, $0\leq k\leq n+m$, $x,y>0$, and let $\mathfrak{h}_{n,m;k}(j)$ denote the law \eqref{eq:retro}. Then
\begin{align}
\DS{n+m}{k}&=\sum_{j=\max(0,k-m)}^{\min(n,k)}\sqrt{\mathfrak{h}_{n,m;k}(j)}\;\DS{n}{j}\otimes\DS{m}{k-j},\label{eq:schmidt}\\
\mathrm{Tr}_{m}\,\DS{n+m}{k}\DB{n+m}{k}&=\sum_{j}\mathfrak{h}_{n,m;k}(j)\,\DS{n}{j}\DB{n}{j},\label{eq:reduced}\\
\mathrm{Tr}_{m}\,\rho_{n+m;x,y}&=\rho_{n;x,y},\label{eq:consistent}\\
\frac{\big(\bra{e}\otimes1\big)\,\rho_{n+m;x,y}\,\big(\ket{e}\otimes1\big)}{\bra{e}\rho_{n;x,y}\ket{e}}&=\rho_{m;\,x+k',\,y+n-k'},\qquad e\in\{0,1\}^{n},\ k'=\textstyle{\sum_{i}e_{i}} .\label{eq:measure}
\end{align}
\end{theorem}
{\it Proof.}
By \eqref{eq:inv-concat}, for $\sum_{i}e_{i}=j$ and $\sum_{i}e'_{i}=k-j$, $\mathrm{inv}(ee')=\mathrm{inv}(e)+\mathrm{inv}(e')+(n-j)(k-j)$, so
\begin{align*}
\DS{n+m}{k}&=\qbin{n+m}{k}^{-\frac12}\sum_{j}\fq^{\frac{(n-j)(k-j)}{2}}\sum_{e}\fq^{\frac{\mathrm{inv}(e)}{2}}\ket{e}\otimes\sum_{e'}\fq^{\frac{\mathrm{inv}(e')}{2}}\ket{e'}\\
&=\sum_{j}\Bigg(\frac{\fq^{(n-j)(k-j)}\,\qbins{n}{j}\,\qbins{m}{k-j}}{\qbins{n+m}{k}}\Bigg)^{\frac12}\DS{n}{j}\otimes\DS{m}{k-j},
\end{align*}
which is \eqref{eq:schmidt}. The vectors $\DS{m}{k-j}$ being orthonormal, the partial trace is \eqref{eq:reduced}. Averaging over $k$ with the law $\pi_{n+m;x,y}$,
\begin{align*}
\mathrm{Tr}_{m}\,\rho_{n+m;x,y}&=\sum_{j=0}^{n}\Big(\sum_{k}\PP(k_{n+m}=k)\,\PP(k_{n}=j\,|\,k_{n+m}=k)\Big)\DS{n}{j}\DB{n}{j}\\
&=\sum_{j=0}^{n}\PP(k_{n}=j)\,\DS{n}{j}\DB{n}{j}=\rho_{n;x,y} .
\end{align*}
For \eqref{eq:measure}, one uses the product structure $\ket{z}_{n+m}=\ket{z}_{n}\otimes\ket{z\fq^{n/2}}_{m}$, read off \eqref{eq:def-coh}. At fixed phase $\theta$ and fugacity $\zeta$, $\braket{e}{z}$ has squared modulus $\PP(\xi=e|\zeta)$, so
\begin{align*}
\big(\bra{e}\otimes1\big)\,\rho_{n+m;x,y}\,\big(\ket{e}\otimes1\big)&=\EE\Big[\PP(\xi=e|\zeta)\,\frac{1}{2\pi}\int_{0}^{2\pi}\big|\sqrt{\zeta\fq^{n}}\,e^{\mathrm{i}\theta}\big\rangle\big\langle\sqrt{\zeta\fq^{n}}\,e^{\mathrm{i}\theta}\big|\,d\theta\Big].
\end{align*}
After division by $\PP(\xi=e)$, the expectation is taken under the law of $L$ given $\xi=e$, which is that of $L_{x+k',y+n-k'}$ (Theorem~\ref{thm:FD-bayes}), and $\zeta\fq^{n}=\fq^{(x+k')+(y+n-k')+L}$ is the fugacity associated with these parameters. This is \eqref{eq:measure}. \hfill\(\Box\)

The states $\rho_{n;x,y}$ therefore define a state of an infinite chain, and the measurement of the first spins acts on the rest of the chain by the same shift $(x,y)\mapsto(x+k',y+n-k')$ as the Bayes rule of \cite{PA}.

\begin{theorem}[Two spins: detailed balance and coherence]\label{thm:two-spin}
Suppose $\Hphi$, $n\geq2$, $0\leq i<i'\leq n-1$ and $d=i'-i$. Let $\rho$ be one of the states $\DS{n}{k}\DB{n}{k}$, $0\leq k\leq n$, or $\rho_{n;x,y}$, $x,y>0$, and let $p_{ab}=\PP(\xi_{i}=a,\xi_{i'}=b)$ be the law of the measurement of the two spins in this state. Then
\begin{align}
\frac{p_{01}}{p_{10}}&=\fq^{d}=e^{-\beta(\mathcal{E}_{i'}-\mathcal{E}_{i})}\quad\text{if}\ p_{10}>0,\label{eq:detailed}\\
\mathrm{Tr}\big(\rho\,\sip_{i}\sidn_{i'}\big)&=\sqrt{p_{10}\,p_{01}}=\fq^{\frac d2}\,p_{10},\label{eq:coherence}\\
\rho_{i,i'}&=p_{00}\,\ket{00}\bra{00}+p_{11}\,\ket{11}\bra{11}+(p_{10}+p_{01})\,\ket{\chi_{d}}\bra{\chi_{d}},\qquad
\ket{\chi_{d}}:=\frac{\phi_{1}^{\frac d2}\ket{10}+\phi_{2}^{\frac d2}\ket{01}}{\sqrt{\phi_{1}^{d}+\phi_{2}^{d}}},\label{eq:two-spin}
\end{align}
where $\rho_{i,i'}$ is the state reduced to the sites $i$ and $i'$.
\end{theorem}
{\it Proof.}
Let $e$ satisfy $(e_{i},e_{i'})=(0,1)$ and let $e^{\circ}$ be the configuration obtained by exchanging these two values. Between the two sites there are $d-1$ sites, of which $b'$ up and $a'$ down, $a'+b'=d-1$. The pairs lost in passing from $e$ to $e^{\circ}$ are $(0_{i},1_{i'})$, the $b'$ pairs formed by $0_{i}$ and an intermediate $1$, and the $a'$ pairs formed by an intermediate $0$ and $1_{i'}$; no pair is gained, and the pairs with outer sites compensate. Hence
\begin{align*}
\mathrm{inv}(e)-\mathrm{inv}(e^{\circ})&=1+a'+b'=d,
\end{align*}
whatever the configuration of the other spins. In the state $\DS{n}{k}$, the positive amplitudes $\psi$ therefore satisfy $\psi(e)=\fq^{d/2}\psi(e^{\circ})$, whence \eqref{eq:detailed}, and
\begin{align*}
\bra{D_{n,k}}\sip_{i}\sidn_{i'}\ket{D_{n,k}}&=\sum_{e:\ (e_{i},e_{i'})=(0,1)}\psi(e^{\circ})\,\psi(e)\\
&=\fq^{\frac d2}\sum_{e^{\circ}:\ (e^{\circ}_{i},e^{\circ}_{i'})=(1,0)}\psi(e^{\circ})^{2}\\
&=\fq^{\frac d2}\,p_{10}=\sqrt{p_{10}\cdot\fq^{d}p_{10}}=\sqrt{p_{10}\,p_{01}} .
\end{align*}
The other off-diagonal elements of the reduced state vanish, because $k$ is fixed and the states of the other spins corresponding to different numbers of up spins are orthogonal. The block $\{\ket{10},\ket{01}\}$ is therefore
\begin{align*}
p_{10}\begin{pmatrix}1&\fq^{\frac d2}\\ \fq^{\frac d2}&\fq^{d}\end{pmatrix}&=p_{10}\,(1+\fq^{d})\,\ket{\chi_{d}}\bra{\chi_{d}}=(p_{10}+p_{01})\,\ket{\chi_{d}}\bra{\chi_{d}},
\end{align*}
with $\ket{\chi_{d}}=(\ket{10}+\fq^{d/2}\ket{01})/\sqrt{1+\fq^{d}}$. Relations \eqref{eq:detailed}--\eqref{eq:two-spin} are linear in $(p_{ab})$, with coefficients independent of $k$; they therefore carry over to the mixture $\rho_{n;x,y}$. \hfill\(\Box\)

The quantum coherence between two spins is thus the geometric mean of two classical probabilities, and the state $\ket{\chi_{d}}$ depends only on the distance: it is the deformed triplet state. The next theorem relates classical covariance and entanglement; the entanglement of two spins is measured there by Wootters' concurrence \cite{Wootters1998}.

\begin{theorem}[The sign of the covariance decides on entanglement]\label{thm:entangle}
Under the hypotheses of Theorem~\ref{thm:two-spin}, the concurrence of $\rho_{i,i'}$ is
\begin{align}
\mathcal{C}_{i,i'}&=2\,\max\Big(0,\ \sqrt{p_{10}\,p_{01}}-\sqrt{p_{00}\,p_{11}}\Big),\qquad
p_{00}\,p_{11}-p_{10}\,p_{01}=\mathrm{Cov}(\xi_{i},\xi_{i'}),\label{eq:concurrence}
\end{align}
and the spins $i$ and $i'$ are entangled if and only if $\mathrm{Cov}(\xi_{i},\xi_{i'})<0$. Moreover:
\begin{enumerate}
\item[\textnormal{(i)}] in the state $\DS{n}{k}$, $1\leq k\leq n-1$, one has $\mathrm{Cov}(\xi_{i},\xi_{i'}\,|\,N=k)<0$ for all $i\neq i'$: all pairs of spins are entangled;
\item[\textnormal{(ii)}] in the state $\rho_{n;x,y}$, one has $\mathrm{Cov}(\xi_{i},\xi_{i'})>0$ for all $i\neq i'$, and $\rho_{n;x,y}$ is separable;
\item[\textnormal{(iii)}] in the state $\DS{n}{1}$, $\mathcal{C}_{i,i'}=\frac{2\,\fq^{(i+i')/2}}{[n]_{\fq}}=\frac{2\,\phi_{1}^{n-1}}{\pn{n}}\Big(\frac{\phi_{2}}{\phi_{1}}\Big)^{\frac{i+i'}{2}}$.
\end{enumerate}
\end{theorem}
{\it Proof.}
In the basis $(\ket{00},\ket{01},\ket{10},\ket{11})$, $\rho_{i,i'}$ is a real matrix whose only off-diagonal element is $c=\sqrt{p_{10}p_{01}}$, between $\ket{01}$ and $\ket{10}$. The matrix $\rho_{i,i'}(\sy\otimes\sy)\overline{\rho_{i,i'}}(\sy\otimes\sy)$ has eigenvalues $p_{00}p_{11}$ (twice) and $(\sqrt{p_{10}p_{01}}\pm c)^{2}$, that is $4c^{2}$ and $0$. Wootters' formula gives
\begin{align*}
\mathcal{C}_{i,i'}&=\max\big(0,\,2c-\sqrt{p_{00}p_{11}}-\sqrt{p_{00}p_{11}}-0\big)=2\max\big(0,\sqrt{p_{10}p_{01}}-\sqrt{p_{00}p_{11}}\big).
\end{align*}
On the other hand, since $p_{00}+p_{01}+p_{10}+p_{11}=1$,
\begin{align*}
\mathrm{Cov}(\xi_{i},\xi_{i'})&=p_{11}-(p_{10}+p_{11})(p_{01}+p_{11})\\
&=p_{11}\,(1-p_{10}-p_{01}-p_{11})-p_{10}\,p_{01}\\
&=p_{11}\,p_{00}-p_{10}\,p_{01} .
\end{align*}
Since the concurrence of a pair of spins $\left(\frac{1}{2}\right)$ is strictly positive if and only if the pair is entangled \cite{Wootters1998}, the equivalence follows.

(i) Let $\varepsilon_{r}$ be the elementary symmetric function of degree $r$ of the $n-2$ numbers $\fq^{l}$, $l\neq i,i'$, with $\varepsilon_{-1}=\varepsilon_{n-1}=0$. By definition \eqref{eq:def-ZF},
\begin{align*}
p_{00}&=\frac{\varepsilon_{k}}{\ZF{n}{k}},\qquad p_{10}=\frac{\fq^{i}\,\varepsilon_{k-1}}{\ZF{n}{k}},\qquad p_{01}=\frac{\fq^{i'}\varepsilon_{k-1}}{\ZF{n}{k}},\qquad p_{11}=\frac{\fq^{i+i'}\varepsilon_{k-2}}{\ZF{n}{k}},\\
\mathrm{Cov}(\xi_{i},\xi_{i'}\,|\,N=k)&=\frac{\fq^{i+i'}}{\ZF{n}{k}^{2}}\,\big(\varepsilon_{k}\,\varepsilon_{k-2}-\varepsilon_{k-1}^{2}\big).
\end{align*}
Since $0\leq k-1\leq n-2$, $\varepsilon_{k-1}>0$. If $\varepsilon_{k}\varepsilon_{k-2}=0$, the covariance is strictly negative; otherwise, Newton's inequality \cite{HardyLittlewoodPolya1952},
\begin{align*}
\varepsilon_{k-1}^{2}&\geq\Big(1+\frac{1}{k-1}\Big)\Big(1+\frac{1}{n-1-k}\Big)\varepsilon_{k}\,\varepsilon_{k-2}>\varepsilon_{k}\,\varepsilon_{k-2},
\end{align*}
concludes. (ii) Positivity is \eqref{eq:FD-cov}, and \eqref{eq:rho} writes $\rho_{n;x,y}$ as a mixture of product states $\ket{z}\bra{z}$. (iii) For $k=1$, $p_{11}=0$, $p_{10}=\fq^{i}/[n]_{\fq}$ and $p_{01}=\fq^{i'}/[n]_{\fq}$, with $[n]_{\fq}=\phi_{1}^{1-n}\pn{n}$. \hfill\(\Box\)

\begin{corollary}[Sharing of entanglement in the state with one up spin]\label{cor:monogamy}
Suppose $\Hphi$, $n\geq2$ and $0\leq i\leq n-1$. In the state $\DS{n}{1}$, with $p_{i}:=\PP(\xi_{i}=1)$,
\begin{align}
p_{i}&=\frac{\phi_{1}^{\,n-1-i}\,\phi_{2}^{\,i}}{\pn{n}},\qquad \sum_{i'\neq i}\mathcal{C}_{i,i'}^{2}=4\,p_{i}(1-p_{i})=4\,\det\rho_{i},\label{eq:monogamy}\\
\sum_{0\leq i<i'\leq n-1}\mathcal{C}_{i,i'}^{2}&=2\Big(1-\sum_{i=0}^{n-1}p_{i}^{2}\Big)=\frac{4\,\phi_{1}\phi_{2}}{\pn{2}}\cdot\frac{\pn{n-1}}{\pn{n}},\qquad
\lim_{n\to\infty}\mathcal{C}_{i,i'}=2\,(1-\fq)\,\fq^{\frac{i+i'}{2}},\label{eq:monogamy2}
\end{align}
where $\rho_{i}=\mathrm{diag}(1-p_{i},p_{i})$ is the reduced state of the spin $i$.
\end{corollary}
{\it Proof.}
By Theorem~\ref{thm:entangle}(iii), $p_{i}=\fq^{i}/[n]_{\fq}=\phi_{1}^{n-1-i}\phi_{2}^{i}/\pn{n}$ and $\mathcal{C}_{i,i'}=2\sqrt{p_{i}p_{i'}}$. Hence $\sum_{i'\neq i}\mathcal{C}_{i,i'}^{2}=4p_{i}\sum_{i'\neq i}p_{i'}=4p_{i}(1-p_{i})$, and half the sum over $i$ gives the first form of \eqref{eq:monogamy2}. Moreover,
\begin{align*}
1-\sum_{i=0}^{n-1}p_{i}^{2}&=1-\frac{(1-\fq)^{2}}{(1-\fq^{n})^{2}}\cdot\frac{1-\fq^{2n}}{1-\fq^{2}}\\
&=1-\frac{(1-\fq)(1+\fq^{n})}{(1+\fq)(1-\fq^{n})}\\
&=\frac{(1+\fq)(1-\fq^{n})-(1-\fq)(1+\fq^{n})}{(1+\fq)(1-\fq^{n})}\\
&=\frac{2\,\fq\,(1-\fq^{n-1})}{(1+\fq)(1-\fq^{n})}\\
&=\frac{2\,\phi_{2}\,\phi_{1}^{-(n-1)}\,\pn{n-1}}{\pn{2}\,\phi_{1}^{-n}\,\pn{n}}=\frac{2\,\phi_{1}\phi_{2}}{\pn{2}}\cdot\frac{\pn{n-1}}{\pn{n}} .
\end{align*}
The limit comes from $[n]_{\fq}\to1/(1-\fq)$. \hfill\(\Box\)

All the entanglement of a spin with the rest of the chain is thus carried by pairs. Unlike the case $\fq=1$, where $\mathcal{C}_{i,i'}=2/n$ tends to zero, the entanglement of two given spins survives the limit of an infinite chain: finite temperature localizes the up spin near the edge.

Fixing the number of particles therefore entangles all pairs of spins; letting the fugacity fluctuate according to the deformed beta law destroys all entanglement, without destroying the coherence \eqref{eq:coherence}. The classical statistics of the gas is enough to decide, because the state of two spins is entirely determined by the four probabilities $p_{ab}$.

\subsection{Density operator: diagonal representation by the deformed derivative}\label{subsec:density}

The density operator $\rho_{n;x,y}$ of \eqref{eq:rho} and the resolution \eqref{eq:resolution} are the foundation of everything that follows. We first reconstruct this operator by the method of \cite{LankpetreAremuaBukweliAdewi2026}, in which the $\mathcal{R}(p,q)-$deformed derivative, applied to the unnormalized coherent projector and then evaluated at the origin, extracts one by one the operators $\ket{n}\bra{m}$ of the Fock space; this method extends the diagonal representation of Glauber and Sudarshan \cite{Glauber1963, Sudarshan1963} and its deformed versions \cite{BukweliHounkonnou2013, ParthasarathySridhar2002}. The coherent states of \cite{LankpetreAremuaBukweliAdewi2026} are bosonic and fermionic, with Grassmann variables; here the one-level sector is a spin $\left(\frac{1}{2}\right)$ and the multiplet $\mathfrak{D}_{n}$ replaces the Fock space. Finite dimension simplifies the analysis, and the beta law of the second kind supplies the measure.

Throughout what follows, put
\begin{align}
\ww_{n,k}&:=\phi_{1}^{\frac12\binom{n-k}{2}}\,\phi_{2}^{\frac12\binom{k}{2}}\,\Rbin{n}{k}^{\frac12},\qquad
(1\oplus u)^{n}_{\mathcal{R}(p,q)}=\sum_{k=0}^{n}\ww_{n,k}^{2}\,u^{k},\qquad
\ket{z}_{n}=\frac{\sum_{k=0}^{n}\ww_{n,k}\,z^{k}\,\DS{n}{k}}{\sqrt{(1\oplus|z|^{2})^{n}_{\mathcal{R}(p,q)}}},\label{eq:ww}
\end{align}
and $\partial_{\mathcal{R}(p,q),u}$ is the derivative \eqref{eq:def-deriv} acting on the variable $u$, so that $\partial_{\mathcal{R}(p,q),u}\,u^{k}=\pn{k}\,u^{k-1}$.

\begin{theorem}[Diagonal representation by the deformed derivative]\label{thm:diag-rep}
Suppose $\Hphi$, $n\in\mathbb{N}$, $0\leq k,l\leq n$, $x,y>0$, and let $\rho=\sum_{k,l=0}^{n}\rho_{kl}\,\DS{n}{k}\DB{n}{l}$ be an operator on $\mathfrak{D}_{n}$. Then
\begin{align}
\DS{n}{k}\DB{n}{l}&=\frac{\big(\partial_{\mathcal{R}(p,q),r}\big)^{k+l}}{\pf{k+l}\,\ww_{n,k}\,\ww_{n,l}}\bigg\{\frac{(1\oplus r^{2})^{n}_{\mathcal{R}(p,q)}}{2\pi}\int_{0}^{2\pi}e^{\mathrm{i}(l-k)\theta}\,\big|re^{\mathrm{i}\theta}\big\rangle\big\langle re^{\mathrm{i}\theta}\big|\,d\theta\bigg\}_{r=0},\label{eq:dr1}\\
\rho&=\sum_{k,l=0}^{n}\frac{\rho_{kl}\,\big(\partial_{\mathcal{R}(p,q),r}\big)^{k+l}}{\pf{k+l}\,\ww_{n,k}\,\ww_{n,l}}\bigg\{\frac{(1\oplus r^{2})^{n}_{\mathcal{R}(p,q)}}{2\pi}\int_{0}^{2\pi}e^{\mathrm{i}(l-k)\theta}\,\big|re^{\mathrm{i}\theta}\big\rangle\big\langle re^{\mathrm{i}\theta}\big|\,d\theta\bigg\}_{r=0},\label{eq:dr2}\\
\rho_{n;x,y}&=\sum_{k=0}^{n}\frac{\phi_{1}^{(n-k)(x+y)+k}\,\phi_{2}^{k(x+y)}}{\pf{k}}\,\frac{\BB(x+k,y+n-k)}{\BB(x,y)}\;\big(\partial_{\mathcal{R}(p,q),u}\big)^{k}\Big\{\Pi_{n}(u)\Big\}_{u=0}\label{eq:dr3}\\
&=\sum_{k=0}^{n}\frac{\phi_{1}^{k(1-y)-(n-k)(y+n-2)}\,\phi_{2}^{yk-\binom{k}{2}}}{\pf{k}}\,\frac{\BR(x+k,y+n-k)}{\BR(x,y)}\;\big(\partial_{\mathcal{R}(p,q),u}\big)^{k}\Big\{\Pi_{n}(u)\Big\}_{u=0},\label{eq:dr4}\\
\Pi_{n}(u)&:=\frac{(1\oplus u)^{n}_{\mathcal{R}(p,q)}}{2\pi}\int_{0}^{2\pi}\big|\sqrt{u}\,e^{\mathrm{i}\theta}\big\rangle\big\langle\sqrt{u}\,e^{\mathrm{i}\theta}\big|\,d\theta,\qquad u\geq0 .\label{eq:dr5}
\end{align}
\end{theorem}
{\it Proof.}
By \eqref{eq:ww}, the unnormalized dyadic product and its angular integral are
\begin{align*}
(1\oplus r^{2})^{n}_{\mathcal{R}(p,q)}\,\big|re^{\mathrm{i}\theta}\big\rangle\big\langle re^{\mathrm{i}\theta}\big|&=\sum_{a,b=0}^{n}\ww_{n,a}\,\ww_{n,b}\,r^{a+b}\,e^{\mathrm{i}(a-b)\theta}\,\DS{n}{a}\DB{n}{b},\\
\frac{(1\oplus r^{2})^{n}_{\mathcal{R}(p,q)}}{2\pi}\int_{0}^{2\pi}e^{\mathrm{i}(l-k)\theta}\,\big|re^{\mathrm{i}\theta}\big\rangle\big\langle re^{\mathrm{i}\theta}\big|\,d\theta&=\sum_{\substack{0\leq a,b\leq n\\ a-b=k-l}}\ww_{n,a}\,\ww_{n,b}\,r^{a+b}\,\DS{n}{a}\DB{n}{b} .
\end{align*}
Put $a=k+t$ and $b=l+t$, with $t\geq-\min(k,l)$. The power of $r$ is $r^{k+l+2t}$, and
\begin{align*}
\big(\partial_{\mathcal{R}(p,q),r}\big)^{k+l}\,r^{k+l+2t}\Big|_{r=0}&=
\begin{cases}
0&\text{if $t<0$,}\\
\pn{k+l}\,\pn{k+l-1}\cdots\pn{1}=\pf{k+l}&\text{if $t=0$,}\\
\dfrac{\pf{k+l+2t}}{\pf{2t}}\,r^{2t}\Big|_{r=0}=0&\text{if $t>0$.}
\end{cases}
\end{align*}
Only the term $t=0$ survives: $\big(\partial_{\mathcal{R}(p,q),r}\big)^{k+l}\{\cdots\}_{r=0}=\pf{k+l}\,\ww_{n,k}\,\ww_{n,l}\,\DS{n}{k}\DB{n}{l}$, which is \eqref{eq:dr1}, and \eqref{eq:dr2} follows by linearity. For $k=l$, taking $u=r^{2}$ as variable, $\Pi_{n}(u)=\sum_{a}\ww_{n,a}^{2}u^{a}\DS{n}{a}\DB{n}{a}$, so
\begin{align*}
\DS{n}{k}\DB{n}{k}&=\frac{1}{\pf{k}\,\ww_{n,k}^{2}}\,\big(\partial_{\mathcal{R}(p,q),u}\big)^{k}\Big\{\Pi_{n}(u)\Big\}_{u=0},\\
\rho_{n;x,y}&=\sum_{k=0}^{n}\frac{\pi_{n;x,y}(k)}{\pf{k}\,\ww_{n,k}^{2}}\,\big(\partial_{\mathcal{R}(p,q),u}\big)^{k}\Big\{\Pi_{n}(u)\Big\}_{u=0} .
\end{align*}
With \eqref{eq:bayes2} and $\ww_{n,k}^{2}=\phi_{1}^{\binom{n-k}{2}}\phi_{2}^{\binom{k}{2}}\Rbins{n}{k}$, and then with \eqref{eq:bayes1},
\begin{align*}
\frac{\pi_{n;x,y}(k)}{\ww_{n,k}^{2}}&=\phi_{1}^{(n-k)(x+y)+k}\,\phi_{2}^{k(x+y)}\,\frac{\BB(x+k,y+n-k)}{\BB(x,y)},\\
\frac{\pi_{n;x,y}(k)}{\ww_{n,k}^{2}}&=\phi_{1}^{k(1-y)-(n-k)(y+k)-\frac{(n-k)(n-k-3)}{2}-\frac{(n-k)(n-k-1)}{2}}\,\phi_{2}^{yk-\binom{k}{2}}\,\frac{\BR(x+k,y+n-k)}{\BR(x,y)},
\end{align*}
and $(n-k)(y+k)+(n-k)(n-k-2)=(n-k)(y+n-2)$. \hfill\(\Box\)

The density operator of the gas with random fugacity is thus a deformed Taylor expansion of the coherent projector, whose coefficients are quotients of deformed beta functions. Both kinds give the same operator, in two different gauges. Here are its physical properties.

\begin{proposition}[Properties of the density operator]\label{prop:dens-prop}
Suppose $\Hphi$, $n\in\mathbb{N}$, $x,y>0$, $a>0$, $r\in\mathbb{N}$, $z\in\mathbb{C}$ and $\tau\in\mathbb{R}$. Then, on $\mathfrak{D}_{n}$,
\begin{align}
\rho_{n;x,y}&=\rho_{n;x,y}^{*}>0,\qquad \mathrm{Tr}\,\rho_{n;x,y}=1,\qquad \rho_{n;x,y}^{\,a}=\sum_{k=0}^{n}\pi_{n;x,y}(k)^{a}\,\DS{n}{k}\DB{n}{k},\label{eq:dp1}\\
\mathrm{Tr}\,\rho_{n;x,y}^{2}&=\sum_{k=0}^{n}\bigg(\phi_{1}^{(n-k)(x+y)+k}\,\phi_{2}^{k(x+y)}\,\ww_{n,k}^{2}\,\frac{\BB(x+k,y+n-k)}{\BB(x,y)}\bigg)^{2}\in\Big[\frac{1}{n+1},1\Big),\label{eq:dp2}\\
\mathrm{Tr}\big(\rho_{n;x,y}\,[\SN]_{r,\fq}\big)&=[n]_{r,\fq}\;\phi_{2}^{\,ry}\,\frac{\Pch{\pn{x}}{r}}{\Pch{\pn{x+y}}{r}}=[n]_{r,\fq}\,\big(\phi_{2}^{y}\phi_{1}^{1-y}\big)^{r}\,\frac{\BR(x+r,y)}{\BR(x,y)},\label{eq:dp3}\\
e^{-\mathrm{i}\tau\delta\SN}\,\ket{z}_{n}&=\ket{e^{-\mathrm{i}\tau\delta}z}_{n},\qquad e^{-\mathrm{i}\tau\delta\SN}\,\rho_{n;x,y}\,e^{\mathrm{i}\tau\delta\SN}=\rho_{n;x,y},\label{eq:dp4}\\
\mathrm{Tr}\big(\rho_{n;x,y}\,\SP\SM\big)&=\sum_{k=0}^{n}\pi_{n;x,y}(k)\,\pn{k}\,\pn{n-k+1},\qquad \mathrm{Tr}\big(\rho_{n;x,y}\,\SPM\big)=0 .\label{eq:dp5}
\end{align}
\end{proposition}
{\it Proof.}
Relations \eqref{eq:dp1} are the spectral decomposition \eqref{eq:rho}, with $\pi_{n;x,y}(k)>0$. For \eqref{eq:dp2}, one takes the value of $\pi_{n;x,y}(k)$ obtained above; the lower bound is the Cauchy-Schwarz inequality $1=\big(\sum_{k}\pi_{n;x,y}(k)\big)^{2}\leq(n+1)\sum_{k}\pi_{n;x,y}(k)^{2}$. For \eqref{eq:dp3}, given $w$, $k_{n}$ has law $b^{(1)}_{n,w}$ and, with $[k]_{r,\fq}\qbins{n}{k}=[n]_{r,\fq}\qbins{n-r}{k-r}$,
\begin{align*}
\EE\big([k_{n}]_{r,\fq}\,|\,w\big)&=[n]_{r,\fq}\sum_{k=r}^{n}\qbin{n-r}{k-r}\,w^{k}\,(w;\fq)_{n-k}\\
&=[n]_{r,\fq}\,w^{r}\sum_{k'=0}^{n-r}\qbin{n-r}{k'}\,w^{k'}\,(w;\fq)_{n-r-k'}\\
&=[n]_{r,\fq}\,w^{r},
\end{align*}
the last sum being that of the law $b^{(1)}_{n-r,w}$. Since $w=\phi_{2}^{y}\phi_{1}^{1-y}T$, \eqref{eq:moments1} concludes. The evolution \eqref{eq:dp4} is read off \eqref{eq:coh-exp}, since $e^{-\mathrm{i}\tau\delta\SN}\DS{n}{k}=e^{-\mathrm{i}\tau\delta k}\DS{n}{k}$, and $\rho_{n;x,y}$ is a function of $\SN$ on $\mathfrak{D}_{n}$. Finally, \eqref{eq:Sminus} gives $\SP\SM\DS{n}{k}=\pn{k}\pn{n-k+1}\DS{n}{k}$, and $\SPM$ change $\SN$. \hfill\(\Box\)

Resolution \eqref{eq:resolution} contains the factor $\fq^{-\SN}$. A change of scale removes it and gives an ordinary positive measure, on which everything else depends.

\begin{definition}[Coherent measure]\label{def:omega}
Suppose $\Hphi$ and $n\in\mathbb{N}$. The measure $\omega_{n}$ on $\mathbb{C}$ is carried by the circles $|z|^{2}=\fq^{1+l}$, $l\in\mathbb{Z}$, and defined by
\begin{align}
\int f\,d\omega_{n}&:=\sum_{l\in\mathbb{Z}}\omega_{n}(l)\,\frac{1}{2\pi}\int_{0}^{2\pi}f\big(\fq^{\frac{1+l}{2}}e^{\mathrm{i}\theta}\big)\,d\theta,\qquad
\omega_{n}(l):=\frac{\pn{n+1}\,(1+\fq^{1+l})}{\phi_{1}^{n}+\phi_{2}^{n}\,\fq^{1+l}}\;\PP(L_{1,1}=l) .\label{eq:def-omega}
\end{align}
\end{definition}

\begin{theorem}[Resolution of the identity and beta law]\label{thm:omega}
Suppose $\Hphi$, $n\in\mathbb{N}$, $0\leq k\leq n$ and $l\in\mathbb{Z}$. Then
\begin{align}
\omega_{n}(l)\;b^{(2)}_{n,\fq^{1+l}}(k)&=\PP\big(L_{1+k,\,1+n-k}=l\big),\label{eq:om1}\\
\int\ket{z}\bra{z}\,d\omega_{n}(z)&=P_{\mathfrak{D}_{n}},\qquad \int d\omega_{n}=n+1 .\label{eq:om2}
\end{align}
\end{theorem}
{\it Proof.}
Put $\zeta=\fq^{2+l}=\fq\cdot\fq^{1+l}$. Since $(-\fq^{1+l};\fq)_{n}=(1+\fq^{1+l})(-\zeta;\fq)_{n-1}$ and $(-\zeta;\fq)_{n}=(-\zeta;\fq)_{n-1}(1+\fq^{n}\fq^{1+l})$,
\begin{align*}
b^{(2)}_{n,\fq^{1+l}}(k)&=\qbin{n}{k}\,\frac{\fq^{\binom{k}{2}}\,\fq^{(1+l)k}}{(-\fq^{1+l};\fq)_{n}}\\
&=\qbin{n}{k}\,\fq^{\binom{k}{2}}\,\fq^{-k}\zeta^{k}\;\frac{1+\fq^{n}\fq^{1+l}}{(1+\fq^{1+l})\,(-\zeta;\fq)_{n}}\\
&=\fq^{-k}\,\frac{1+\fq^{n}\fq^{1+l}}{1+\fq^{1+l}}\;b^{(2)}_{n,\zeta}(k) .
\end{align*}
With $\omega_{n}(l)=[n+1]_{\fq}\,\frac{1+\fq^{1+l}}{1+\fq^{n}\fq^{1+l}}\,\PP(L_{1,1}=l)$ and $\pi_{n;1,1}(k)=\fq^{k}/[n+1]_{\fq}$,
\begin{align*}
\omega_{n}(l)\,b^{(2)}_{n,\fq^{1+l}}(k)&=\frac{[n+1]_{\fq}}{\fq^{k}}\;b^{(2)}_{n,\zeta}(k)\,\PP(L_{1,1}=l)=\frac{b^{(2)}_{n,\zeta}(k)\,\PP(L_{1,1}=l)}{\pi_{n;1,1}(k)} .
\end{align*}
For $x=y=1$, $\zeta=\fq^{x+y+l}$ is the fugacity of Theorem~\ref{thm:FD-urn} when $L_{1,1}=l$; the quotient is therefore the law of $L_{1,1}$ given $k_{n}=k$, that is, the law of $L_{1+k,1+n-k}$ (Theorem~\ref{thm:FD-bayes}). This is \eqref{eq:om1}. Integration over $\theta$ removes the off-diagonal terms of $\ket{z}\bra{z}$, and the sum over $l$ of \eqref{eq:om1} equals $1$ for each $k$:
\begin{align*}
\int\ket{z}\bra{z}\,d\omega_{n}(z)&=\sum_{k=0}^{n}\Big(\sum_{l\in\mathbb{Z}}\omega_{n}(l)\,b^{(2)}_{n,\fq^{1+l}}(k)\Big)\DS{n}{k}\DB{n}{k}=\sum_{k=0}^{n}\DS{n}{k}\DB{n}{k}=P_{\mathfrak{D}_{n}} .
\end{align*}
The trace gives the total mass $n+1$. \hfill\(\Box\)

Relation \eqref{eq:om1} is the key to the entropies of Subsection~\ref{subsec:ent-kernel}: seen through the coherent states, each level of the multiplet is a deformed beta law of the second kind. It also gives, without computation, the Berezin-Toeplitz quantization of radial functions.

\begin{theorem}[Quantization of radial functions and $P$ function]\label{thm:toeplitz}
Suppose $\Hphi$, $n\in\mathbb{N}$, $x,y>0$ and $f:[0,\infty)\to\mathbb{C}$ bounded, and put $\mathsf{A}_{f}:=\int f(|z|^{2})\ket{z}\bra{z}\,d\omega_{n}(z)$. Then
\begin{align}
\mathsf{A}_{f}&=\sum_{k=0}^{n}\EE\big[f\big(\fq^{1+L_{1+k,1+n-k}}\big)\big]\,\DS{n}{k}\DB{n}{k},\label{eq:toe1}\\
\DB{n}{k}\,\mathsf{A}_{|z|^{2}}\,\DS{n}{k}&=\fq^{-k}\,\frac{[k+1]_{\fq}}{[n-k]_{\fq}}=\frac{\phi_{1}^{\,n-k-1}}{\phi_{2}^{\,k}}\,\frac{\pn{k+1}}{\pn{n-k}},\qquad 0\leq k\leq n-1,\label{eq:toe2}\\
\rho_{n;x,y}&=\int P_{x,y}(z)\,\ket{z}\bra{z}\,d\omega_{n}(z),\nn\\
&\qquad P_{x,y}(z):=\frac{\PP\big(L_{x,y}=l+1-x-y\big)}{\omega_{n}(l)}\geq0\ \ (|z|^{2}=\fq^{1+l}),\label{eq:toe3}
\end{align}
the last relation assuming $x+y\in\mathbb{N}$.
\end{theorem}
{\it Proof.}
Relation \eqref{eq:toe1} is \eqref{eq:om1} multiplied by $f(\fq^{1+l})$ and summed over $l$. For \eqref{eq:toe2}, which extends to $f(t)=t$ as long as the series converges, \eqref{eq:L-mellin} with $u=1<1+n-k$ and \eqref{eq:II-K} give
\begin{align*}
\EE\big[\fq^{1+L_{1+k,1+n-k}}\big]&=\fq\;\frac{\Kq(2+k)}{\Kq(1+k)}\cdot\frac{(\fq^{1+k};\fq)_{\infty}}{(\fq^{2+k};\fq)_{\infty}}\cdot\frac{(\fq^{1+n-k};\fq)_{\infty}}{(\fq^{n-k};\fq)_{\infty}}\\
&=\fq\cdot\fq^{-1-k}\cdot\frac{1-\fq^{1+k}}{1-\fq^{n-k}}\\
&=\fq^{-k}\,\frac{[k+1]_{\fq}}{[n-k]_{\fq}} .
\end{align*}
Finally, in \eqref{eq:rho}, $\zeta=\fq^{x+y+L}$ takes the values $\fq^{1+l}$ with $l=L+x+y-1\in\mathbb{Z}$, and one divides the law of $l$ by $\omega_{n}(l)>0$. \hfill\(\Box\)

The $P$ function of $\rho_{n;x,y}$ is a genuine probability density with respect to $\omega_{n}$: in the sense of quantum optics, the state is classical. The states $\DS{n}{k}\DB{n}{k}$, $1\leq k\leq n-1$, admit no representation of this type, as Theorem~\ref{thm:hankel} will show. The last result of this subsection compares the fluctuations.

\begin{proposition}[Statistics of the number of up spins]\label{prop:mandel}
Suppose $\Hphi$, $n\in\mathbb{N}$, $x,y>0$, $z\neq0$, $t>0$, and put $\rho_{i}(\zeta)=\frac{\zeta\phi_{2}^{i}}{\phi_{1}^{i}+\zeta\phi_{2}^{i}}$. The Mandel parameter $\Theta_{\mathrm{M}}:=\frac{\langle\SN^{2}\rangle-\langle\SN\rangle^{2}-\langle\SN\rangle}{\langle\SN\rangle}$ satisfies
\begin{align}
\bra{z}\,t^{\SN}\ket{z}&=\frac{(1\oplus t|z|^{2})^{n}_{\mathcal{R}(p,q)}}{(1\oplus|z|^{2})^{n}_{\mathcal{R}(p,q)}},\qquad
\Theta_{\mathrm{M}}(\ket{z})=-\frac{\sum_{i=0}^{n-1}\rho_{i}(|z|^{2})^{2}}{\sum_{i=0}^{n-1}\rho_{i}(|z|^{2})}\in(-1,0),\label{eq:mandel1}\\
\Theta_{\mathrm{M}}(\rho_{n;x,y})&=\frac{\mathrm{Var}\big[\sum_{i=0}^{n-1}\rho_{i}(\zeta)\big]-\sum_{i=0}^{n-1}\EE\big[\rho_{i}(\zeta)^{2}\big]}{\sum_{i=0}^{n-1}\EE[\rho_{i}(\zeta)]},\qquad \zeta=\fq^{x+y+L_{x,y}} .\label{eq:mandel2}
\end{align}
\end{proposition}
{\it Proof.}
Since $t^{\SN}\DS{n}{k}=t^{k}\DS{n}{k}$, the first relation is the sum $\sum_{k}\ww_{n,k}^{2}(t|z|^{2})^{k}$. In the state $\ket{z}$, $\SN$ has the law of a sum of independent Bernoulli variables with parameters $\rho_{i}(|z|^{2})$, so $\langle\SN^{2}\rangle-\langle\SN\rangle^{2}=\sum_{i}\rho_{i}-\sum_{i}\rho_{i}^{2}$. For $\rho_{n;x,y}$, one uses \eqref{eq:var-superF}. \hfill\(\Box\)

The spin coherent states are therefore always sub-Poissonian, a signature of the Pauli exclusion, while the beta fluctuation of the fugacity adds a term of opposite sign.

Let us finally give the complete construction for the small chains, step by step, together with the expression of the density operator through the ladder operators. This is the matrix representation of \cite{LankpetreAremuaBukweliAdewi2026}, carried over to spins.

\begin{theorem}[Matrix representation and ladder operators]\label{thm:matrix}
Suppose $\Hphi$, $n\in\mathbb{N}$, $x,y>0$. Then, with $\ket{0_{n}}:=\ket{0\cdots0}$ and in the basis $(\ket{00},\ket{10},\ket{01},\ket{11})$ for $n=2$,
\begin{align}
\rho_{n;x,y}&=\sum_{k=0}^{n}\frac{\pf{n-k}}{\pf{n}\,\pf{k}}\,\pi_{n;x,y}(k)\,(\SP)^{k}\,\ket{0_{n}}\bra{0_{n}}\,(\SM)^{k},\label{eq:mat1}\\
\rho_{1;x,y}&=\frac{1}{\pn{x+y}}\begin{pmatrix}\phi_{1}^{x}\,\pn{y}&0\\0&\phi_{2}^{y}\,\pn{x}\end{pmatrix},\label{eq:mat2}\\
\rho_{2;x,y}&=\begin{pmatrix}
\pi_{2;x,y}(0)&0&0&0\\
0&\phi_{1}\,\mathsf{c}&\sqrt{\phi_{1}\phi_{2}}\;\mathsf{c}&0\\
0&\sqrt{\phi_{1}\phi_{2}}\;\mathsf{c}&\phi_{2}\,\mathsf{c}&0\\
0&0&0&\pi_{2;x,y}(2)\end{pmatrix},\qquad \mathsf{c}:=\frac{\phi_{1}^{x}\,\phi_{2}^{y}\,\pn{x}\,\pn{y}}{\pn{x+y}\,\pn{x+y+1}},\label{eq:mat3}\\
\pi_{2;x,y}(0)&=\frac{\phi_{1}^{2x}\,\pn{y}\,\pn{y+1}}{\pn{x+y}\,\pn{x+y+1}},\qquad \pi_{2;x,y}(2)=\frac{\phi_{2}^{2y}\,\pn{x}\,\pn{x+1}}{\pn{x+y}\,\pn{x+y+1}} .\label{eq:mat4}
\end{align}
\end{theorem}
{\it Proof.}
By \eqref{eq:Spower}, $\DS{n}{k}=\sqrt{\pf{n-k}/(\pf{n}\,\pf{k})}\,(\SP)^{k}\ket{0_{n}}$, and $\DB{n}{k}$ follows by adjunction, whence \eqref{eq:mat1}. For $n=1$, $\ww_{1,0}^{2}=\ww_{1,1}^{2}=1$, and the unnormalized projector is
\begin{align*}
(1+r^{2})\,\big|re^{\mathrm{i}\theta}\big\rangle\big\langle re^{\mathrm{i}\theta}\big|&=\ket{0}\bra{0}+re^{\mathrm{i}\theta}\ket{1}\bra{0}+re^{-\mathrm{i}\theta}\ket{0}\bra{1}+r^{2}\ket{1}\bra{1},\\
\Pi_{1}(u)&=\ket{0}\bra{0}+u\,\ket{1}\bra{1},\\
\Pi_{1}(u)\big|_{u=0}&=\ket{0}\bra{0},\qquad \partial_{\mathcal{R}(p,q),u}\Pi_{1}(u)\big|_{u=0}=\pn{1}\,\ket{1}\bra{1}=\ket{1}\bra{1} .
\end{align*}
The weights $\pi_{1;x,y}(0)=\phi_{1}^{x}\pn{y}/\pn{x+y}$ and $\pi_{1;x,y}(1)=\phi_{2}^{y}\pn{x}/\pn{x+y}$ give \eqref{eq:mat2}. For $n=2$, $\ww_{2,0}^{2}=\phi_{1}$, $\ww_{2,1}^{2}=\pn{2}$, $\ww_{2,2}^{2}=\phi_{2}$, so
\begin{align*}
\Pi_{2}(u)&=\phi_{1}\,\DS{2}{0}\DB{2}{0}+\pn{2}\,u\,\DS{2}{1}\DB{2}{1}+\phi_{2}\,u^{2}\,\DS{2}{2}\DB{2}{2},\\
\Pi_{2}(u)\big|_{u=0}&=\phi_{1}\,\ket{00}\bra{00},\\
\partial_{\mathcal{R}(p,q),u}\Pi_{2}(u)\big|_{u=0}&=\pn{2}\,\DS{2}{1}\DB{2}{1}+\phi_{2}\,\pn{2}\,u\,\DS{2}{2}\DB{2}{2}\big|_{u=0}=\pn{2}\,\DS{2}{1}\DB{2}{1},\\
\big(\partial_{\mathcal{R}(p,q),u}\big)^{2}\Pi_{2}(u)\big|_{u=0}&=\phi_{2}\,\pn{2}\,\pn{1}\,\DS{2}{2}\DB{2}{2}=\phi_{2}\,\pf{2}\,\ket{11}\bra{11} .
\end{align*}
The P\'olya law reads, with $\pn{a}=\phi_{1}^{a-1}[a]_{\fq}$,
\begin{align*}
\pi_{2;x,y}(0)&=\frac{[y]_{\fq}\,[y+1]_{\fq}}{[x+y]_{\fq}\,[x+y+1]_{\fq}}=\phi_{1}^{2x}\,\frac{\pn{y}\,\pn{y+1}}{\pn{x+y}\,\pn{x+y+1}},\\
\pi_{2;x,y}(1)&=[2]_{\fq}\,\fq^{y}\,\frac{[x]_{\fq}\,[y]_{\fq}}{[x+y]_{\fq}\,[x+y+1]_{\fq}}=\pn{2}\,\phi_{1}^{x}\,\phi_{2}^{y}\,\frac{\pn{x}\,\pn{y}}{\pn{x+y}\,\pn{x+y+1}},\\
\pi_{2;x,y}(2)&=\fq^{2y}\,\frac{[x]_{\fq}\,[x+1]_{\fq}}{[x+y]_{\fq}\,[x+y+1]_{\fq}}=\phi_{2}^{2y}\,\frac{\pn{x}\,\pn{x+1}}{\pn{x+y}\,\pn{x+y+1}},
\end{align*}
and $\DS{2}{1}=\big(\sqrt{\phi_{1}}\,\ket{10}+\sqrt{\phi_{2}}\,\ket{01}\big)/\sqrt{\pn{2}}$ by \eqref{eq:def-dicke}, so
\begin{align*}
\pn{2}\,\DS{2}{1}\DB{2}{1}&=\phi_{1}\ket{10}\bra{10}+\sqrt{\phi_{1}\phi_{2}}\,\big(\ket{10}\bra{01}+\ket{01}\bra{10}\big)+\phi_{2}\ket{01}\bra{01},
\end{align*}
which fills the central block of \eqref{eq:mat3}. \hfill\(\Box\)

Matrix \eqref{eq:mat3} shows where quantum coherence is located: off the diagonal, it only links $\ket{10}$ and $\ket{01}$, with the amplitude $\sqrt{\phi_{1}\phi_{2}}$, the geometric mean of the two deformation functions.

\section{Reproducing kernel and two-point density operator}\label{sec:B-ker}

\emph{The inner product of two coherent states is a reproducing kernel. We establish its properties, construct with it the density operator attached to two points $z$ and $z'$, and identify the resulting functions with hypergeometric series.}

\subsection{Reproducing kernel and density operator}\label{subsec:kernel}

The measure $\omega_{n}$ makes $\mathfrak{D}_{n}$ a reproducing kernel Hilbert space \cite{Aronszajn1950}. We study this kernel, its deformed derivative and its geometry, and then express it by means of the density operator, and conversely.

\begin{definition}[Reproducing kernel and density function]\label{def:kernel}
Suppose $\Hphi$ and $n\in\mathbb{N}$. For $z,z'\in\mathbb{C}$, $\psi\in\mathfrak{D}_{n}$ and an operator $A$ on $\mathfrak{D}_{n}$, put
\begin{align}
\KK_{n}(z',z)&:=\braket{z'}{z},\qquad \psi(z):=\braket{z}{\psi},\qquad A(z',z):=\bra{z'}A\ket{z},\qquad \QQ_{A}(z):=A(z,z) .\label{eq:def-kernel}
\end{align}
When $A=\rho$ is a density operator, $\rho(z',z)$ is its density function and $\QQ_{\rho}$ its Husimi function.
\end{definition}

\begin{theorem}[Properties of the kernel]\label{thm:kernel}
Suppose $\Hphi$, $n,m,N\in\mathbb{N}$, $z,z',z_{1},\ldots,z_{N}\in\mathbb{C}$, $c_{1},\ldots,c_{N}\in\mathbb{C}$ and $\psi\in\mathfrak{D}_{n}$. Then
\begin{align}
\KK_{n}(z',z)&=\frac{(1\oplus\bar{z}'z)^{n}_{\mathcal{R}(p,q)}}{\sqrt{(1\oplus|z'|^{2})^{n}_{\mathcal{R}(p,q)}\,(1\oplus|z|^{2})^{n}_{\mathcal{R}(p,q)}}}=\overline{\KK_{n}(z,z')},\label{eq:ker1}\\
\KK_{n}(z,z)&=1,\qquad |\KK_{n}(z',z)|\leq1,\qquad |\KK_{n}(z',z)|=1\iff z=z',\label{eq:ker2}\\
\sum_{a,b=1}^{N}\bar{c}_{a}\,c_{b}\,\KK_{n}(z_{a},z_{b})&\geq0,\label{eq:ker3}\\
\int\KK_{n}(z',v)\,\KK_{n}(v,z)\,d\omega_{n}(v)&=\KK_{n}(z',z),\qquad \int\KK_{n}(z,v)\,\psi(v)\,d\omega_{n}(v)=\psi(z),\label{eq:ker4}\\
\int|\KK_{n}(z',z)|^{2}\,d\omega_{n}(z)&=1,\qquad \iint|\KK_{n}(z',z)|^{2}\,d\omega_{n}(z)\,d\omega_{n}(z')=n+1,\label{eq:ker5}\\
\KK_{n+m}(z',z)&=\KK_{n}(z',z)\;\KK_{m}\big(\fq^{\frac n2}z',\fq^{\frac n2}z\big),\label{eq:ker6}\\
\KK_{n}(z',z)=0&\iff \bar{z}'z\in\Big\{-\Big(\frac{\phi_{1}}{\phi_{2}}\Big)^{i}:\ 0\leq i\leq n-1\Big\}.\label{eq:ker7}
\end{align}
\end{theorem}
{\it Proof.}
Form \eqref{eq:ker1} is \eqref{eq:coh-overlap}. For \eqref{eq:ker2}, the kernel is the product over $i$ of the factors
\begin{align*}
\frac{1+\fq^{i}\bar{z}'z}{\sqrt{(1+\fq^{i}|z'|^{2})(1+\fq^{i}|z|^{2})}},\qquad
\big|1+\fq^{i}\bar{z}'z\big|^{2}&=(1+\fq^{i}|z'|^{2})(1+\fq^{i}|z|^{2})-\fq^{i}|z-z'|^{2},
\end{align*}
of modulus at most $1$, with equality if and only if $z=z'$. Form \eqref{eq:ker3} is $\big\|\sum_{b}c_{b}\ket{z_{b}}\big\|^{2}$. Inserting $\int\ket{v}\bra{v}\,d\omega_{n}(v)=P_{\mathfrak{D}_{n}}$ in $\braket{z'}{z}$ and in $\braket{z}{\psi}$:
\begin{align*}
\braket{z'}{z}&=\bra{z'}P_{\mathfrak{D}_{n}}\ket{z}=\int\braket{z'}{v}\,\braket{v}{z}\,d\omega_{n}(v),\qquad
\psi(z)=\bra{z}P_{\mathfrak{D}_{n}}\ket{\psi}=\int\braket{z}{v}\,\braket{v}{\psi}\,d\omega_{n}(v) .
\end{align*}
For $z'=z$ one gets the first relation of \eqref{eq:ker5}, and a second integration gives the mass $n+1$. Factorization \eqref{eq:ker6} comes from $(1\oplus u)^{n+m}_{\mathcal{R}(p,q)}=(1\oplus u)^{n}_{\mathcal{R}(p,q)}\prod_{i=0}^{m-1}(\phi_{1}^{n+i}+\phi_{2}^{n+i}u)$, where the second product equals $\phi_{1}^{nm}(1\oplus\fq^{n}u)^{m}_{\mathcal{R}(p,q)}$; the power $\phi_{1}^{nm}$ disappears from the quotient. Finally, the numerator vanishes if and only if $\phi_{1}^{i}+\phi_{2}^{i}\bar{z}'z=0$ for some $i$. \hfill\(\Box\)

Factorization \eqref{eq:ker6} says that the kernel of a chain is the product of the kernels of its blocks, the second being seen at the fugacity reduced by the Boltzmann factor $\fq^{n}$. The zeros form a geometric progression: two coherent states are orthogonal when the product $\bar{z}'z$ of their parameters is, up to sign, a nonpositive power of $\fq$, with opposite phases.

\begin{proposition}[Deformed derivative of the kernel]\label{prop:ker-deriv}
Suppose $\Hphi$, $n\in\mathbb{N}$, $0\leq r\leq n$ and $u,z,z'\in\mathbb{C}$. Then
\begin{align}
\big(\partial_{\mathcal{R}(p,q),u}\big)^{r}\,(1\oplus u)^{n}_{\mathcal{R}(p,q)}&=\frac{\pf{n}}{\pf{n-r}}\,\phi_{2}^{\binom r2}\,(1\oplus\phi_{2}^{r}u)^{n-r}_{\mathcal{R}(p,q)},\label{eq:kd1}\\
\ww_{n,k}^{2}&=\frac{1}{\pf{k}}\big(\partial_{\mathcal{R}(p,q),u}\big)^{k}(1\oplus u)^{n}_{\mathcal{R}(p,q)}\Big|_{u=0},\label{eq:kd2}\\
\bra{z'}\,[\SN]_{r,\mathcal{R}(p,q)}\,\ket{z}&=\frac{\pf{n}\,\phi_{2}^{\binom r2}}{\pf{n-r}}\,(\bar{z}'z)^{r}\,\frac{(1\oplus\phi_{2}^{r}\bar{z}'z)^{n-r}_{\mathcal{R}(p,q)}}{\sqrt{(1\oplus|z'|^{2})^{n}_{\mathcal{R}(p,q)}\,(1\oplus|z|^{2})^{n}_{\mathcal{R}(p,q)}}} .\label{eq:kd3}
\end{align}
\end{proposition}
{\it Proof.}
For $r=1$, with $\pn{k}\Rbins{n}{k}=\pn{n}\Rbins{n-1}{k-1}$, $\binom{n-k}{2}=\binom{(n-1)-(k-1)}{2}$ and $\binom{k}{2}=\binom{k-1}{2}+(k-1)$,
\begin{align*}
\partial_{\mathcal{R}(p,q),u}(1\oplus u)^{n}_{\mathcal{R}(p,q)}&=\sum_{k=1}^{n}\phi_{1}^{\binom{n-k}{2}}\phi_{2}^{\binom{k}{2}}\,\Rbin{n}{k}\,\pn{k}\,u^{k-1}\\
&=\pn{n}\sum_{k=1}^{n}\phi_{1}^{\binom{(n-1)-(k-1)}{2}}\phi_{2}^{\binom{k-1}{2}}\,\Rbin{n-1}{k-1}\,(\phi_{2}u)^{k-1}\\
&=\pn{n}\,(1\oplus\phi_{2}u)^{n-1}_{\mathcal{R}(p,q)} .
\end{align*}
Since $\partial_{\mathcal{R}(p,q),u}[g(\phi_{2}^{r}u)]=\phi_{2}^{r}(\partial_{\mathcal{R}(p,q)}g)(\phi_{2}^{r}u)$, the step from $r$ to $r+1$ multiplies by $\phi_{2}^{r}\pn{n-r}$ and replaces $(1\oplus\phi_{2}^{r}u)^{n-r}$ by $(1\oplus\phi_{2}^{r+1}u)^{n-r-1}$, whence \eqref{eq:kd1}. Relation \eqref{eq:kd2} reads the coefficient of $u^{k}$. Finally $[\SN]_{r,\mathcal{R}(p,q)}\DS{n}{k}=[k]_{r,\mathcal{R}(p,q)}\DS{n}{k}$ and $u^{r}(\partial_{\mathcal{R}(p,q),u})^{r}u^{k}=[k]_{r,\mathcal{R}(p,q)}u^{k}$, so that the numerator of \eqref{eq:kd3} is $u^{r}(\partial_{\mathcal{R}(p,q),u})^{r}(1\oplus u)^{n}_{\mathcal{R}(p,q)}$ at $u=\bar{z}'z$. \hfill\(\Box\)

We come to the link between the two objects.

\begin{theorem}[The kernel as a function of the density operator]\label{thm:ker-rho}
Suppose $\Hphi$, $n\in\mathbb{N}$, $x,y>0$ and $z,z'\in\mathbb{C}$. Then
\begin{align}
\KK_{n}(z',z)&=\frac{\pn{n+1}}{\phi_{1}^{n}}\,\bra{z'}\,\fq^{-\SN}\rho_{n;1,1}\,\ket{z}=\lim_{a\to0^{+}}\bra{z'}\,\rho_{n;x,y}^{\,a}\,\ket{z},\label{eq:kr1}\\
\KK_{n}(z',z)&=\sum_{k=0}^{n}\frac{\bra{z'}\,\rho_{n;x,y}\,\DS{n}{k}\,\DB{n}{k}\,\rho_{n;x,y}\,\ket{z}}{\pi_{n;x,y}(k)^{2}},\label{eq:kr2}\\
\rho_{n;x,y}(z',z)&=\EE\Big[\frac{1}{2\pi}\int_{0}^{2\pi}\KK_{n}\big(z',\sqrt{\zeta}\,e^{\mathrm{i}\theta}\big)\,\KK_{n}\big(\sqrt{\zeta}\,e^{\mathrm{i}\theta},z\big)\,d\theta\Big],\qquad \zeta=\fq^{x+y+L_{x,y}},\label{eq:kr3}\\
\rho_{n;x,y}(z',z)&=\frac{\displaystyle\sum_{k=0}^{n}\phi_{1}^{(n-k)(x+y)+k}\,\phi_{2}^{k(x+y)}\,\ww_{n,k}^{4}\,\frac{\BB(x+k,y+n-k)}{\BB(x,y)}\,(\bar{z}'z)^{k}}{\sqrt{(1\oplus|z'|^{2})^{n}_{\mathcal{R}(p,q)}\,(1\oplus|z|^{2})^{n}_{\mathcal{R}(p,q)}}},\label{eq:kr4}\\
\rho_{n;1,1}(z',z)&=\frac{\phi_{1}^{n}}{\pn{n+1}}\,\frac{(1\oplus\fq\,\bar{z}'z)^{n}_{\mathcal{R}(p,q)}}{\sqrt{(1\oplus|z'|^{2})^{n}_{\mathcal{R}(p,q)}\,(1\oplus|z|^{2})^{n}_{\mathcal{R}(p,q)}}} .\label{eq:kr5}
\end{align}
\end{theorem}
{\it Proof.}
The first equality in \eqref{eq:kr1} is \eqref{eq:resolution} between $\bra{z'}$ and $\ket{z}$, which belong to $\mathfrak{D}_{n}$. Since $\pi_{n;x,y}(k)>0$ for all $k$, \eqref{eq:dp1} gives $\rho_{n;x,y}^{a}\to P_{\mathfrak{D}_{n}}$ as $a\to0^{+}$. For \eqref{eq:kr2}, $\rho_{n;x,y}\DS{n}{k}=\pi_{n;x,y}(k)\DS{n}{k}$, so the general term is $\braket{z'}{D_{n,k}}\braket{D_{n,k}}{z}$, with sum $\braket{z'}{z}$. Relation \eqref{eq:kr3} is definition \eqref{eq:rho} of $\rho_{n;x,y}$ taken between two coherent states. For \eqref{eq:kr4}, with $\braket{D_{n,k}}{z}=\ww_{n,k}z^{k}/\sqrt{(1\oplus|z|^{2})^{n}_{\mathcal{R}(p,q)}}$,
\begin{align*}
\bra{z'}\rho_{n;x,y}\ket{z}&=\sum_{k=0}^{n}\pi_{n;x,y}(k)\,\braket{z'}{D_{n,k}}\,\braket{D_{n,k}}{z}\\
&=\frac{1}{\sqrt{(1\oplus|z'|^{2})^{n}_{\mathcal{R}(p,q)}\,(1\oplus|z|^{2})^{n}_{\mathcal{R}(p,q)}}}\sum_{k=0}^{n}\pi_{n;x,y}(k)\,\ww_{n,k}^{2}\,(\bar{z}'z)^{k},
\end{align*}
and the value of $\pi_{n;x,y}(k)/\ww_{n,k}^{2}$ was computed in the proof of Theorem~\ref{thm:diag-rep}. For $x=y=1$, $\pi_{n;1,1}(k)=\phi_{1}^{n}\fq^{k}/\pn{n+1}$ and the sum is $(1\oplus\fq\,\bar{z}'z)^{n}_{\mathcal{R}(p,q)}$ up to this factor. \hfill\(\Box\)

For $x=y=1$, the density function is thus the kernel itself, dilated by the Boltzmann factor: $\bar{z}'z$ becomes $\fq\,\bar{z}'z$. For general $x,y$, it is a kernel whose coefficients are weighted by quotients of deformed beta functions.

\begin{theorem}[Self-reproduction, trace and purity]\label{thm:self-rep}
Suppose $\Hphi$, $n\in\mathbb{N}$, $z,z'\in\mathbb{C}$, $r\in\mathbb{N}$, $r\geq2$, $x,y>0$, and let $\rho$ be a density operator and $A,B$ operators on $\mathfrak{D}_{n}$. Then
\begin{align}
\rho(z',z)&=\int\KK_{n}(z',v)\,\rho(v,z)\,d\omega_{n}(v)=\iint\KK_{n}(z',v')\,\rho(v',v)\,\KK_{n}(v,z)\,d\omega_{n}(v')\,d\omega_{n}(v),\label{eq:sr1}\\
\rho&=\iint\rho(v',v)\,\ket{v'}\bra{v}\,d\omega_{n}(v')\,d\omega_{n}(v),\qquad (AB)(z',z)=\int A(z',v)\,B(v,z)\,d\omega_{n}(v),\label{eq:sr2}\\
\mathrm{Tr}\,A&=\int A(z,z)\,d\omega_{n}(z),\qquad \int\QQ_{\rho}\,d\omega_{n}=1,\qquad \mathrm{Tr}\,\rho^{2}=\iint|\rho(v',v)|^{2}\,d\omega_{n}(v')\,d\omega_{n}(v),\label{eq:sr3}\\
\sum_{k=0}^{n}\pi_{n;x,y}(k)^{r}&=\int\!\cdots\!\int\rho_{n;x,y}(v_{1},v_{2})\,\rho_{n;x,y}(v_{2},v_{3})\cdots\rho_{n;x,y}(v_{r},v_{1})\,d\omega_{n}(v_{1})\cdots d\omega_{n}(v_{r}),\label{eq:sr4}\\
|\rho(z',z)|^{2}&\leq\QQ_{\rho}(z')\,\QQ_{\rho}(z),\qquad 0\leq\QQ_{\rho}(z)\leq1 .\label{eq:sr5}
\end{align}
Moreover, the integral operator with kernel $\rho_{n;x,y}(z',z)$ on $L^{2}(\mathbb{C},\omega_{n})$ has as nonzero eigenvalues the $\pi_{n;x,y}(k)$, $0\leq k\leq n$, and its Fredholm determinant is $\prod_{k=0}^{n}(1+t\,\pi_{n;x,y}(k))$.
\end{theorem}
{\it Proof.}
All relations \eqref{eq:sr1}--\eqref{eq:sr2} are obtained by inserting resolution \eqref{eq:om2}, once or twice:
\begin{align*}
\bra{z'}\rho\ket{z}&=\bra{z'}\Big(\int\ket{v'}\bra{v'}\,d\omega_{n}(v')\Big)\rho\Big(\int\ket{v}\bra{v}\,d\omega_{n}(v)\Big)\ket{z}\\
&=\iint\braket{z'}{v'}\,\bra{v'}\rho\ket{v}\,\braket{v}{z}\,d\omega_{n}(v')\,d\omega_{n}(v).
\end{align*}
For the trace, $\mathrm{Tr}\,A=\mathrm{Tr}\big(A\int\ket{z}\bra{z}d\omega_{n}(z)\big)=\int\bra{z}A\ket{z}\,d\omega_{n}(z)$, and
\begin{align*}
\mathrm{Tr}\,\rho^{2}&=\iint\rho(v',v)\,\rho(v,v')\,d\omega_{n}(v)\,d\omega_{n}(v')=\iint\rho(v',v)\,\overline{\rho(v',v)}\,d\omega_{n}(v)\,d\omega_{n}(v'),
\end{align*}
since $\rho^{*}=\rho$. Relation \eqref{eq:sr4} is $\mathrm{Tr}\,\rho_{n;x,y}^{r}$ computed by $r$ insertions. Inequality \eqref{eq:sr5} is Cauchy-Schwarz for the positive form $(\psi,\psi')\mapsto\bra{\psi}\rho\ket{\psi'}$, and $\QQ_{\rho}(z)\leq\|\rho\|\leq1$. Finally, the map $V:\psi\mapsto\braket{z}{\psi}$ is an isometry of $\mathfrak{D}_{n}$ into $L^{2}(\mathbb{C},\omega_{n})$ by \eqref{eq:om2}, and the integral operator is $V\rho_{n;x,y}V^{*}$, which has the same nonzero eigenvalues as $\rho_{n;x,y}$. \hfill\(\Box\)

\begin{theorem}[Spin operators between coherent states]\label{thm:symbols}
Suppose $\Hphi$, $n\in\mathbb{N}$, $a\in\mathbb{R}$, $z,z'\in\mathbb{C}$, and put $v=\bar{z}'z$, $\mathcal{N}(z',z):=\sqrt{(1\oplus|z'|^{2})^{n}_{\mathcal{R}(p,q)}\,(1\oplus|z|^{2})^{n}_{\mathcal{R}(p,q)}}$. Then
\begin{align}
\bra{z'}\,\fq^{a\SN}\,\ket{z}&=\frac{(1\oplus\fq^{a}v)^{n}_{\mathcal{R}(p,q)}}{\mathcal{N}(z',z)},\label{eq:sy1}\\
\bra{z'}\,\SM\,\ket{z}&=\frac{z\,\phi_{1}^{-\frac{n-1}{2}}}{(\phi_{1}-\phi_{2})\,\mathcal{N}(z',z)}\Big(\phi_{1}^{n}\,(1\oplus\fq^{\frac12}v)^{n}_{\mathcal{R}(p,q)}-\phi_{2}^{n}\,(1\oplus\fq^{-\frac12}v)^{n}_{\mathcal{R}(p,q)}\Big),\label{eq:sy2}\\
\bra{z'}\,\SP\,\ket{z}&=\overline{\bra{z}\,\SM\,\ket{z'}} .\label{eq:sy3}
\end{align}
\end{theorem}
{\it Proof.}
Relation \eqref{eq:sy1} is the sum $\sum_{k}\ww_{n,k}^{2}(\fq^{a}v)^{k}$. For \eqref{eq:sy2}, the quotient of the weights is
\begin{align*}
\frac{\ww_{n,k}^{2}}{\ww_{n,k-1}^{2}}&=\phi_{1}^{\binom{n-k}{2}-\binom{n-k+1}{2}}\,\phi_{2}^{\binom{k}{2}-\binom{k-1}{2}}\,\frac{\pn{n-k+1}}{\pn{k}}=\phi_{1}^{-(n-k)}\,\phi_{2}^{k-1}\,\frac{\pn{n-k+1}}{\pn{k}},
\end{align*}
so $\ww_{n,k}\sqrt{\pn{k}\pn{n-k+1}}=\ww_{n,k-1}\,\phi_{1}^{-\frac{n-k}{2}}\phi_{2}^{\frac{k-1}{2}}\,\pn{n-k+1}$. With \eqref{eq:Sminus} and $j=k-1$,
\begin{align*}
\mathcal{N}(z',z)\,\bra{z'}\SM\ket{z}&=\sum_{k=1}^{n}\ww_{n,k}\,z^{k}\,\sqrt{\pn{k}\,\pn{n-k+1}}\;\ww_{n,k-1}\,\bar{z}'^{\,k-1}\\
&=z\sum_{j=0}^{n-1}\ww_{n,j}^{2}\,\phi_{1}^{-\frac{n-1-j}{2}}\,\phi_{2}^{\frac j2}\,\pn{n-j}\,v^{j}\\
&=\frac{z\,\phi_{1}^{-\frac{n-1}{2}}}{\phi_{1}-\phi_{2}}\sum_{j=0}^{n}\ww_{n,j}^{2}\,(\phi_{1}\phi_{2})^{\frac j2}\,\big(\phi_{1}^{n-j}-\phi_{2}^{n-j}\big)\,v^{j}\\
&=\frac{z\,\phi_{1}^{-\frac{n-1}{2}}}{\phi_{1}-\phi_{2}}\bigg(\phi_{1}^{n}\sum_{j=0}^{n}\ww_{n,j}^{2}\,(\fq^{\frac12}v)^{j}-\phi_{2}^{n}\sum_{j=0}^{n}\ww_{n,j}^{2}\,(\fq^{-\frac12}v)^{j}\bigg),
\end{align*}
the term $j=n$ being zero. Relation \eqref{eq:sy3} comes from $\SP=(\SM)^{*}$. \hfill\(\Box\)

The operator $\SM$ thus acts on the kernel as a symmetric deformed difference, which compares the dilations $\fq^{1/2}$ and $\fq^{-1/2}$. Two properties remain, one geometric, the other a contraction to bosons.

\begin{theorem}[Metric of the kernel and fluctuations]\label{thm:metric}
Suppose $\Hphi$, $n\in\mathbb{N}$ and $z\in\mathbb{C}$. Then
\begin{align}
g_{n}(z)&:=\frac{\partial^{2}}{\partial z\,\partial\bar{z}}\log(1\oplus|z|^{2})^{n}_{\mathcal{R}(p,q)}=\sum_{i=0}^{n-1}\frac{(\phi_{1}\phi_{2})^{i}}{(\phi_{1}^{i}+\phi_{2}^{i}|z|^{2})^{2}},\label{eq:met1}\\
|z|^{2}\,g_{n}(z)&=\bra{z}\SN^{2}\ket{z}-\bra{z}\SN\ket{z}^{2},\qquad \frac{1}{\pi}\int_{\mathbb{C}}g_{n}(z)\,d^{2}z=n,\label{eq:met2}\\
-\log|\KK_{n}(z+h,z)|^{2}&=g_{n}(z)\,|h|^{2}+O(|h|^{3}),\qquad h\to0 .\label{eq:met3}
\end{align}
\end{theorem}
{\it Proof.}
With $\log(1\oplus z\bar{z})^{n}_{\mathcal{R}(p,q)}=\sum_{i}\log(\phi_{1}^{i}+\phi_{2}^{i}z\bar{z})$,
\begin{align*}
\frac{\partial}{\partial z}\,\frac{\phi_{2}^{i}z}{\phi_{1}^{i}+\phi_{2}^{i}z\bar{z}}&=\frac{\phi_{2}^{i}(\phi_{1}^{i}+\phi_{2}^{i}z\bar{z})-\phi_{2}^{i}z\,\phi_{2}^{i}\bar{z}}{(\phi_{1}^{i}+\phi_{2}^{i}|z|^{2})^{2}}=\frac{(\phi_{1}\phi_{2})^{i}}{(\phi_{1}^{i}+\phi_{2}^{i}|z|^{2})^{2}},
\end{align*}
whence \eqref{eq:met1}. The $i-$th term multiplied by $|z|^{2}$ is $\rho_{i}(|z|^{2})(1-\rho_{i}(|z|^{2}))$, the variance of the occupation $i$, and the occupations are independent in $\ket{z}$. In polar coordinates, with $t=|z|^{2}$ and $d^{2}z=\frac12\,dt\,d\theta$,
\begin{align*}
\frac1\pi\int_{\mathbb{C}}\frac{(\phi_{1}\phi_{2})^{i}}{(\phi_{1}^{i}+\phi_{2}^{i}|z|^{2})^{2}}\,d^{2}z&=\int_{0}^{\infty}\frac{\fq^{i}\,dt}{(1+\fq^{i}t)^{2}}=1 .
\end{align*}
Finally, by the proof of Theorem~\ref{thm:kernel},
\begin{align*}
|\KK_{n}(z+h,z)|^{2}&=\prod_{i=0}^{n-1}\Big(1-\frac{\fq^{i}|h|^{2}}{(1+\fq^{i}|z+h|^{2})(1+\fq^{i}|z|^{2})}\Big)=1-|h|^{2}\sum_{i=0}^{n-1}\frac{\fq^{i}}{(1+\fq^{i}|z|^{2})^{2}}+O(|h|^{3}) .
\end{align*}
\hfill\(\Box\)

The distance between neighbouring coherent states is measured by the fluctuation of the number of fermions, and the total area of the deformed sphere is $n$, as for an ordinary spin $\left(\frac{n}{2}\right)$: deformation changes the shape of the sphere, not its area.

\begin{theorem}[Bosonic limit and fermionic sector]\label{thm:boson-limit}
Suppose $\Hphi$ and $u,u'\in\mathbb{C}$, and put $\mathrm{Exp}_{\mathcal{R}(p,q)}(t):=\sum_{k\geq0}\phi_{2}^{\binom{k}{2}}\,t^{k}/\pf{k}$. Then
\begin{align}
\lim_{n\to\infty}\KK_{n}\big(\sqrt{1-\fq}\,u',\sqrt{1-\fq}\,u\big)&=\frac{\mathrm{Exp}_{\mathcal{R}(p,q)}(\bar{u}'u)}{\sqrt{\mathrm{Exp}_{\mathcal{R}(p,q)}(|u'|^{2})\,\mathrm{Exp}_{\mathcal{R}(p,q)}(|u|^{2})}},\label{eq:bl1}\\
\lim_{n\to\infty}\braket{D_{n,k}}{\sqrt{1-\fq}\,u}&=\frac{\phi_{2}^{\frac12\binom{k}{2}}}{\sqrt{\pf{k}}}\,\frac{u^{k}}{\sqrt{\mathrm{Exp}_{\mathcal{R}(p,q)}(|u|^{2})}},\qquad k\in\mathbb{N}\cup\{0\},\label{eq:bl2}\\
\KK_{1}(z',z)&=\frac{1+\bar{z}'z}{\sqrt{(1+|z'|^{2})(1+|z|^{2})}},\nn\\
\rho_{1;x,y}&=\frac{\phi_{1}^{x}\,\pn{y}}{\pn{x+y}}\,\ket{0}\bra{0}+\frac{\phi_{2}^{y}\,\pn{x}}{\pn{x+y}}\,\ket{1}\bra{1} .\label{eq:bl3}
\end{align}
\end{theorem}
{\it Proof.}
One has $(1\oplus v)^{n}_{\mathcal{R}(p,q)}=\phi_{1}^{\binom n2}(-v;\fq)_{n}$, and the power of $\phi_{1}$ disappears from the kernel. By Euler's formula \cite{GasperRahman},
\begin{align*}
\lim_{n\to\infty}\big(-(1-\fq)t;\fq\big)_{n}&=\big(-(1-\fq)t;\fq\big)_{\infty}=\sum_{k\geq0}\frac{\fq^{\binom{k}{2}}(1-\fq)^{k}}{(\fq;\fq)_{k}}\,t^{k}\\
&=\sum_{k\geq0}\frac{\fq^{\binom{k}{2}}\,\phi_{1}^{\binom{k}{2}}}{\pf{k}}\,t^{k}=\sum_{k\geq0}\frac{\phi_{2}^{\binom{k}{2}}}{\pf{k}}\,t^{k},
\end{align*}
since $(\fq;\fq)_{k}=(1-\fq)^{k}\phi_{1}^{-\binom{k}{2}}\pf{k}$. This gives \eqref{eq:bl1}. Similarly, $\qbins{n}{k}\to1/(\fq;\fq)_{k}$ and
\begin{align*}
\braket{D_{n,k}}{\sqrt{1-\fq}\,u}&=\frac{\fq^{\frac12\binom{k}{2}}\,\qbins{n}{k}^{1/2}\,(1-\fq)^{\frac k2}u^{k}}{\sqrt{(-(1-\fq)|u|^{2};\fq)_{n}}}\underset{n\to\infty}{\longrightarrow}\frac{\fq^{\frac12\binom{k}{2}}\,\phi_{1}^{\frac12\binom{k}{2}}}{\sqrt{\pf{k}}}\,\frac{u^{k}}{\sqrt{\mathrm{Exp}_{\mathcal{R}(p,q)}(|u|^{2})}} .
\end{align*}
The case $n=1$ is \eqref{eq:ker1}, and $\pi_{1;x,y}(0)=\phi_{1}^{x}\pn{y}/\pn{x+y}$, $\pi_{1;x,y}(1)=\phi_{2}^{y}\pn{x}/\pn{x+y}$. \hfill\(\Box\)

The right-hand sides of \eqref{eq:bl1} and \eqref{eq:bl2} are, up to the normalization $1/\pi$ for the kernel, the kernel and the coherent state of the bosonic sector of \cite{LankpetreAremuaBukweliAdewi2026}. A long chain of spins $\left(\frac{1}{2}\right)$ thus contains both types of statistics of that article: each site is a fermionic degree of freedom, and the collective excitations of the multiplet become deformed bosons.

\subsection{Two-point density operator $\rho_{n}(z,z')$ and reproducing kernel}\label{subsec:two-point}

The density operators met so far are diagonal: $\ket{z}\bra{z}$ depends on a single point of the plane, and $\rho_{n;x,y}$ is an average of such projectors. There is a second object, which depends on two points $z$ and $z'$. In \cite{LankpetreAremuaBukweliAdewi2026}, the density function $\rho(z',z)$ is evaluated between two distinct coherent states; here we construct the corresponding operator, normalizing it by the reproducing kernel. The ordinary density operator is its restriction to the diagonal $z=z'$.

\begin{definition}[Two-point density operator]\label{def:two-point}
Suppose $\Hphi$ and $n\in\mathbb{N}$. For $z,z'\in\mathbb{C}$ with $\KK_{n}(z',z)\neq0$, set
\begin{align}
\rho_{n}(z,z')&:=\frac{\ket{z}\bra{z'}}{\KK_{n}(z',z)}=\frac{\sqrt{(1\oplus|z|^{2})^{n}_{\mathcal{R}(p,q)}\,(1\oplus|z'|^{2})^{n}_{\mathcal{R}(p,q)}}}{(1\oplus\bar{z}'z)^{n}_{\mathcal{R}(p,q)}}\;\ket{z}\bra{z'} .\label{eq:tp-def}
\end{align}
\end{definition}

By \eqref{eq:ker7}, the condition excludes only the pairs with $\bar{z}'z=-(\phi_{1}/\phi_{2})^{i}$, $0\leq i\leq n-1$. In what follows, $v:=\bar{z}'z$, and the kernels placed in denominators are understood to be nonzero.

\begin{theorem}[Properties of the two-point operator]\label{thm:two-point}
Suppose $\Hphi$, $n,m\in\mathbb{N}$, $z,z',u,u',v_{1},v_{2}\in\mathbb{C}$ and $\tau\in\mathbb{R}$. Then
\begin{align}
\mathrm{Tr}\,\rho_{n}(z,z')&=1,\qquad \rho_{n}(z,z')^{2}=\rho_{n}(z,z'),\nn\\
\rho_{n}(z,z')^{*}&=\rho_{n}(z',z),\qquad \rho_{n}(z,z)=\ket{z}\bra{z},\label{eq:tp1}\\
\|\rho_{n}(z,z')\|&=\frac{1}{|\KK_{n}(z',z)|}\geq1,\qquad \rho_{n}(z,z')=\rho_{n}(z,z')^{*}\iff z=z',\label{eq:tp2}\\
\bra{v_{1}}\rho_{n}(z,z')\ket{v_{2}}&=\frac{\KK_{n}(v_{1},z)\,\KK_{n}(z',v_{2})}{\KK_{n}(z',z)},\label{eq:tp3}\\
\rho_{n}(z,z')\,\rho_{n}(u,u')&=\frac{\KK_{n}(z',u)\,\KK_{n}(u',z)}{\KK_{n}(z',z)\,\KK_{n}(u',u)}\;\rho_{n}(z,u'),\label{eq:tp4}\\
\rho_{n}(z,z')&=\frac{1}{(1\oplus\bar{z}'z)^{n}_{\mathcal{R}(p,q)}}\sum_{k,l=0}^{n}\ww_{n,k}\,\ww_{n,l}\;z^{k}\,\bar{z}'^{\,l}\;\DS{n}{k}\DB{n}{l},\label{eq:tp5}\\
\mathrm{Tr}_{m}\,\rho_{n+m}(z,z')&=\rho_{n}(z,z'),\qquad
\mathrm{e}^{-\mathrm{i}\tau\delta\SN}\,\rho_{n}(z,z')\,\mathrm{e}^{\mathrm{i}\tau\delta\SN}=\rho_{n}\big(\mathrm{e}^{-\mathrm{i}\tau\delta}z,\mathrm{e}^{-\mathrm{i}\tau\delta}z'\big) .\label{eq:tp6}
\end{align}
\end{theorem}
{\it Proof.}
One has $\mathrm{Tr}\ket{z}\bra{z'}=\braket{z'}{z}=\KK_{n}(z',z)$, whence the trace, and
\begin{align*}
\rho_{n}(z,z')\,\rho_{n}(u,u')&=\frac{\ket{z}\,\braket{z'}{u}\,\bra{u'}}{\KK_{n}(z',z)\,\KK_{n}(u',u)}
=\frac{\KK_{n}(z',u)}{\KK_{n}(z',z)\,\KK_{n}(u',u)}\,\ket{z}\bra{u'}\\
&=\frac{\KK_{n}(z',u)\,\KK_{n}(u',z)}{\KK_{n}(z',z)\,\KK_{n}(u',u)}\,\rho_{n}(z,u') .
\end{align*}
For $u=z$ and $u'=z'$ the coefficient equals $1$, whence idempotence. The adjoint of $\ket{z}\bra{z'}$ is $\ket{z'}\bra{z}$ and $\overline{\KK_{n}(z',z)}=\KK_{n}(z,z')$, whence \eqref{eq:tp1}, with $\KK_{n}(z,z)=1$. The norm of $\ket{z}\bra{z'}$ is $\|\ket{z}\|\,\|\ket{z'}\|=1$, and \eqref{eq:ker2} gives the lower bound. If $\rho_{n}(z,z')$ is self-adjoint, its range $\mathbb{C}\ket{z}$ is also that of $\rho_{n}(z',z)$, $\mathbb{C}\ket{z'}$, so that $|\KK_{n}(z',z)|=1$ and $z=z'$ by \eqref{eq:ker2}. Relation \eqref{eq:tp3} is immediate, and \eqref{eq:ww} gives
\begin{align*}
\sqrt{(1\oplus|z|^{2})^{n}_{\mathcal{R}(p,q)}(1\oplus|z'|^{2})^{n}_{\mathcal{R}(p,q)}}\;\ket{z}\bra{z'}&=\sum_{k,l=0}^{n}\ww_{n,k}\,\ww_{n,l}\,z^{k}\,\bar{z}'^{\,l}\,\DS{n}{k}\DB{n}{l},
\end{align*}
which is \eqref{eq:tp5}. By \eqref{eq:def-coh}, $\ket{z}_{n+m}=\ket{z}_{n}\otimes\ket{\fq^{\frac n2}z}_{m}$, hence, with \eqref{eq:ker6},
\begin{align*}
\mathrm{Tr}_{m}\,\rho_{n+m}(z,z')&=\frac{\ket{z}\bra{z'}\;\KK_{m}\big(\fq^{\frac n2}z',\fq^{\frac n2}z\big)}{\KK_{n}(z',z)\,\KK_{m}\big(\fq^{\frac n2}z',\fq^{\frac n2}z\big)}=\rho_{n}(z,z') .
\end{align*}
The evolution follows from \eqref{eq:dp4} and $\KK_{n}(\mathrm{e}^{-\mathrm{i}\tau\delta}z',\mathrm{e}^{-\mathrm{i}\tau\delta}z)=\KK_{n}(z',z)$. \hfill\(\Box\)

The operator $\rho_{n}(z,z')$ keeps from the density operator the unit trace, idempotence and compatibility with reduction; it loses positivity as soon as $z\neq z'$, and its norm measures this loss by the inverse modulus of the kernel. It is an oblique projector. The mean values that it supplies are therefore complex in general.

\begin{theorem}[Two-point symbols and complex fugacity]\label{thm:weak}
Suppose $\Hphi$, $n\in\mathbb{N}$, $z,z'\in\mathbb{C}$, $v=\bar{z}'z$, $t\in\mathbb{C}$, $1\leq r\leq n$, $0\leq i\leq n-1$, $x,y>0$, and $A$ an operator on $\mathfrak{D}_{n}$. Then
\begin{align}
\mathrm{Tr}\big(\rho_{n}(z,z')\,A\big)&=\frac{A(z',z)}{\KK_{n}(z',z)},\qquad
\mathrm{Tr}\big(\rho_{n}(z,z')\,\rho_{n;x,y}\big)=\frac{\rho_{n;x,y}(z',z)}{\KK_{n}(z',z)},\label{eq:wk1}\\
\mathrm{Tr}\big(\rho_{n}(z,z')\,t^{\SN}\big)&=\frac{(1\oplus tv)^{n}_{\mathcal{R}(p,q)}}{(1\oplus v)^{n}_{\mathcal{R}(p,q)}},\qquad
\mathrm{Tr}\big(\rho_{n}(z,z')\,\sn_{i}\big)=\frac{v\,\phi_{2}^{i}}{\phi_{1}^{i}+v\,\phi_{2}^{i}},\label{eq:wk2}\\
\mathrm{Tr}\big(\rho_{n}(z,z')\,[\SN]_{r,\mathcal{R}(p,q)}\big)&=\frac{\pf{n}}{\pf{n-r}}\,\phi_{2}^{\binom r2}\,v^{r}\,\frac{(1\oplus\phi_{2}^{r}v)^{n-r}_{\mathcal{R}(p,q)}}{(1\oplus v)^{n}_{\mathcal{R}(p,q)}},\label{eq:wk3}\\
\frac{1}{2\pi}\int_{0}^{2\pi}\rho_{n}\big(\mathrm{e}^{\mathrm{i}\theta}z,\mathrm{e}^{\mathrm{i}\theta}z'\big)\,d\theta&=\sum_{k=0}^{n}b^{(2)}_{n,v}(k)\,\DS{n}{k}\DB{n}{k},\qquad
b^{(2)}_{n,v}(k):=\frac{\ww_{n,k}^{2}\,v^{k}}{(1\oplus v)^{n}_{\mathcal{R}(p,q)}},\quad \sum_{k=0}^{n}b^{(2)}_{n,v}(k)=1 .\label{eq:wk4}
\end{align}
\end{theorem}
{\it Proof.}
The first relation of \eqref{eq:wk1} is $\mathrm{Tr}(\ket{z}\bra{z'}A)=\bra{z'}A\ket{z}$, and the second is the case $A=\rho_{n;x,y}$. With \eqref{eq:tp5},
\begin{align*}
\mathrm{Tr}\big(\rho_{n}(z,z')\,t^{\SN}\big)&=\frac{1}{(1\oplus v)^{n}_{\mathcal{R}(p,q)}}\sum_{k=0}^{n}\ww_{n,k}^{2}\,(z\bar{z}')^{k}\,t^{k}=\frac{(1\oplus tv)^{n}_{\mathcal{R}(p,q)}}{(1\oplus v)^{n}_{\mathcal{R}(p,q)}} .
\end{align*}
The states $\ket{z}$ and $\ket{z'}$ are products over the sites; at site $i$, the quotient of $\bra{z'}\sn_{i}\ket{z}$ by $\braket{z'}{z}$ is
\begin{align*}
\frac{\bar{z}'\phi_{2}^{\frac i2}\cdot z\,\phi_{2}^{\frac i2}}{\phi_{1}^{\frac i2}\cdot\phi_{1}^{\frac i2}+\bar{z}'\phi_{2}^{\frac i2}\cdot z\,\phi_{2}^{\frac i2}}&=\frac{v\,\phi_{2}^{i}}{\phi_{1}^{i}+v\,\phi_{2}^{i}} .
\end{align*}
Relation \eqref{eq:wk3} is the quotient of \eqref{eq:kd3} by \eqref{eq:ker1}. Finally, integrating $\mathrm{e}^{\mathrm{i}(k-l)\theta}$ over $\theta$ keeps in \eqref{eq:tp5} only the terms $k=l$, and the sum of the $b^{(2)}_{n,v}(k)$ is $1$ by \eqref{eq:ww}. \hfill\(\Box\)

The quotient \eqref{eq:wk1} has the form of the weak value of an observable between a prepared state $\ket{z}$ and a selected state $\ket{z'}$, in the sense of Aharonov, Albert and Vaidman \cite{AharonovAlbertVaidman1988}. Relation \eqref{eq:wk2} says that this value is that of a Fermi gas whose fugacity $v=\bar{z}'z$ is complex: the formulas of the ordinary gas extend without change, but the occupation of a level is no longer confined to the interval $[0,1]$. It diverges when $v$ approaches a zero of the kernel.

We now show that every density operator is obtained from $\rho_{n}(z,z')$ in two ways: by the deformed derivative in two variables, and by the reproducing kernel.

\begin{theorem}[Reconstruction by the double derivative and by the kernel]\label{thm:tp-rec}
Suppose $\Hphi$, $n\in\mathbb{N}$, $0\leq k,l\leq n$, $x,y>0$, and let $\rho=\sum_{k,l=0}^{n}\rho_{kl}\DS{n}{k}\DB{n}{l}$ be an operator on $\mathfrak{D}_{n}$, with density function $\rho(z',z)$ and Husimi function $\QQ_{\rho}$. Treat $z$ and $\bar{z}'$ as two independent variables. Then
\begin{align}
\DS{n}{k}\DB{n}{l}&=\frac{\big(\partial_{\mathcal{R}(p,q),z}\big)^{k}\big(\partial_{\mathcal{R}(p,q),\bar{z}'}\big)^{l}}{\pf{k}\,\pf{l}\,\ww_{n,k}\,\ww_{n,l}}\Big\{(1\oplus\bar{z}'z)^{n}_{\mathcal{R}(p,q)}\,\rho_{n}(z,z')\Big\}_{z=\bar{z}'=0},\label{eq:rc1}\\
\rho_{n;x,y}&=\sum_{k=0}^{n}\frac{\phi_{1}^{(n-k)(x+y)+k}\,\phi_{2}^{k(x+y)}}{(\pf{k})^{2}}\,\frac{\BB(x+k,y+n-k)}{\BB(x,y)}\nn\\
&\qquad\times\big(\partial_{\mathcal{R}(p,q),z}\big)^{k}\big(\partial_{\mathcal{R}(p,q),\bar{z}'}\big)^{k}\Big\{(1\oplus\bar{z}'z)^{n}_{\mathcal{R}(p,q)}\,\rho_{n}(z,z')\Big\}_{z=\bar{z}'=0},\label{eq:rc2}\\
\rho&=\iint\mathcal{P}_{\rho}(z,z')\;\rho_{n}(z,z')\,d\omega_{n}(z)\,d\omega_{n}(z'),\qquad \mathcal{P}_{\rho}(z,z'):=\rho(z,z')\,\KK_{n}(z',z),\label{eq:rc3}\\
&\int\mathcal{P}_{\rho}(z,z')\,d\omega_{n}(z')=\QQ_{\rho}(z),\qquad \int\mathcal{P}_{\rho}(z,z')\,d\omega_{n}(z)=\QQ_{\rho}(z'),\nn\\
&\iint\mathcal{P}_{\rho}(z,z')\,d\omega_{n}(z)\,d\omega_{n}(z')=\mathrm{Tr}\,\rho,\label{eq:rc4}\\
&\int|\KK_{n}(z',z)|^{2}\,\rho_{n}(z,z')\,d\omega_{n}(z')=\ket{z}\bra{z},\nn\\
&\iint|\KK_{n}(z',z)|^{2}\,\rho_{n}(z,z')\,d\omega_{n}(z)\,d\omega_{n}(z')=P_{\mathfrak{D}_{n}} .\label{eq:rc5}
\end{align}
\end{theorem}
{\it Proof.}
By \eqref{eq:tp5}, the expression in braces is the polynomial $\sum_{k',l'}\ww_{n,k'}\ww_{n,l'}z^{k'}\bar{z}'^{\,l'}\DS{n}{k'}\DB{n}{l'}$, defined for all $z$, $z'$. Since
\begin{align*}
\big(\partial_{\mathcal{R}(p,q),z}\big)^{k}z^{k'}\Big|_{z=0}&=\delta_{k,k'}\,\pf{k},\qquad \big(\partial_{\mathcal{R}(p,q),\bar{z}'}\big)^{l}\bar{z}'^{\,l'}\Big|_{\bar{z}'=0}=\delta_{l,l'}\,\pf{l},
\end{align*}
one obtains \eqref{eq:rc1}. With $k=l$, $\rho_{n;x,y}=\sum_{k}\pi_{n;x,y}(k)\DS{n}{k}\DB{n}{k}$ and, by \eqref{eq:bayes2},
\begin{align*}
\frac{\pi_{n;x,y}(k)}{\ww_{n,k}^{2}}&=\phi_{1}^{(n-k)(x+y)+k+\binom{n-k}{2}}\,\phi_{2}^{k(x+y)+\binom k2}\,\Rbin{n}{k}\,\frac{\BB(x+k,y+n-k)}{\BB(x,y)}\cdot\frac{1}{\phi_{1}^{\binom{n-k}{2}}\phi_{2}^{\binom k2}\Rbins{n}{k}}\\
&=\phi_{1}^{(n-k)(x+y)+k}\,\phi_{2}^{k(x+y)}\,\frac{\BB(x+k,y+n-k)}{\BB(x,y)},
\end{align*}
whence \eqref{eq:rc2}. Insert the resolution \eqref{eq:om2} twice around $\rho=P_{\mathfrak{D}_{n}}\rho P_{\mathfrak{D}_{n}}$:
\begin{align*}
\rho&=\iint\ket{z}\bra{z}\,\rho\,\ket{z'}\bra{z'}\,d\omega_{n}(z)\,d\omega_{n}(z')\\
&=\iint\rho(z,z')\,\ket{z}\bra{z'}\,d\omega_{n}(z)\,d\omega_{n}(z')\\
&=\iint\rho(z,z')\,\KK_{n}(z',z)\,\rho_{n}(z,z')\,d\omega_{n}(z)\,d\omega_{n}(z'),
\end{align*}
the integrand of the last line being read as $\rho(z,z')\ket{z}\bra{z'}$ when $\KK_{n}(z',z)=0$. The marginals are
\begin{align*}
\int\bra{z}\rho\ket{z'}\braket{z'}{z}\,d\omega_{n}(z')&=\bra{z}\,\rho\,P_{\mathfrak{D}_{n}}\ket{z}=\QQ_{\rho}(z),\\
\int\braket{z'}{z}\bra{z}\rho\ket{z'}\,d\omega_{n}(z)&=\bra{z'}\,P_{\mathfrak{D}_{n}}\,\rho\ket{z'}=\QQ_{\rho}(z'),
\end{align*}
and $\int\QQ_{\rho}\,d\omega_{n}=\mathrm{Tr}\,\rho$. Finally $|\KK_{n}(z',z)|^{2}\rho_{n}(z,z')=\KK_{n}(z,z')\ket{z}\bra{z'}=\ket{z}\braket{z}{z'}\bra{z'}$, whose integral over $z'$ is $\ket{z}\bra{z}P_{\mathfrak{D}_{n}}=\ket{z}\bra{z}$, and then \eqref{eq:om2} gives the last relation. \hfill\(\Box\)

Formula \eqref{eq:rc1} simplifies Theorem~\ref{thm:diag-rep}: the two points being independent, the angular integral disappears. Formula \eqref{eq:rc3} extends the diagonal representation to all states. An entangled state has no positive $P$ density on the diagonal, but it always has one on the pairs $(z,z')$, complex-valued, of total mass $1$, both of whose marginals are the Husimi function. The reproducing kernel plays there the role of a weight.

\begin{theorem}[Two coherent states: mixture, superposition and entanglement]\label{thm:cat}
Suppose $\Hphi$, $n,m\in\mathbb{N}$, $z\neq z'$ in $\mathbb{C}$, $0\leq\lambda\leq1$ and $\chi\in\mathbb{R}$. Write $\kappa:=|\KK_{n+m}(z',z)|$, $\kappa_{A}:=|\KK_{n}(z',z)|$, $\kappa_{B}:=|\KK_{m}(\fq^{\frac n2}z',\fq^{\frac n2}z)|$ and $h$ for the binary entropy, and set, in $\mathfrak{D}_{n+m}$,
\begin{align*}
\sigma_{\lambda}&:=\lambda\,\ket{z}\bra{z}+(1-\lambda)\,\ket{z'}\bra{z'},\qquad
\ket{\Psi_{\chi}}:=\frac{\ket{z}+\mathrm{e}^{\mathrm{i}\chi}\ket{z'}}{\sqrt{2\,(1+r_{\chi})}},\qquad r_{\chi}:=\mathrm{Re}\big(\mathrm{e}^{\mathrm{i}\chi}\,\KK_{n+m}(z,z')\big) .
\end{align*}
Then $\kappa=\kappa_{A}\kappa_{B}<1$, $\ket{\Psi_{\chi}}$ is normalized, and
\begin{align}
S(\sigma_{\lambda})&=h\bigg(\frac{1+\sqrt{1-4\lambda(1-\lambda)(1-\kappa^{2})}}{2}\bigg),\qquad \mathrm{Tr}\,\sigma_{\lambda}^{2}=1-2\lambda(1-\lambda)(1-\kappa^{2}),\label{eq:ct1}\\
\mathsf{P}_{\mathrm{err}}(\lambda)&=\frac{1-\sqrt{1-4\lambda(1-\lambda)\,\kappa^{2}}}{2},\label{eq:ct2}\\
S(\sigma_{\lambda})-S(\mathrm{Tr}_{n}\sigma_{\lambda})&=h\bigg(\frac{1+\sqrt{1-4\lambda(1-\lambda)(1-\kappa^{2})}}{2}\bigg)-h\bigg(\frac{1+\sqrt{1-4\lambda(1-\lambda)(1-\kappa_{B}^{2})}}{2}\bigg)\geq0,\label{eq:ct3}\\
\ket{\Psi_{\chi}}\bra{\Psi_{\chi}}&=\frac{1}{2(1+r_{\chi})}\Big(\ket{z}\bra{z}+\ket{z'}\bra{z'}\nn\\
&\qquad+\mathrm{e}^{-\mathrm{i}\chi}\,\KK_{n+m}(z',z)\,\rho_{n+m}(z,z')+\mathrm{e}^{\mathrm{i}\chi}\,\KK_{n+m}(z,z')\,\rho_{n+m}(z',z)\Big),\label{eq:ct4}\\
\mathcal{C}(\Psi_{\chi})&=\frac{\sqrt{(1-\kappa_{A}^{2})\,(1-\kappa_{B}^{2})}}{1+r_{\chi}}>0,\qquad
\mathcal{E}(\Psi_{\chi})=h\bigg(\frac{1+\sqrt{1-\mathcal{C}(\Psi_{\chi})^{2}}}{2}\bigg)>0,\label{eq:ct5}
\end{align}
where $\mathsf{P}_{\mathrm{err}}$ is the minimal error probability for distinguishing $\ket{z}$ and $\ket{z'}$, with prior probabilities $\lambda$ and $1-\lambda$, and $\mathcal{C}$ and $\mathcal{E}$ are the concurrence and the entanglement entropy between the first $n$ and the last $m$ spins. In \eqref{eq:ct4}, $\KK\rho$ denotes $\ket{z}\bra{z'}$, resp. $\ket{z'}\bra{z}$, when the kernel vanishes.
\end{theorem}
{\it Proof.}
The factorization $\kappa=\kappa_{A}\kappa_{B}$ is \eqref{eq:ker6}, and $\kappa<1$ is \eqref{eq:ker2}. The operator $\sigma_{\lambda}$ has rank at most two, trace $1$, and
\begin{align*}
\mathrm{Tr}\,\sigma_{\lambda}^{2}&=\lambda^{2}+(1-\lambda)^{2}+2\lambda(1-\lambda)\,\kappa^{2}=1-2\lambda(1-\lambda)(1-\kappa^{2}) .
\end{align*}
Its eigenvalues $\mu_{\pm}$ satisfy $\mu_{+}+\mu_{-}=1$ and $2\mu_{+}\mu_{-}=1-\mathrm{Tr}\,\sigma_{\lambda}^{2}$, hence $\mu_{\pm}=\frac12\big(1\pm\sqrt{1-4\lambda(1-\lambda)(1-\kappa^{2})}\big)$, whence \eqref{eq:ct1}. The minimal error is $\frac12(1-\|\lambda\ket{z}\bra{z}-(1-\lambda)\ket{z'}\bra{z'}\|_{1})$ \cite{Helstrom1969}; the operator between the bars has trace $2\lambda-1$ and trace of the square $\lambda^{2}+(1-\lambda)^{2}-2\lambda(1-\lambda)\kappa^{2}$, so that the product of its eigenvalues is
\begin{align*}
\frac{(2\lambda-1)^{2}-\lambda^{2}-(1-\lambda)^{2}+2\lambda(1-\lambda)\kappa^{2}}{2}&=-\lambda(1-\lambda)(1-\kappa^{2})\leq0,
\end{align*}
and the trace norm is the difference of the eigenvalues,
\begin{align*}
\sqrt{(2\lambda-1)^{2}+4\lambda(1-\lambda)(1-\kappa^{2})}&=\sqrt{1-4\lambda(1-\lambda)\,\kappa^{2}} .
\end{align*}
The trace over the first $n$ spins of $\ket{z}\bra{z}$ is the projector on $\ket{\fq^{\frac n2}z}_{m}$, so that $\mathrm{Tr}_{n}\sigma_{\lambda}$ is a mixture of the same form, with $\kappa_{B}\geq\kappa$ in place of $\kappa$. Since the function $u\mapsto h(\frac{1+u}{2})$ is decreasing on $[0,1]$, \eqref{eq:ct3} holds. The squared norm of $\ket{z}+\mathrm{e}^{\mathrm{i}\chi}\ket{z'}$ is $2+2\,\mathrm{Re}(\mathrm{e}^{\mathrm{i}\chi}\braket{z}{z'})=2(1+r_{\chi})$, nonzero since $|r_{\chi}|\leq\kappa<1$, and \eqref{eq:ct4} is the expansion of the projector, with \eqref{eq:tp-def}. Finally, $\ket{z}=\ket{a}\otimes\ket{b}$ and $\ket{z'}=\ket{a'}\otimes\ket{b'}$ with $|\braket{a}{a'}|=\kappa_{A}$ and $|\braket{b}{b'}|=\kappa_{B}$. Write $\ket{a'}=\alpha\ket{a}+\sqrt{1-\kappa_{A}^{2}}\,\ket{a^{\perp}}$ and $\ket{b'}=\alpha'\ket{b}+\sqrt{1-\kappa_{B}^{2}}\,\ket{b^{\perp}}$, with $|\alpha|=\kappa_{A}$ and $|\alpha'|=\kappa_{B}$. The coefficient matrix of $\ket{z}+\mathrm{e}^{\mathrm{i}\chi}\ket{z'}$ in these bases has determinant
\begin{align*}
&\big(1+\mathrm{e}^{\mathrm{i}\chi}\alpha\alpha'\big)\,\mathrm{e}^{\mathrm{i}\chi}\sqrt{(1-\kappa_{A}^{2})(1-\kappa_{B}^{2})}-\mathrm{e}^{2\mathrm{i}\chi}\,\alpha\sqrt{1-\kappa_{B}^{2}}\;\alpha'\sqrt{1-\kappa_{A}^{2}}\\
&\qquad=\mathrm{e}^{\mathrm{i}\chi}\sqrt{(1-\kappa_{A}^{2})(1-\kappa_{B}^{2})} .
\end{align*}
The concurrence of a pure state of Schmidt rank at most two is twice the modulus of the determinant of its normalized coefficient matrix, here divided by $\sqrt{2(1+r_{\chi})}$, whence \eqref{eq:ct5}. It is strictly positive since $\kappa_{A}<1$ and $\kappa_{B}<1$ for $z\neq z'$. \hfill\(\Box\)

The same two points thus give a separable mixture and superpositions that are all entangled; the difference lies in the two cross terms of \eqref{eq:ct4}, which are two-point density operators. The entanglement of such superpositions was studied for ordinary coherent states by Sanders \cite{Sanders1992}, and Wang gave the concurrence of superpositions of two nonorthogonal product states \cite{Wang2002}. Here, everything is a function of three values of the reproducing kernel, related by the factorization $\kappa=\kappa_{A}\kappa_{B}$.

\subsection{Hypergeometric representations}\label{subsec:hyp-B}

The kernel is a finite product, the density function a finite sum of quotients of deformed factorials. We identify these expressions with hypergeometric series, in the vertical representation \eqref{eq:hB-def1}--\eqref{eq:hB-conv}. The known transformations and equations of these series then apply to the density operators.

\begin{theorem}[Kernel and density function]\label{thm:hyp-ker}
Suppose $\Hphi$, $n\in\mathbb{N}$, $x,y>0$, $s=x+y$, $0<w<1$, $z,z'\in\mathbb{C}$ and $v=\bar{z}'z$, and write $\mathcal{D}:=\sqrt{(1\oplus|z'|^{2})^{n}_{\mathcal{R}(p,q)}\,(1\oplus|z|^{2})^{n}_{\mathcal{R}(p,q)}}$. Then
\begin{align}
\KK_{n}(z',z)&=\frac{\phi_{1}^{\binom n2}}{\mathcal{D}}\;\Rhyp{1}{0}{-n}{\text{---}}{-\phi_{1}\phi_{2}^{n}\,v},\label{eq:hB-K}\\
\rho_{n;x,y}(z',z)&=\frac{\phi_{1}^{\binom n2+nx}}{\mathcal{D}}\,\frac{\Pch{\pn{y}}{n}}{\Pch{\pn{s}}{n}}\;\Rhyp{3}{2}{-n,\,-n,\,x}{1,\,1-n-y}{-\phi_{1}^{2-s}\phi_{2}^{n+1}\,v},\label{eq:hB-rho}\\
\mathrm{Tr}\big(\rho_{n}(z,z')\,\rho_{n;x,y}\big)&=\phi_{1}^{nx}\,\frac{\Pch{\pn{y}}{n}}{\Pch{\pn{s}}{n}}\;\frac{\Rhyp{3}{2}{-n,\,-n,\,x}{1,\,1-n-y}{-\phi_{1}^{2-s}\phi_{2}^{n+1}\,v}}{\Rhyp{1}{0}{-n}{\text{---}}{-\phi_{1}\phi_{2}^{n}\,v}},\label{eq:hB-weak}\\
\sum_{k=0}^{n}b^{(1)}_{n,w}(k)\,\braket{z'}{D_{n,k}}\braket{D_{n,k}}{z}&=\frac{\phi_{1}^{\binom n2}\,(w;\fq)_{n}}{\mathcal{D}}\;\qhyp{3}{2}{\fq^{-n},\,\fq^{-n},\,0}{\fq,\,\fq^{1-n}/w}{-\fq^{n+1}v} .\label{eq:hB-w}
\end{align}
The Husimi function $\QQ_{\rho_{n;x,y}}(z)$ is \eqref{eq:hB-rho} for $z'=z$, with $v=|z|^{2}$.
\end{theorem}
{\it Proof.}
For $0\leq k\leq n$ and $\alpha\neq0$, the definitions give
\begin{align}
\qbin{n}{k}&=\frac{(\fq^{-n};\fq)_{k}}{(\fq;\fq)_{k}}\,(-1)^{k}\fq^{nk-\binom k2},\qquad
(\alpha;\fq)_{n-k}=\frac{(\alpha;\fq)_{n}}{(\fq^{1-n}/\alpha;\fq)_{k}}\Big(-\frac{\fq}{\alpha}\Big)^{k}\fq^{\binom k2-nk},\label{eq:hB-rev}
\end{align}
and, by \eqref{eq:ww} and \eqref{eq:conv-binom}, with $\binom{n-k}{2}+k(n-k)=\binom n2-\binom k2$,
\begin{align}
\ww_{n,k}^{2}&=\phi_{1}^{\binom{n-k}{2}+k(n-k)}\,\phi_{2}^{\binom k2}\,\qbin{n}{k}=\phi_{1}^{\binom n2}\,\fq^{\binom k2}\,\qbin{n}{k}
=\phi_{1}^{\binom n2}\,\frac{(\fq^{-n};\fq)_{k}}{(\fq;\fq)_{k}}\,\big(-\fq^{n}\big)^{k} .\label{eq:hB-ww}
\end{align}
Hence $(1\oplus v)^{n}_{\mathcal{R}(p,q)}=\sum_{k}\ww_{n,k}^{2}v^{k}=\phi_{1}^{\binom n2}\,{}_{1}\phi_{0}$, with parameter $\fq^{-n}$ and variable $-\fq^{n}v$. The conversion \eqref{eq:hB-conv}, with exponent $-n-1$ and $\phi_{1}^{n+1}\fq^{n}=\phi_{1}\phi_{2}^{n}$, gives \eqref{eq:hB-K}. For the density function, \eqref{eq:polya-q} and \eqref{eq:hB-rev} with $\alpha=\fq^{y}$ give
\begin{align}
\pi_{n;x,y}(k)&=\frac{(\fq^{y};\fq)_{n}}{(\fq^{s};\fq)_{n}}\,\frac{(\fq^{-n};\fq)_{k}\,(\fq^{x};\fq)_{k}}{(\fq;\fq)_{k}\,(\fq^{1-n-y};\fq)_{k}}\;\fq^{k},\qquad
\frac{(\fq^{y};\fq)_{n}}{(\fq^{s};\fq)_{n}}=\phi_{1}^{nx}\,\frac{\Pch{\pn{y}}{n}}{\Pch{\pn{s}}{n}},\label{eq:hB-pi}
\end{align}
so that, with $\braket{z'}{D_{n,k}}\braket{D_{n,k}}{z}=\ww_{n,k}^{2}v^{k}/\mathcal{D}$,
\begin{align*}
\mathcal{D}\,\rho_{n;x,y}(z',z)&=\sum_{k=0}^{n}\pi_{n;x,y}(k)\,\ww_{n,k}^{2}\,v^{k}\\
&=\phi_{1}^{\binom n2}\,\frac{(\fq^{y};\fq)_{n}}{(\fq^{s};\fq)_{n}}\sum_{k=0}^{n}\frac{(\fq^{-n};\fq)_{k}^{2}\,(\fq^{x};\fq)_{k}}{(\fq;\fq)_{k}\,(\fq^{1-n-y};\fq)_{k}}\,\frac{\big(-\fq^{n+1}v\big)^{k}}{(\fq;\fq)_{k}}\\
&=\phi_{1}^{\binom n2}\,\frac{(\fq^{y};\fq)_{n}}{(\fq^{s};\fq)_{n}}\;\qhyp{3}{2}{\fq^{-n},\,\fq^{-n},\,\fq^{x}}{\fq,\,\fq^{1-n-y}}{-\fq^{n+1}v} .
\end{align*}
The conversion has exponent $(-2n+x)-(2-n-y)-1=s-n-3$, and $\phi_{1}^{n+3-s}\fq^{n+1}=\phi_{1}^{2-s}\phi_{2}^{n+1}$, whence \eqref{eq:hB-rho}. The quotient by \eqref{eq:hB-K} and \eqref{eq:wk1} give \eqref{eq:hB-weak}. Finally, \eqref{eq:hB-rev} with $\alpha=w$ gives
\begin{align*}
b^{(1)}_{n,w}(k)&=\frac{(\fq^{-n};\fq)_{k}}{(\fq;\fq)_{k}}(-1)^{k}\fq^{nk-\binom k2}\,w^{k}\,\frac{(w;\fq)_{n}}{(\fq^{1-n}/w;\fq)_{k}}\Big(-\frac{\fq}{w}\Big)^{k}\fq^{\binom k2-nk}
=(w;\fq)_{n}\,\frac{(\fq^{-n};\fq)_{k}}{(\fq;\fq)_{k}\,(\fq^{1-n}/w;\fq)_{k}}\,\fq^{k},
\end{align*}
and the product with \eqref{eq:hB-ww} gives \eqref{eq:hB-w}, since $(0;\fq)_{k}=1$. \hfill\(\Box\)

Passing from the kernel to the density function adds two parameters in the numerator and two in the denominator. For $x=y=1$, $\fq^{x}=\fq$ and $\fq^{1-n-y}=\fq^{-n}$ cancel, the ${}_{3}\phi_{2}$ series reduces to the ${}_{1}\phi_{0}$ series of variable $-\fq^{n+1}v$, and \eqref{eq:resolution} is recovered: $\rho_{n;1,1}$ is, up to a constant, $\fq^{\SN}$. Relation \eqref{eq:hB-w} is the density function of the gas when the fugacity $w=\fq^{y+J}$ of the first representation is known; its average over $J$ is \eqref{eq:hB-rho}.

\begin{theorem}[Three expressions of the density function]\label{thm:hyp-three}
Suppose $\Hphi$, $n\in\mathbb{N}$, $x,y>0$, $s=x+y$, $v\in\mathbb{C}$, $J=J_{x,y}$ and $\zeta=\fq^{s+L}$ with $L=L_{x,y}$. Then
\begin{align}
&\frac{(\fq^{y};\fq)_{n}}{(\fq^{s};\fq)_{n}}\;\qhyp{3}{2}{\fq^{-n},\,\fq^{-n},\,\fq^{x}}{\fq,\,\fq^{1-n-y}}{-\fq^{n+1}v}\nn\\
&\qquad=\EE\bigg[(\fq^{y+J};\fq)_{n}\;\qhyp{3}{2}{\fq^{-n},\,\fq^{-n},\,0}{\fq,\,\fq^{1-n-y-J}}{-\fq^{n+1}v}\bigg]\label{eq:hB-3a}\\
&\qquad=\EE\bigg[\frac{1}{(-\zeta;\fq)_{n}}\;\qhyp{2}{1}{\fq^{-n},\,\fq^{-n}}{\fq}{\fq^{2n}\zeta\,v}\bigg],\label{eq:hB-3b}\\
&\frac{1}{2\pi}\int_{0}^{2\pi}\KK_{n}\big(z',\sqrt{\zeta}\,\mathrm{e}^{\mathrm{i}\theta}\big)\,\KK_{n}\big(\sqrt{\zeta}\,\mathrm{e}^{\mathrm{i}\theta},z\big)\,d\theta\nn\\
&\qquad=\frac{\phi_{1}^{\binom n2}}{\mathcal{D}\,(-\zeta;\fq)_{n}}\;\qhyp{2}{1}{\fq^{-n},\,\fq^{-n}}{\fq}{\fq^{2n}\zeta\,\bar{z}'z},\qquad \zeta>0,\ z,z'\in\mathbb{C} .\label{eq:hB-3c}
\end{align}
\end{theorem}
{\it Proof.}
By \eqref{eq:polya-q}, $\pi_{n;x,y}(k)=\EE[b^{(1)}_{n,\fq^{y+J}}(k)]=\EE[b^{(2)}_{n,\zeta}(k)]$. Multiply by $\ww_{n,k}^{2}v^{k}$ and sum over $k$. The left-hand side is \eqref{eq:hB-rho} in its form in $\fq$, and the first equality gives \eqref{eq:hB-3a} by \eqref{eq:hB-w} with $w=\fq^{y+J}$. For the second, \eqref{eq:hB-rev} and \eqref{eq:hB-ww} give
\begin{align*}
b^{(2)}_{n,\zeta}(k)\,\ww_{n,k}^{2}\,v^{k}&=\frac{(\fq^{-n};\fq)_{k}}{(\fq;\fq)_{k}}\,\frac{\big(-\fq^{n}\zeta\big)^{k}}{(-\zeta;\fq)_{n}}\cdot\phi_{1}^{\binom n2}\,\frac{(\fq^{-n};\fq)_{k}}{(\fq;\fq)_{k}}\,\big(-\fq^{n}v\big)^{k}\\
&=\frac{\phi_{1}^{\binom n2}}{(-\zeta;\fq)_{n}}\,\frac{(\fq^{-n};\fq)_{k}^{2}}{(\fq;\fq)_{k}^{2}}\,\big(\fq^{2n}\zeta v\big)^{k},
\end{align*}
whose sum is the stated ${}_{2}\phi_{1}$ series. For \eqref{eq:hB-3c}, write $z_{\theta}:=\sqrt{\zeta}\,\mathrm{e}^{\mathrm{i}\theta}$. By \eqref{eq:ww},
\begin{align*}
\frac{1}{2\pi}\int_{0}^{2\pi}\braket{z'}{z_{\theta}}\braket{z_{\theta}}{z}\,d\theta
&=\frac{1}{\mathcal{D}\,(1\oplus\zeta)^{n}_{\mathcal{R}(p,q)}}\sum_{k,l=0}^{n}\ww_{n,k}^{2}\,\ww_{n,l}^{2}\,\bar{z}'^{\,k}z^{l}\,\zeta^{\frac{k+l}{2}}\,\frac{1}{2\pi}\int_{0}^{2\pi}\mathrm{e}^{\mathrm{i}(k-l)\theta}\,d\theta\\
&=\frac{1}{\mathcal{D}}\sum_{k=0}^{n}\frac{\ww_{n,k}^{2}\,\zeta^{k}}{(1\oplus\zeta)^{n}_{\mathcal{R}(p,q)}}\;\ww_{n,k}^{2}\,(\bar{z}'z)^{k}
=\frac{1}{\mathcal{D}}\sum_{k=0}^{n}b^{(2)}_{n,\zeta}(k)\,\ww_{n,k}^{2}\,(\bar{z}'z)^{k} .
\end{align*}
\hfill\(\Box\)

The three expressions correspond to three ways of preparing the same state. The left-hand side keeps no hidden variable. Relation \eqref{eq:hB-3a} keeps the fugacity $w$ of the urn, relation \eqref{eq:hB-3b} that, $\zeta$, of the Fermi gas, and \eqref{eq:hB-3c} shows that the latter comes from coherent states with random phase. The equality of the two expectations thus links the two deformed beta laws by a transformation of series.

\medskip\noindent\textbf{Examples.} For one and two spins, the series stop at ranks $1$ and $2$. With $v=\bar{z}'z$,
\begin{align*}
\rho_{1;x,y}(z',z)&=\frac{\phi_{1}^{x}\,\pn{y}+\phi_{2}^{y}\,\pn{x}\,v}{\pn{s}\,\sqrt{(1+|z'|^{2})(1+|z|^{2})}},\\
\rho_{2;x,y}(z',z)&=\frac{1}{\pn{s}\,\pn{s+1}\,\mathcal{D}_{2}}\Big(\phi_{1}^{2x+1}\,\pn{y}\pn{y+1}+\pn{2}^{2}\,\phi_{1}^{x}\phi_{2}^{y}\,\pn{x}\pn{y}\,v\\
&\qquad+\phi_{2}^{2y+1}\,\pn{x}\pn{x+1}\,v^{2}\Big),\\
\mathcal{D}_{2}&:=\sqrt{(1+|z'|^{2})(\phi_{1}+\phi_{2}|z'|^{2})(1+|z|^{2})(\phi_{1}+\phi_{2}|z|^{2})},
\end{align*}
since $\ww_{2,0}^{2}=\phi_{1}$, $\ww_{2,1}^{2}=\pn{2}$, $\ww_{2,2}^{2}=\phi_{2}$, and the $\pi_{2;x,y}(k)$ are given by \eqref{eq:mat4} and \eqref{eq:tm3}. The numerator of the first vanishes at $v=-\phi_{1}^{x}\pn{y}/(\phi_{2}^{y}\pn{x})$: the density function of the mixture has its own zeros, distinct from those of the kernel.

\begin{theorem}[Difference equation and bosonic limit]\label{thm:hyp-eq}
Suppose $\Hphi$, $n\in\mathbb{N}$, $x,y>0$, $s=x+y$ and $u,u'\in\mathbb{C}$. Set $F_{n}(v):=\sum_{k=0}^{n}\pi_{n;x,y}(k)\,\ww_{n,k}^{2}\,v^{k}$, so that $F_{n}(\bar{z}'z)=\mathcal{D}\,\rho_{n;x,y}(z',z)$, and $\mathsf{T}f(v):=f(\fq v)$. Then
\begin{align}
(1-\mathsf{T})^{2}\,(1-\fq^{-n-y}\,\mathsf{T})\,F_{n}(v)&=-\fq^{n+1}\,v\,(1-\fq^{-n}\,\mathsf{T})^{2}\,(1-\fq^{x}\,\mathsf{T})\,F_{n}(v),\label{eq:hB-diff}\\
\lim_{n\to\infty}\rho_{n;x,y}\big(\sqrt{1-\fq}\,u',\sqrt{1-\fq}\,u\big)&=\frac{(\fq^{y};\fq)_{\infty}}{(\fq^{s};\fq)_{\infty}}\;\frac{\qhyp{1}{1}{\fq^{x}}{\fq}{-(1-\fq)\,\fq^{y}\,\bar{u}'u}}{\sqrt{\big(-(1-\fq)|u'|^{2};\fq\big)_{\infty}\big(-(1-\fq)|u|^{2};\fq\big)_{\infty}}} .\label{eq:hB-lim}
\end{align}
\end{theorem}
{\it Proof.}
Let $c_{k}$ be the coefficient of $v^{k}$ in $F_{n}$. By \eqref{eq:hB-ww} and \eqref{eq:hB-pi}, for $1\leq k\leq n$,
\begin{align*}
(1-\fq^{k})^{2}\,(1-\fq^{k-n-y})\,c_{k}&=-\fq^{n+1}\,(1-\fq^{k-1-n})^{2}\,(1-\fq^{x+k-1})\,c_{k-1},
\end{align*}
and both sides vanish for $k=0$ and $k=n+1$, with $c_{-1}=c_{n+1}=0$. Since $\mathsf{T}v^{k}=\fq^{k}v^{k}$, multiply by $v^{k}$ and sum:
\begin{align*}
\sum_{k}(1-\fq^{k})^{2}(1-\fq^{-n-y}\fq^{k})\,c_{k}\,v^{k}&=-\fq^{n+1}\,v\sum_{k}(1-\fq^{-n}\fq^{k})^{2}\,(1-\fq^{x}\fq^{k})\,c_{k}\,v^{k},
\end{align*}
which is \eqref{eq:hB-diff}. For the limit, $\phi_{1}^{-\binom n2}\ww_{n,k}^{2}=\fq^{\binom k2}\qbins{n}{k}\to\fq^{\binom k2}/(\fq;\fq)_{k}$, and \eqref{eq:polya-q} gives
\begin{align*}
\pi_{n;x,y}(k)&=\frac{(\fq;\fq)_{n}}{(\fq;\fq)_{k}(\fq;\fq)_{n-k}}\,\fq^{yk}\,\frac{(\fq^{x};\fq)_{k}(\fq^{y};\fq)_{n-k}}{(\fq^{s};\fq)_{n}}\longrightarrow\frac{(\fq^{y};\fq)_{\infty}}{(\fq^{s};\fq)_{\infty}}\,\frac{(\fq^{x};\fq)_{k}}{(\fq;\fq)_{k}}\,\fq^{yk} .
\end{align*}
With $v=(1-\fq)\bar{u}'u$, the terms are bounded, uniformly in $n$, by $(\fq;\fq)_{\infty}^{-1}\fq^{\binom k2}|v|^{k}$, which is summable, since $0\leq\pi_{n;x,y}(k)\leq1$. Dominated convergence gives
\begin{align*}
\phi_{1}^{-\binom n2}F_{n}(v)&\longrightarrow\frac{(\fq^{y};\fq)_{\infty}}{(\fq^{s};\fq)_{\infty}}\sum_{k\geq0}\frac{(\fq^{x};\fq)_{k}}{(\fq;\fq)_{k}}\,\frac{\fq^{\binom k2}\,(\fq^{y}v)^{k}}{(\fq;\fq)_{k}}
=\frac{(\fq^{y};\fq)_{\infty}}{(\fq^{s};\fq)_{\infty}}\;\qhyp{1}{1}{\fq^{x}}{\fq}{-\fq^{y}v},
\end{align*}
where the factor $(-1)^{k}\fq^{\binom k2}$ of \eqref{eq:hB-def1} absorbs the sign, and $\phi_{1}^{-\binom n2}(1\oplus a)^{n}_{\mathcal{R}(p,q)}=(-a;\fq)_{n}\to(-a;\fq)_{\infty}$. \hfill\(\Box\)

The denominators of \eqref{eq:hB-lim} are the deformed exponentials of Theorem~\ref{thm:boson-limit}. The limit \eqref{eq:hB-lim} is therefore a density function on the deformed Fock space, of the type studied in \cite{LankpetreAremuaBukweliAdewi2026}, whose numerator is a confluent series instead of an exponential.

\begin{theorem}[Purities and entanglement spectra]\label{thm:hyp-pur}
Suppose $\Hphi$, $n,m,r\in\mathbb{N}$, $x,y>0$, $s=x+y$, $1\leq k\leq m$, $a\in\mathbb{N}\cup\{0\}$ and $t\in\mathbb{C}$. Then
\begin{align}
\mathrm{Tr}\big(\rho_{n;x,y}^{\,r}\,t^{\SN}\big)&=\bigg(\phi_{1}^{nx}\,\frac{\Pch{\pn{y}}{n}}{\Pch{\pn{s}}{n}}\bigg)^{r}\nn\\
&\quad\times\Rhyp{2r}{2r-1}{\overbrace{-n,\ldots,-n}^{r},\ \overbrace{x,\ldots,x}^{r}}{\underbrace{1,\ldots,1}_{r-1},\ \underbrace{1-n-y,\ldots,1-n-y}_{r}}{\big(\phi_{1}^{1-s}\phi_{2}\big)^{r}\,t},\label{eq:hB-tr}\\
\mathrm{Tr}\,\rho_{n;x,y}^{2}&=\phi_{1}^{2nx}\,\frac{\Pch{\pn{y}}{n}^{2}}{\Pch{\pn{s}}{n}^{2}}\;\Rhyp{4}{3}{-n,\,-n,\,x,\,x}{1,\,1-n-y,\,1-n-y}{\phi_{1}^{2-2s}\phi_{2}^{2}},\label{eq:hB-pur}\\
\sum_{j}\mathfrak{h}_{n,m;k}(j)\,t^{j}&=\phi_{2}^{nk}\,\frac{\Rbins{m}{k}}{\Rbins{n+m}{k}}\;\Rhyp{2}{1}{-n,\,-k}{m-k+1}{\phi_{1}^{n+m+1}\phi_{2}\,t},\label{eq:hB-h}\\
\sum_{j}\mathfrak{h}_{n,m;k}(j)^{2}&=\phi_{2}^{2nk}\,\frac{\Rbins{m}{k}^{2}}{\Rbins{n+m}{k}^{2}}\;\Rhyp{4}{3}{-n,\,-n,\,-k,\,-k}{1,\,m-k+1,\,m-k+1}{\phi_{1}^{2(n+m+1)}\phi_{2}^{2}},\label{eq:hB-h2}\\
\sum_{j\geq0}\mathfrak{d}_{a}(j)\,t^{j}&=\frac{(\fq;\fq)_{\infty}}{(\fq;\fq)_{a}}\;\qhyp{0}{1}{\text{---}}{\fq^{a+1}}{\fq^{a+1}\,t},\label{eq:hB-durf}\\
\sum_{j\geq0}\mathfrak{d}_{a}(j)^{2}&=\frac{(\fq;\fq)_{\infty}^{2}}{(\fq;\fq)_{a}^{2}}\;\qhyp{0}{3}{\text{---}}{\fq,\,\fq^{a+1},\,\fq^{a+1}}{\fq^{2a+2}},\label{eq:hB-durf2}
\end{align}
where $\mathfrak{d}_{a}$ is the Durfee law of Theorem~\ref{thm:durfee}.
\end{theorem}
{\it Proof.}
By \eqref{eq:dp1}, the left-hand side of \eqref{eq:hB-tr} is $\sum_{k}\pi_{n;x,y}(k)^{r}t^{k}$. The $r$-th power of \eqref{eq:hB-pi} gives
\begin{align*}
\sum_{k=0}^{n}\pi_{n;x,y}(k)^{r}\,t^{k}&=\bigg(\frac{(\fq^{y};\fq)_{n}}{(\fq^{s};\fq)_{n}}\bigg)^{r}\sum_{k=0}^{n}\frac{(\fq^{-n};\fq)_{k}^{r}\,(\fq^{x};\fq)_{k}^{r}}{(\fq;\fq)_{k}^{r-1}\,(\fq^{1-n-y};\fq)_{k}^{r}}\,\frac{(\fq^{r}t)^{k}}{(\fq;\fq)_{k}},
\end{align*}
a ${}_{2r}\phi_{2r-1}$ series of variable $\fq^{r}t$. The conversion exponent is
\begin{align*}
r(x-n)-(r-1)-r(1-n-y)-1&=rx-rn-r+1-r+rn+ry-1=r(s-2),
\end{align*}
and $\phi_{1}^{r(2-s)}\fq^{r}=(\phi_{1}^{1-s}\phi_{2})^{r}$. The case $r=2$, $t=1$ is \eqref{eq:hB-pur}. For $k\leq m$, \eqref{eq:hB-rev} and
\begin{align*}
\qbin{m}{k-j}&=\qbin{m}{k}\,\frac{(\fq;\fq)_{k}\,(\fq;\fq)_{m-k}}{(\fq;\fq)_{k-j}\,(\fq;\fq)_{m-k+j}}=\qbin{m}{k}\,\frac{(-1)^{j}\fq^{kj-\binom j2}\,(\fq^{-k};\fq)_{j}}{(\fq^{m-k+1};\fq)_{j}}
\end{align*}
give in \eqref{eq:retro}, with $(n-j)(k-j)+nj+kj-2\binom j2=nk+j$,
\begin{align*}
\mathfrak{h}_{n,m;k}(j)&=\fq^{nk}\,\frac{\qbins{m}{k}}{\qbins{n+m}{k}}\,\frac{(\fq^{-n};\fq)_{j}\,(\fq^{-k};\fq)_{j}}{(\fq;\fq)_{j}\,(\fq^{m-k+1};\fq)_{j}}\;\fq^{j},\qquad
\fq^{nk}\,\frac{\qbins{m}{k}}{\qbins{n+m}{k}}=\phi_{2}^{nk}\,\frac{\Rbins{m}{k}}{\Rbins{n+m}{k}} .
\end{align*}
Sum $\mathfrak{h}(j)t^{j}$ and $\mathfrak{h}(j)^{2}$; the conversion exponents are $-n-k-(m-k+1)-1=-(n+m+2)$ and $-2n-2k-1-2(m-k+1)-1=-2(n+m+2)$, whence the variables $\phi_{1}^{n+m+2}\fq\,t=\phi_{1}^{n+m+1}\phi_{2}\,t$ and $\phi_{1}^{2(n+m+2)}\fq^{2}=\phi_{1}^{2(n+m+1)}\phi_{2}^{2}$. Finally, with $(\fq;\fq)_{j+a}=(\fq;\fq)_{a}(\fq^{a+1};\fq)_{j}$,
\begin{align*}
\mathfrak{d}_{a}(j)&=\frac{(\fq;\fq)_{\infty}}{(\fq;\fq)_{a}}\,\frac{\fq^{j(j-1)}\,\fq^{(a+1)j}}{(\fq^{a+1};\fq)_{j}\,(\fq;\fq)_{j}},\qquad \fq^{j(j-1)}=\Big((-1)^{j}\fq^{\binom j2}\Big)^{2},
\end{align*}
and the factor of \eqref{eq:hB-def1} has exponent $2$ for ${}_{0}\phi_{1}$ and $4$ for ${}_{0}\phi_{3}$. \hfill\(\Box\)

The sum \eqref{eq:hB-h2} is the purity of the reduced state of a block of $n$ spins in the state $\DS{n+m}{k}$, and its logarithm with the sign changed is the Rényi entropy of order $2$ of the entanglement. The restrictions $k\leq m$ and $a\geq0$ lose nothing, by exchanging the roles of the two blocks and those of particles and holes. The function \eqref{eq:hB-durf} is, up to a factor, a deformed Bessel function \cite{GasperRahman, Ismail1982}: in the limit of an infinite chain, the entanglement spectrum has such a function as generating function, and the normalization $\sum_{j}\mathfrak{d}_{a}(j)=1$ is its value at $t=1$.

\section{Entanglement of blocks of spins}\label{sec:B-ent}

\subsection{Quantum entanglement: negativity, moment criterion and product states}\label{subsec:entangle2}

Theorem~\ref{thm:entangle} deals with two spins. We now turn to the entanglement of whole blocks. For a pure state, decomposition \eqref{eq:schmidt} suffices. For a mixture, partial transposition \cite{Horodecki1996, Peres1996} leads to a moment problem of which the deformed beta law is a solution.

\begin{theorem}[Negativity and entanglement entropies of the Dicke states]\label{thm:negativity}
Suppose $\Hphi$, $n,m\in\mathbb{N}$, $1\leq k\leq n+m-1$, $a>0$, $a\neq1$, and let $\Gamma$ be the partial transposition on the last $m$ spins, $\mathfrak{h}=\mathfrak{h}_{n,m;k}$ the law \eqref{eq:retro} and $\|\cdot\|_{1}$ the trace norm. Then
\begin{align}
\mathrm{Spec}\big((\DS{n+m}{k}\DB{n+m}{k})^{\Gamma}\big)\setminus\{0\}&=\big\{\mathfrak{h}(j)\big\}_{j}\cup\big\{\pm\sqrt{\mathfrak{h}(j)\,\mathfrak{h}(j')}\big\}_{j<j'},\label{eq:neg1}\\
\mathcal{N}_{n,m}(k)&:=\frac{\|(\DS{n+m}{k}\DB{n+m}{k})^{\Gamma}\|_{1}-1}{2}=\frac12\bigg(\Big(\sum_{j}\sqrt{\mathfrak{h}(j)}\Big)^{2}-1\bigg)>0,\label{eq:neg2}\\
\sum_{j}\sqrt{\mathfrak{h}(j)}&=\Rbin{n+m}{k}^{-\frac12}\sum_{j}\phi_{1}^{\frac{j(m-k+j)}{2}}\,\phi_{2}^{\frac{(n-j)(k-j)}{2}}\,\Rbin{n}{j}^{\frac12}\Rbin{m}{k-j}^{\frac12},\label{eq:neg3}\\
\mathcal{E}^{(a)}_{n,m}(k)&:=\frac{1}{1-a}\log\sum_{j}\mathfrak{h}(j)^{a},\nn\\
\mathcal{E}^{(1/2)}_{n,m}(k)&=\log\big(1+2\,\mathcal{N}_{n,m}(k)\big),\label{eq:neg4}\\
\mathcal{N}_{n,m}(1)&=\frac{\sqrt{\phi_{1}^{m}\,\phi_{2}^{n}\,\pn{n}\,\pn{m}}}{\pn{n+m}},\nn\\
\lim_{\substack{k,m\to\infty\\ n=k+b}}\mathcal{N}_{n,m}(k)&=\frac12\bigg(\Big(\sum_{t}\sqrt{\mathfrak{d}_{b}(t)}\Big)^{2}-1\bigg),\label{eq:neg5}
\end{align}
where $b\in\mathbb{Z}$ is fixed and $\mathfrak{d}_{b}$ is the Durfee law of Theorem~\ref{thm:durfee}.
\end{theorem}
{\it Proof.}
By \eqref{eq:schmidt}, with $\ket{a_{j}}=\DS{n}{j}$ and $\ket{b_{j}}=\DS{m}{k-j}$, with real coefficients,
\begin{align*}
\big(\DS{n+m}{k}\DB{n+m}{k}\big)^{\Gamma}&=\sum_{j,j'}\sqrt{\mathfrak{h}(j)\,\mathfrak{h}(j')}\;\ket{a_{j}}\bra{a_{j'}}\otimes\ket{b_{j'}}\bra{b_{j}} .
\end{align*}
This operator leaves stable the lines $\mathbb{C}\,a_{j}\otimes b_{j}$, with eigenvalue $\mathfrak{h}(j)$, and the planes $\mathrm{Span}(a_{j}\otimes b_{j'},a_{j'}\otimes b_{j})$, where it exchanges the two vectors with the factor $\sqrt{\mathfrak{h}(j)\mathfrak{h}(j')}$, whence \eqref{eq:neg1}. The trace norm is the sum of the absolute values:
\begin{align*}
\sum_{j}\mathfrak{h}(j)+2\sum_{j<j'}\sqrt{\mathfrak{h}(j)\,\mathfrak{h}(j')}&=\Big(\sum_{j}\sqrt{\mathfrak{h}(j)}\Big)^{2},
\end{align*}
strictly larger than $1$ because at least two values of $j$ are possible. Relation \eqref{eq:neg3} is \eqref{eq:retro}, and the R\'enyi entropy of order $1/2$ is $2\log\sum_{j}\sqrt{\mathfrak{h}(j)}$. For $k=1$, $\mathcal{N}_{n,m}(1)=\sqrt{\mathfrak{h}(0)\mathfrak{h}(1)}$ with the values in the proof of Theorem~\ref{thm:ent-ent}. The limit follows from \eqref{eq:durfee-lim} and the bound $\sqrt{\mathfrak{h}(k-t)}\leq(\fq;\fq)_{\infty}^{-1}\fq^{t(t+b)/2}$, summable in $t$. \hfill\(\Box\)

The negativity \cite{VidalWerner2002} of the state with one up spin is thus the geometric mean of the two terms of the addition formula of $\pn{n+m}$. We turn to mixtures. For a law $p=(p_{0},p_{1},\ldots,p_{N})$ on $\{0,1,\ldots,N\}$, put
\begin{align}
\rho_{p}&:=\sum_{k=0}^{N}p_{k}\,\DS{N}{k}\DB{N}{k},\qquad \gamma_{k}:=\frac{p_{k}}{\ww_{N,k}^{2}},\nn\\
\mathsf{H}_{0}&:=(\gamma_{i+j})_{0\leq i,j\leq\lfloor N/2\rfloor},\qquad \mathsf{H}_{1}:=(\gamma_{i+j+1})_{0\leq i,j\leq\lfloor(N-1)/2\rfloor} .\label{eq:def-hankel}
\end{align}

\begin{theorem}[Moment criterion for separability]\label{thm:hankel}
Suppose $\Hphi$ and $N\geq2$. For a law $p$ on $\{0,1,\ldots,N\}$, the following assertions are equivalent:
\begin{enumerate}
\item[\textnormal{(i)}] $\rho_{p}$ is fully separable;
\item[\textnormal{(ii)}] the partial transpose of $\rho_{p}$ on the last $\lceil N/2\rceil$ spins is positive;
\item[\textnormal{(iii)}] the Hankel matrices $\mathsf{H}_{0}$ and $\mathsf{H}_{1}$ are positive;
\item[\textnormal{(iv)}] there is a probability law $\mu$ on $[0,+\infty]$ such that $p_{k}=\int b^{(2)}_{N,\zeta}(k)\,d\mu(\zeta)$ for all $k$, with $b^{(2)}_{N,\infty}(k)=\delta_{k,N}$.
\end{enumerate}
\end{theorem}
{\it Proof.}
(iv)$\Rightarrow$(i). By the proof of Theorem~\ref{thm:coherent}, $\sum_{k}b^{(2)}_{N,\zeta}(k)\DS{N}{k}\DB{N}{k}$ is the average over the phase of the product states $\ket{\sqrt{\zeta}e^{\mathrm{i}\theta}}_{N}$, and $\DS{N}{N}=\ket{1\cdots1}$. (i)$\Rightarrow$(ii) is Peres' criterion \cite{Peres1996}.

(ii)$\Rightarrow$(iii). Let $n=\lfloor N/2\rfloor$ and $m=N-n$. With \eqref{eq:schmidt},
\begin{align*}
\rho_{p}^{\Gamma}&=\sum_{k=0}^{N}p_{k}\sum_{j,j'}\sqrt{\mathfrak{h}_{n,m;k}(j)\,\mathfrak{h}_{n,m;k}(j')}\;\DS{n}{j}\DB{n}{j'}\otimes\DS{m}{k-j'}\DB{m}{k-j} .
\end{align*}
The element between the vectors $D_{n,j}\otimes D_{m,l}$ and $D_{n,j'}\otimes D_{m,l'}$ is nonzero only if $l=k-j'$ and $l'=k-j$, hence if $j-l=j'-l'=:c$ and $k=j+j'-c$. The operator is thus the direct sum of blocks indexed by $c$. With \eqref{eq:retro}, $(n-j)(k-j)=(n-j)l'$ and $(n-j')(k-j')=(n-j')l$, the element of block $c$ is
\begin{align*}
&\frac{p_{k}}{\qbins{N}{k}}\;\fq^{\frac{(n-j)l'+(n-j')l}{2}}\,\bigg(\qbin{n}{j}\,\qbin{m}{l'}\,\qbin{n}{j'}\,\qbin{m}{l}\bigg)^{\frac12},\\
&\frac{(n-j)l'+(n-j')l}{2}=\frac{n(l+l')}{2}-jj'+\frac{c(j+j')}{2} .
\end{align*}
On the other hand, $\ww_{N,k}^{2}=\phi_{1}^{\binom N2}\fq^{\binom k2}\qbins{N}{k}$, by \eqref{eq:conv-binom}, and, with $k=j+j'-c$,
\begin{align*}
\frac{p_{k}}{\qbins{N}{k}}&=\phi_{1}^{\binom N2}\,\fq^{\binom k2}\,\gamma_{k},\qquad
\binom{j+j'-c}{2}-jj'=\frac{j^{2}+j'^{2}}{2}-\Big(c+\frac12\Big)(j+j')+\frac{c^{2}+c}{2} .
\end{align*}
The total exponent of $\fq$ is therefore a sum of a function of $j$, the same function of $j'$ and a constant: the element of block $c$ has the form $C_{c}\,d_{c}(j)\,d_{c}(j')\,\gamma_{j+j'-c}$, with $C_{c}>0$ and $d_{c}>0$. The block is positive if and only if the matrix $(\gamma_{j+j'-c})$ is, over the $j$ such that $0\leq j\leq n$ and $0\leq j-c\leq m$. For $c=0$, this is $\mathsf{H}_{0}$. For $c=-1$, $0\leq j\leq\min(n,m-1)=\lfloor(N-1)/2\rfloor$, and this is $\mathsf{H}_{1}$.

(iii)$\Rightarrow$(iv). Let $\mathscr{C}\subset\mathbb{R}^{N+1}$ be the convex cone generated by the vectors $(1,\zeta,\ldots,\zeta^{N})$, $\zeta\geq0$, and $(0,\ldots,0,1)$; it is closed, being generated by a compact set (the image of $[0,\infty]$ after normalization) whose convex hull does not contain the origin. A linear form $(\gamma_{k})\mapsto\sum_{k}c_{k}\gamma_{k}$ is nonnegative on $\mathscr{C}$ if and only if the polynomial $P(t)=\sum_{k}c_{k}t^{k}$ is nonnegative on $[0,\infty)$. Such a polynomial is a product of factors $(t-t_{0})^{2}$, $(t-t_{1})^{2}+t_{2}^{2}$ and $t+t_{3}$, $t_{3}\geq0$, up to a positive constant; since
\begin{align*}
(\sigma_{0}+t\,\sigma_{1})(\tau_{0}+t\,\tau_{1})&=\big(\sigma_{0}\tau_{0}+t^{2}\sigma_{1}\tau_{1}\big)+t\,\big(\sigma_{0}\tau_{1}+\sigma_{1}\tau_{0}\big),
\end{align*}
$P=\sum_{s}A_{s}^{2}+t\sum_{s}B_{s}^{2}$, with $2\deg A_{s}\leq N$ and $2\deg B_{s}+1\leq N$. Writing $\mathbf{a}_{s}$, $\mathbf{b}_{s}$ for the coefficient vectors,
\begin{align*}
\sum_{k=0}^{N}c_{k}\,\gamma_{k}&=\sum_{s}\mathbf{a}_{s}^{\mathsf{T}}\,\mathsf{H}_{0}\,\mathbf{a}_{s}+\sum_{s}\mathbf{b}_{s}^{\mathsf{T}}\,\mathsf{H}_{1}\,\mathbf{b}_{s}\geq0 .
\end{align*}
By separation of convex sets, $(\gamma_{k})\in\mathscr{C}$: $\gamma_{k}=\int_{[0,\infty)}\zeta^{k}\,dm(\zeta)+c\,\delta_{k,N}$, with $m\geq0$ and $c\geq0$. Putting $d\mu=(1\oplus\zeta)^{N}_{\mathcal{R}(p,q)}\,dm$ on $[0,\infty)$ and $\mu(\{\infty\})=c\,\ww_{N,N}^{2}$, one gets $p_{k}=\ww_{N,k}^{2}\gamma_{k}=\int b^{(2)}_{N,\zeta}(k)\,d\mu(\zeta)$, and the sum over $k$ shows that $\mu$ is a probability. \hfill\(\Box\)

For $\fq=1$, the separability of mixtures of Dicke states was characterized by partial transposition in \cite{Yu2016}. Theorem~\ref{thm:hankel} is its deformed form, with a physical reading: the separable states that are diagonal in the Dicke basis are exactly the Fermi gases with random fugacity. The deformed beta law supplies the family in which the measure $\mu$ is explicit, and the theorem gives the condition for entanglement as soon as one departs from it.

\begin{corollary}[Explicit witnesses and entanglement threshold]\label{cor:threshold}
Suppose $\Hphi$, $N\geq2$, $1\leq k\leq N-1$, $x,y>0$, and let $p$ be a law on $\{0,1,\ldots,N\}$. Then:
\begin{enumerate}
\item[\textnormal{(i)}] if $\rho_{p}$ is separable, then
\begin{align}
p_{k}^{2}&\leq\frac{\pn{k+1}\,\pn{N-k+1}}{\phi_{1}\phi_{2}\,\pn{k}\,\pn{N-k}}\;p_{k-1}\,p_{k+1};\label{eq:wit1}
\end{align}
\item[\textnormal{(ii)}] the state $(1-\lambda)\,\rho_{N;x,y}+\lambda\,\DS{N}{k}\DB{N}{k}$, $0\leq\lambda<1$, is entangled as soon as
\begin{align}
\frac{\lambda}{1-\lambda}&>\pi_{N;x,y}(k)\,\bigg(\sqrt{\frac{\pn{x+k}\,\pn{y+N-k}}{\phi_{1}\phi_{2}\,\pn{x+k-1}\,\pn{y+N-k-1}}}-1\bigg),\label{eq:wit2}
\end{align}
and, for $N=2$, $k=1$, this condition is necessary and sufficient;
\item[\textnormal{(iii)}] if $p_{0}=0$ and $p\neq\delta_{N}$, or if $p_{N}=0$ and $p\neq\delta_{0}$, then $\rho_{p}$ is entangled.
\end{enumerate}
\end{corollary}
{\it Proof.}
(i) By (iv) of the theorem, $\gamma_{k}$ is a moment sequence, and the Cauchy-Schwarz inequality gives $\gamma_{k}^{2}\leq\gamma_{k-1}\gamma_{k+1}$. With the quotient of weights in the proof of Theorem~\ref{thm:symbols},
\begin{align*}
\frac{\ww_{N,k}^{4}}{\ww_{N,k-1}^{2}\,\ww_{N,k+1}^{2}}&=\frac{\phi_{1}^{-(N-k)}\,\phi_{2}^{k-1}\,\pn{N-k+1}}{\pn{k}}\cdot\frac{\pn{k+1}}{\phi_{1}^{-(N-k-1)}\,\phi_{2}^{k}\,\pn{N-k}}\\
&=\frac{\pn{k+1}\,\pn{N-k+1}}{\phi_{1}\phi_{2}\,\pn{k}\,\pn{N-k}} .
\end{align*}
(ii) Let $R_{k}$ be this quotient and $\pi=\pi_{N;x,y}$. The law of the mixture takes the values $(1-\lambda)\pi(k)+\lambda$ at $k$ and $(1-\lambda)\pi(k\pm1)$ at $k\pm1$, so that \eqref{eq:wit1} is violated if and only if $\frac{\lambda}{1-\lambda}>\sqrt{R_{k}\,\pi(k-1)\,\pi(k+1)}-\pi(k)$. By the proof of Theorem~\ref{thm:diag-rep}, $\pi(k)/\ww_{N,k}^{2}$ is, up to a factor independent of $k$, $\fq^{k(x+y)}\phi_{1}^{k}\,\BB(x+k,y+N-k)$, and \eqref{eq:II-shift2} gives
\begin{align*}
\frac{R_{k}\,\pi(k-1)\,\pi(k+1)}{\pi(k)^{2}}&=\frac{\BB(x+k-1,y+N-k+1)\,\BB(x+k+1,y+N-k-1)}{\BB(x+k,y+N-k)^{2}}\\
&=\phi_{1}^{-1}\,\phi_{2}^{-1}\,\frac{\pn{x+k}\,\pn{y+N-k}}{\pn{x+k-1}\,\pn{y+N-k-1}},
\end{align*}
where the exponents come from the second differences of $\frac{u(u-1)}{2}$ and $\frac{k(k-1)}{2}$, equal to $1$. For $N=2$, (iii) of the theorem reduces to $\gamma_{1}\geq0$ and $\gamma_{0}\gamma_{2}\geq\gamma_{1}^{2}$. (iii) If $\rho_{p}$ is separable and $p_{0}=\int b^{(2)}_{N,\zeta}(0)\,d\mu(\zeta)=0$, then $\mu$ is carried by $\{\infty\}$, since $b^{(2)}_{N,\zeta}(0)>0$ for $\zeta<\infty$, and $p=\delta_{N}$. Similarly, $p_{N}=0$ implies $\mu=\delta_{0}$. \hfill\(\Box\)

The reproducing kernel also detects product states, through its zeros.

\begin{theorem}[Product states of the multiplet and zeros of the kernel]\label{thm:product}
Suppose $\Hphi$, $n\geq2$ and $\psi\in\mathfrak{D}_{n}$ of norm $1$, and let $\widehat{\psi}$ be the polynomial \eqref{eq:bargmann}. Then $\psi$ is a product state if and only if one of the following equivalent conditions holds:
\begin{enumerate}
\item[\textnormal{(i)}] $\psi$ is, up to a phase, a coherent state $\ket{z_{0}}_{n}$, $z_{0}\in\mathbb{C}$, or $\ket{1\cdots1}$;
\item[\textnormal{(ii)}] $\widehat{\psi}$ is constant, or proportional to $z^{n}$, or of degree $n$ with zeros the geometric progression $-\frac{1}{z_{0}}\big(\frac{\phi_{1}}{\phi_{2}}\big)^{i}$, $0\leq i\leq n-1$;
\item[\textnormal{(iii)}] $\max_{z\in\mathbb{C}\cup\{\infty\}}\QQ_{\ket{\psi}\bra{\psi}}(z)=1$.
\end{enumerate}
Moreover, for $1\leq k\leq n-1$, $\max_{z}|\braket{z}{D_{n,k}}|^{2}=\max_{\zeta>0}b^{(2)}_{n,\zeta}(k)$ is attained at the unique $\zeta_{k}$ such that $\sum_{i=0}^{n-1}\rho_{i}(\zeta_{k})=k$.
\end{theorem}
{\it Proof.}
Let $\psi=\bigotimes_{i}(\alpha_{i}\ket{0}+\beta_{i}\ket{1})\in\mathfrak{D}_{n}$. By the proof of Theorem~\ref{thm:parent}, $h_{i}\psi=0$ for all $i$, that is $\alpha_{i}\beta_{i+1}=\fq^{1/2}\beta_{i}\alpha_{i+1}$ for all $i$. If some $\alpha_{i}$ is zero, then $\beta_{i}\neq0$, and these relations give $\alpha_{i+1}=0$ and $\alpha_{i-1}=0$, so all the $\alpha_{i}$ vanish and $\psi=\ket{1\cdots1}$ up to a phase. Otherwise $\beta_{i+1}/\alpha_{i+1}=\fq^{1/2}\beta_{i}/\alpha_{i}$, so $\beta_{i}/\alpha_{i}=z_{0}\fq^{i/2}$, and $\psi$ is $\ket{z_{0}}_{n}$ up to a phase. The converse is definition \eqref{eq:def-coh}. For (ii), \eqref{eq:ww} and \eqref{eq:bargmann} give
\begin{align*}
\widehat{\ket{z_{0}}_{n}}(z)&=\frac{\sum_{k=0}^{n}\ww_{n,k}^{2}\,(z_{0}z)^{k}}{\sqrt{(1\oplus|z_{0}|^{2})^{n}_{\mathcal{R}(p,q)}}}=\frac{\prod_{i=0}^{n-1}(\phi_{1}^{i}+\phi_{2}^{i}z_{0}z)}{\sqrt{(1\oplus|z_{0}|^{2})^{n}_{\mathcal{R}(p,q)}}},
\end{align*}
constant if $z_{0}=0$, and $\widehat{\psi}$ determines $\psi$. For (iii), $\QQ_{\ket{\psi}\bra{\psi}}(z)=|\braket{z}{\psi}|^{2}\leq1$, with equality if and only if $\psi$ and $\ket{z}$ are collinear, the maximum being attained on the compact sphere, where $z=\infty$ corresponds to $\ket{1\cdots1}$. Finally,
\begin{align*}
\zeta\,\frac{d}{d\zeta}\log b^{(2)}_{n,\zeta}(k)&=k-\sum_{i=0}^{n-1}\frac{\zeta\phi_{2}^{i}}{\phi_{1}^{i}+\zeta\phi_{2}^{i}}=k-\sum_{i=0}^{n-1}\rho_{i}(\zeta),
\end{align*}
strictly decreasing in $\zeta$ from $k$ to $k-n$. \hfill\(\Box\)

The quantity $1-\max_{z}\QQ$ is an upper bound for the geometric measure of entanglement, since the coherent states are product states; the optimal fugacity $\zeta_{k}$ is the one whose mean particle number is exactly $k$. Let us finally return to pairs of spins.

\begin{proposition}[Entanglement of formation and negativity of two spins]\label{prop:eof}
Under the hypotheses of Theorem~\ref{thm:two-spin}, with $c=\sqrt{p_{10}p_{01}}$, the entanglement of formation $E_{F}$ and the negativity $\mathcal{N}_{i,i'}$ of $\rho_{i,i'}$ are
\begin{align}
E_{F}(\rho_{i,i'})&=h\bigg(\frac{1+\sqrt{1-\mathcal{C}_{i,i'}^{2}}}{2}\bigg),\qquad
\mathcal{N}_{i,i'}=\max\bigg(0,\ \frac{\sqrt{(p_{00}-p_{11})^{2}+4c^{2}}-p_{00}-p_{11}}{2}\bigg),\label{eq:eof1}\\
\mathcal{C}_{i,i'}\big(\DS{n}{k}\big)&=\frac{2\,\fq^{\frac{i+i'}{2}}}{\ZF{n}{k}}\,\Big(\varepsilon_{k-1}-\sqrt{\varepsilon_{k}\,\varepsilon_{k-2}}\Big),\qquad 1\leq k\leq n-1,\label{eq:eof2}
\end{align}
where $\varepsilon_{r}$ is the elementary symmetric function of degree $r$ of the $\fq^{l}$, $0\leq l\leq n-1$, $l\neq i,i'$, and $\ZF{n}{k}=\fq^{\binom k2}\qbins{n}{k}$. The entanglement of formation is strictly positive exactly when $\mathrm{Cov}(\xi_{i},\xi_{i'})<0$.
\end{proposition}
{\it Proof.}
The first formula is Wootters' \cite{Wootters1998}, with natural logarithm. The partial transposition of \eqref{eq:two-spin} moves the element $c$ between $\ket{00}$ and $\ket{11}$. Its eigenvalues are $p_{01}$, $p_{10}$ and
\begin{align*}
&\frac{p_{00}+p_{11}\pm\sqrt{(p_{00}-p_{11})^{2}+4c^{2}}}{2},
\end{align*}
and the only one that can be negative gives $\mathcal{N}_{i,i'}$. Relation \eqref{eq:eof2} follows from \eqref{eq:concurrence} and the values of $p_{ab}$ in the proof of Theorem~\ref{thm:entangle}. Finally $\mathcal{C}\mapsto h\big((1+\sqrt{1-\mathcal{C}^{2}})/2\big)$ is increasing and vanishes only at $0$. \hfill\(\Box\)

\begin{theorem}[Exact entanglement of a two-spin mixture]\label{thm:two-mix}
Suppose $\Hphi$, $x,y>0$ and $0\leq\lambda\leq1$, and put $\rho_{\lambda}:=(1-\lambda)\,\rho_{2;x,y}+\lambda\,\DS{2}{1}\DB{2}{1}$ and $s=x+y$. Then
\begin{align}
\mathcal{C}(\rho_{\lambda})&=\frac{2\sqrt{\phi_{1}\phi_{2}}}{\pn{2}}\,\max\big(0,\ \lambda-(1-\lambda)\,t_{\mathrm{c}}\big),\label{eq:tm1}\\
\lambda_{\mathrm{c}}&:=\inf\{\lambda:\ \mathcal{C}(\rho_{\lambda})>0\}=\frac{t_{\mathrm{c}}}{1+t_{\mathrm{c}}}\in(0,1),\label{eq:tm2}\\
t_{\mathrm{c}}&:=\pi_{2;x,y}(1)\,\bigg(\sqrt{\frac{\pn{x+1}\,\pn{y+1}}{\phi_{1}\phi_{2}\,\pn{x}\,\pn{y}}}-1\bigg),\label{eq:tm3}\\
\pi_{2;x,y}(1)&=\pn{2}\,\frac{\phi_{1}^{x}\phi_{2}^{y}\,\pn{x}\,\pn{y}}{\pn{s}\,\pn{s+1}},\nn\\
E_{F}(\rho_{\lambda})&=h\bigg(\frac{1+\sqrt{1-\mathcal{C}(\rho_{\lambda})^{2}}}{2}\bigg),\nn\\
E_{F}\big(\DS{2}{1}\DB{2}{1}\big)&=h\Big(\frac{\phi_{1}}{\phi_{1}+\phi_{2}}\Big)=\mathcal{E}_{1,1}(1).\label{eq:tm4}
\end{align}
\end{theorem}
{\it Proof.}
The state $\rho_{\lambda}$ has the form \eqref{eq:two-spin}. With \eqref{eq:mat3} and $\DS{2}{1}\DB{2}{1}$,
\begin{align*}
p_{00}\,p_{11}&=(1-\lambda)^{2}\,\frac{\phi_{1}^{2x}\,\phi_{2}^{2y}\,\pn{x}\pn{x+1}\pn{y}\pn{y+1}}{\pn{s}^{2}\,\pn{s+1}^{2}},\\
\sqrt{p_{10}\,p_{01}}&=\sqrt{\phi_{1}\phi_{2}}\,\bigg(\frac{\lambda}{\pn{2}}+(1-\lambda)\,\frac{\phi_{1}^{x}\phi_{2}^{y}\,\pn{x}\pn{y}}{\pn{s}\,\pn{s+1}}\bigg),
\end{align*}
and $\mathcal{C}=2\max(0,\sqrt{p_{10}p_{01}}-\sqrt{p_{00}p_{11}})$ by \eqref{eq:concurrence}; taking out the factor $\sqrt{\phi_{1}\phi_{2}}/\pn{2}$ gives \eqref{eq:tm1}. The bracket in \eqref{eq:tm3} is strictly positive, since
\begin{align*}
\pn{x+1}\,\pn{y+1}&=\big(\phi_{1}\pn{x}+\phi_{2}^{x}\big)\big(\phi_{2}\pn{y}+\phi_{1}^{y}\big)\\
&=\phi_{1}\phi_{2}\,\pn{x}\pn{y}+\phi_{1}^{y+1}\pn{x}+\phi_{2}^{x+1}\pn{y}+\phi_{1}^{y}\phi_{2}^{x}\\
&>\phi_{1}\phi_{2}\,\pn{x}\pn{y} .
\end{align*}
The function of $\lambda$ in \eqref{eq:tm1} is affine and increasing, strictly negative at $0$ and strictly positive at $1$; it vanishes for $\lambda/(1-\lambda)=t_{\mathrm{c}}$. Finally, for $\lambda=1$, $\mathcal{C}=2\sqrt{\phi_{1}\phi_{2}}/(\phi_{1}+\phi_{2})$, so
\begin{align*}
\sqrt{1-\mathcal{C}^{2}}&=\sqrt{\frac{(\phi_{1}+\phi_{2})^{2}-4\phi_{1}\phi_{2}}{(\phi_{1}+\phi_{2})^{2}}}=\frac{\phi_{1}-\phi_{2}}{\phi_{1}+\phi_{2}},\qquad
\frac{1+\sqrt{1-\mathcal{C}^{2}}}{2}=\frac{\phi_{1}}{\phi_{1}+\phi_{2}},
\end{align*}
and \eqref{eq:EE5} with $n=m=1$ gives the same entropy. \hfill\(\Box\)

The threshold $\lambda_{\mathrm{c}}$ measures the robustness of the separability of the gas with random fugacity: a finite proportion of Dicke state is needed to create entanglement in it, and this proportion is explicit in $\mathcal{R}(p,q)-$deformed numbers. Deformation also reduces the available maximal entanglement, from $\log2$ to $h(\phi_{1}/(\phi_{1}+\phi_{2}))$.

\section{Information and entropies}\label{sec:entropy}

\emph{The classical and quantum correlations of the chain are compared in terms of entropy. We treat first entanglement and coherence, then the entropies arising from the density function and the kernel. For discrete variables, $S[X]=-\sum_{x}\PP(X=x)\log\PP(X=x)$, $S[X|Y]=\sum_{y}\PP(Y=y)\,S[X|Y=y]$ and $I(X;Y)=S[X]-S[X|Y]$, and $S(\rho)=-\mathrm{Tr}\,\rho\log\rho$ for a density operator \cite{CoverThomas2006}.}

\subsection{Information, entanglement and coherence}\label{subsec:ent-quantum}

The retrodiction law \eqref{eq:retro} is the spectrum of the reduced state of a block. Its entropy is therefore at once a classical uncertainty and a measure of entanglement.

\begin{theorem}[Entanglement entropy of the chain]\label{thm:ent-ent}
Suppose $\Hphi$, $n,m\in\mathbb{N}$, $1\leq k\leq n+m-1$. The entanglement entropy $\mathcal{E}_{n,m}(k)$ of $\DS{n+m}{k}$ between the first $n$ and the last $m$ spins, the von Neumann entropy of \eqref{eq:reduced}, satisfies
\begin{align}
\mathcal{E}_{n,m}(k)&=S[k_{n}\,|\,k_{n+m}=k]=-\sum_{j}\mathfrak{h}_{n,m;k}(j)\,\log\mathfrak{h}_{n,m;k}(j)\label{eq:EE1}\\
&=\log\qbin{n+m}{k}+\sum_{j}\mathfrak{h}_{n,m;k}(j)\Big(\beta\delta\,(n-j)(k-j)-\log\qbin{n}{j}-\log\qbin{m}{k-j}\Big),\label{eq:EE2}\\
S[\xi\,|\,k_{n+m}=k]&=\mathcal{E}_{n,m}(k)+\sum_{j}\mathfrak{h}_{n,m;k}(j)\Big(S[\xi\,|\,k_{n}=j]+S[\xi\,|\,k_{m}=k-j]\Big),\label{eq:EE3}\\
0<\mathcal{E}_{n,m}(k)&\leq\log\big(1+\min(n,m,k,n+m-k)\big),\label{eq:EE4}\\
\mathcal{E}_{n,m}(1)&=h\Big(\frac{\phi_{1}^{m}\,\pn{n}}{\pn{n+m}}\Big),\qquad \frac{\phi_{1}^{m}\,\pn{n}}{\pn{n+m}}+\frac{\phi_{2}^{n}\,\pn{m}}{\pn{n+m}}=1,\label{eq:EE5}
\end{align}
where $S[\xi|k_{r}=\cdot]$ denotes the entropy \eqref{eq:cent-F} for $r$ levels.
\end{theorem}
{\it Proof.}
The eigenvalues of \eqref{eq:reduced} are the $\mathfrak{h}_{n,m;k}(j)$, whence \eqref{eq:EE1}. Replacing $\log\mathfrak{h}$ by its value from \eqref{eq:retro},
\begin{align*}
-\log\mathfrak{h}_{n,m;k}(j)&=\log\qbin{n+m}{k}-(n-j)(k-j)\log\fq-\log\qbin{n}{j}-\log\qbin{m}{k-j},
\end{align*}
one gets \eqref{eq:EE2}. Given $k_{n+m}=k$ and $k_{n}=j$, the two blocks are independent, with laws $\fq^{\mathrm{inv}(e)}/\qbins{n}{j}$ and $\fq^{\mathrm{inv}(e')}/\qbins{m}{k-j}$ by \eqref{eq:inv-concat}; the chain rule gives \eqref{eq:EE3}. The number of possible values of $j$ is $\min(n,k)-\max(0,k-m)+1=1+\min(n,m,k,n+m-k)$: indeed,
\begin{align*}
\min(n,k)-\max(0,k-m)&=\min(n,k)+\min(0,m-k)\\
&=\min\big(n,\ k,\ n+m-k,\ m\big),
\end{align*}
and this number is at least $2$, whence \eqref{eq:EE4}. For $k=1$, \eqref{eq:retro} gives $\mathfrak{h}(1)=\phi_{1}^{m}\pn{n}/\pn{n+m}$ and $\mathfrak{h}(0)=\phi_{2}^{n}\pn{m}/\pn{n+m}$, whose sum is $1$ by \eqref{eq:B-add}. \hfill\(\Box\)

For a single up spin, the entanglement between two blocks is thus the binary entropy of the two terms of the addition formula $\pn{n+m}=\phi_{1}^{m}\pn{n}+\phi_{2}^{n}\pn{m}$: an algebraic identity becomes a measure of quantum information.

\begin{theorem}[Domain wall and Durfee law]\label{thm:durfee}
Suppose $\Hphi$, $a\in\mathbb{Z}$, and put, for $t\geq t_{0}:=\max(0,-a)$,
\begin{align}
\mathfrak{d}_{a}(t)&:=(\fq;\fq)_{\infty}\,\frac{\fq^{t(t+a)}}{(\fq;\fq)_{t}\,(\fq;\fq)_{t+a}}
=(\fq;\fq)_{\infty}\,\frac{\phi_{1}^{\binom{t+1}{2}+\binom{t+a+1}{2}-t(t+a)}\,\phi_{2}^{\,t(t+a)}}{(\phi_{1}-\phi_{2})^{2t+a}\,\pf{t}\,\pf{t+a}} .\label{eq:durfee}
\end{align}
Then $\mathfrak{d}_{a}$ is a probability law, and, as $k,m\to\infty$ with $n=k+a$,
\begin{align}
\mathfrak{h}_{n,m;k}(k-t)&\longrightarrow\mathfrak{d}_{a}(t),\qquad
\mathcal{E}_{n,m}(k)\longrightarrow\mathcal{E}_{\infty}(a):=-\sum_{t\geq t_{0}}\mathfrak{d}_{a}(t)\,\log\mathfrak{d}_{a}(t)\in(0,\infty),\label{eq:durfee-lim}\\
\mathcal{E}_{\infty}(a)&=-\log(\fq;\fq)_{\infty}+\sum_{t\geq t_{0}}\mathfrak{d}_{a}(t)\Big(\beta\delta\,t(t+a)+\log(\fq;\fq)_{t}+\log(\fq;\fq)_{t+a}\Big),\label{eq:durfee-S}\\
\lim_{a\to\pm\infty}\mathcal{E}_{\infty}(a)&=0,\qquad \mathcal{E}_{\infty}(-a)=\mathcal{E}_{\infty}(a) .\label{eq:durfee-dec}
\end{align}
\end{theorem}
{\it Proof.}
For $j=k-t$ and $n=k+a$, one has $n-j=t+a$, $k-j=t$, and \eqref{eq:retro} gives
\begin{align*}
\mathfrak{h}_{n,m;k}(k-t)&=\fq^{t(t+a)}\,\frac{\qbins{k+a}{t+a}\,\qbins{m}{t}}{\qbins{k+a+m}{k}}\\
&=\fq^{t(t+a)}\,\frac{(\fq;\fq)_{k+a}}{(\fq;\fq)_{t+a}(\fq;\fq)_{k-t}}\cdot\frac{(\fq;\fq)_{m}}{(\fq;\fq)_{t}(\fq;\fq)_{m-t}}\cdot\frac{(\fq;\fq)_{k}\,(\fq;\fq)_{a+m}}{(\fq;\fq)_{k+a+m}}\\
&\underset{k,m\to\infty}{\longrightarrow}\frac{\fq^{t(t+a)}}{(\fq;\fq)_{t+a}(\fq;\fq)_{t}}\,(\fq;\fq)_{\infty} .
\end{align*}
Since $\qbins{N}{r}\leq1/(\fq;\fq)_{\infty}$ and $\qbins{N}{r}\geq1$, one has the uniform bound $\mathfrak{h}_{n,m;k}(k-t)\leq(\fq;\fq)_{\infty}^{-2}\,\fq^{t(t+a)}$, summable in $t$ together with its product by its logarithm. Dominated convergence gives the sum $\sum_{t}\mathfrak{d}_{a}(t)=1$, which is the identity of Durfee and Cauchy \cite{Andrews1976}, and, the function $u\mapsto-u\log u$ being increasing near $0$, the convergence of the entropies. The second form of \eqref{eq:durfee} is obtained like \eqref{eq:pair-weight}, and \eqref{eq:durfee-S} is the expectation of $-\log\mathfrak{d}_{a}$. The exchange $t\mapsto t+a$ gives $\mathfrak{d}_{-a}(t+a)=\mathfrak{d}_{a}(t)$, whence the symmetry. Finally, for $a\geq0$, $1-\mathfrak{d}_{a}(0)=1-(\fq;\fq)_{\infty}/(\fq;\fq)_{a}\to0$ and $\mathfrak{d}_{a}(t)\leq(\fq;\fq)_{\infty}^{-1}\fq^{t(t+a)}$, so $\mathcal{E}_{\infty}(a)\to0$ by dominated convergence. \hfill\(\Box\)

Entanglement therefore remains bounded as the chain grows: it is localized around the wall that separates the occupied region from the empty one, and it dies out as the cut moves away. Its spectrum is the law of the side $t$ of the Durfee rectangle $t\times(t+a)$ of a random partition, a central object in the combinatorics of partitions: $t$ is the number of particles excited beyond the cut, and $t+a$ the number of holes before it.

\begin{corollary}[Rényi entropies of order two]\label{cor:renyi}
Suppose $\Hphi$, $x,y>0$, $s=x+y$, $n,m\in\mathbb{N}$, $1\leq k\leq m$ and $a\in\mathbb{N}\cup\{0\}$, and set $S^{(2)}(\rho):=-\log\mathrm{Tr}\,\rho^{2}$. Then
\begin{align}
S^{(2)}(\rho_{n;x,y})&=2\log\frac{\Pch{\pn{s}}{n}}{\phi_{1}^{nx}\,\Pch{\pn{y}}{n}}-\log\,\Rhyp{4}{3}{-n,\,-n,\,x,\,x}{1,\,1-n-y,\,1-n-y}{\phi_{1}^{2-2s}\phi_{2}^{2}}\nn\\
&\leq S(\rho_{n;x,y}),\label{eq:re1}\\
\mathcal{E}^{(2)}_{n,m}(k)&=2\log\frac{\Rbins{n+m}{k}}{\phi_{2}^{nk}\,\Rbins{m}{k}}-\log\,\Rhyp{4}{3}{-n,\,-n,\,-k,\,-k}{1,\,m-k+1,\,m-k+1}{\phi_{1}^{2(n+m+1)}\phi_{2}^{2}}\nn\\
&\leq\mathcal{E}_{n,m}(k),\label{eq:re2}\\
\lim_{\substack{k,m\to\infty\\ n=k+a}}\mathcal{E}^{(2)}_{n,m}(k)&=2\log\frac{(\fq;\fq)_{a}}{(\fq;\fq)_{\infty}}-\log\,\qhyp{0}{3}{\text{---}}{\fq,\,\fq^{a+1},\,\fq^{a+1}}{\fq^{2a+2}}\nn\\
&\leq\mathcal{E}_{\infty}(a),\label{eq:re3}
\end{align}
where $\mathcal{E}^{(2)}_{n,m}(k)$ is the entropy \eqref{eq:neg4} of order $2$ of $\DS{n+m}{k}$ between the two blocks.
\end{corollary}
{\it Proof.}
The three equalities are the logarithms of \eqref{eq:hB-pur}, \eqref{eq:hB-h2} and \eqref{eq:hB-durf2}. For the limit, with $n=k+a$, \eqref{eq:durfee-lim} gives the convergence of each term, and the bound $\mathfrak{h}_{n,m;k}(k-t)\leq(\fq;\fq)_{\infty}^{-2}\fq^{t(t+a)}$ established in the proof of Theorem~\ref{thm:durfee} allows dominated convergence of the sum of squares. The inequalities are Jensen's: for a law $(p_{j})$,
\begin{align*}
-\log\sum_{j}p_{j}^{2}&=-\log\sum_{j}p_{j}\cdot p_{j}\leq-\sum_{j}p_{j}\log p_{j} .
\end{align*}
\hfill\(\Box\)

These lower bounds require no logarithm of the terms of the law. A single finite hypergeometric series suffices to assert that a block is entangled with the rest, and to say by how much at least.

\begin{theorem}[Coherence and quantum conditional entropy]\label{thm:coherence}
Suppose $\Hphi$, $x,y>0$, $n,m\in\mathbb{N}$ and $0\leq k\leq n$. Write $S(\rho)=-\mathrm{Tr}\,\rho\log\rho$, and let $\mathcal{C}_{\mathrm{rel}}(\rho):=S(\mathrm{diag}\,\rho)-S(\rho)$ be the relative entropy of coherence \cite{BaumgratzCramerPlenio2014} in the basis $\{\ket{e}\}$. Then
\begin{align}
S(\rho_{n;x,y})&=S[k_{n}],\qquad \mathcal{C}_{\mathrm{rel}}(\rho_{n;x,y})=S[\xi\,|\,k_{n}],\label{eq:coh1}\\
\mathcal{C}_{\mathrm{rel}}\big(\DS{n}{k}\DB{n}{k}\big)&=\log\qbin{n}{k}+\beta\delta\,\iota_{n,k},\label{eq:coh2}\\
S(\rho_{n+m;x,y})-S(\rho_{n;x,y})&=S[k_{n+m}]-S[k_{n}]\geq0,\label{eq:qcond}\\
S[k_{n+m}]&\leq S[k_{n}]+S[k_{n+m}-k_{n}],\label{eq:qmutual}
\end{align}
where $\xi$ and $k_{n}$ are those of Theorem~\ref{thm:FD-urn}.
\end{theorem}
{\it Proof.}
The nonzero eigenvalues of $\rho_{n;x,y}$ are the $\pi_{n;x,y}(k)=\PP(k_{n}=k)$, by \eqref{eq:rho}, and its diagonal part is the law of $\xi$, by \eqref{eq:rho-diag}. Hence
\begin{align*}
\mathcal{C}_{\mathrm{rel}}(\rho_{n;x,y})&=S[\xi]-S[k_{n}]=S[\xi|k_{n}].
\end{align*}
For a pure state, $S(\rho)=0$ and the diagonal part is the law \eqref{eq:FD-uniform}, of entropy \eqref{eq:cent-F}. For \eqref{eq:qcond}, the map $\rho_{AB}\mapsto S(\rho_{AB})-S(\rho_{A})$ is concave, a consequence of strong subadditivity \cite{LiebRuskai1973}; it vanishes on the pure product states $\ket{z}_{n+m}=\ket{z}_{n}\otimes\ket{z\fq^{n/2}}_{m}$, and $\rho_{n+m;x,y}$ is a mixture of these, with reduction $\rho_{n;x,y}$ by \eqref{eq:consistent}. Hence
\begin{align*}
S(\rho_{n+m;x,y})-S(\rho_{n;x,y})&\geq\EE\Big[\frac{1}{2\pi}\int_{0}^{2\pi}0\,d\theta\Big]=0 .
\end{align*}
Finally, $k_{n+m}=k_{n}+(k_{n+m}-k_{n})$ is a function of the pair $(k_{n},k_{n+m}-k_{n})$, whence \eqref{eq:qmutual} by subadditivity of the Shannon entropy. \hfill\(\Box\)

The classical conditional entropy of the Fermi gas, given the number of particles, is thus the quantum coherence of the spin chain. The monotonicity \eqref{eq:qcond} of the entropy of the deformed P\'olya law, a purely classical statement, is obtained here from the separability of the associated quantum state.

\begin{theorem}[Excess of quantum information]\label{thm:excess}
Suppose $\Hphi$, $x,y>0$ and $n,m\in\mathbb{N}$. Let $\xi^{A}=(\xi_{i})_{0\leq i<n}$, $\xi^{B}=(\xi_{i})_{n\leq i<n+m}$, $k_{A}=k_{n}$ and $k_{B}=k_{n+m}-k_{n}$ for the gas of Theorem~\ref{thm:FD-urn}. The quantum mutual information $I_{\mathrm{q}}(A:B):=S(\rho_{A})+S(\rho_{B})-S(\rho_{AB})$ of $\rho_{AB}=\rho_{n+m;x,y}$ satisfies
\begin{align}
I(\xi^{A};\xi^{B})&=I(k_{A};k_{B})=S[k_{A}]+S[k_{B}]-S[k_{A},k_{B}],\label{eq:Icl}\\
I_{\mathrm{q}}(A:B)&=S[k_{A}]+S[k_{B}]-S[k_{A}+k_{B}],\label{eq:Iq}\\
I_{\mathrm{q}}(A:B)-I(\xi^{A};\xi^{B})&=S[k_{A}\,|\,k_{A}+k_{B}]=\sum_{k=0}^{n+m}\pi_{n+m;x,y}(k)\;\mathcal{E}_{n,m}(k)>0 .\label{eq:excess}
\end{align}
\end{theorem}
{\it Proof.}
Given $(k_{A},k_{B})$, the configurations $\xi^{A}$ and $\xi^{B}$ are independent, with laws $\fq^{\mathrm{inv}(e)}/\qbins{n}{k_{A}}$ and $\fq^{\mathrm{inv}(e')}/\qbins{m}{k_{B}}$, by \eqref{eq:FD-config} and \eqref{eq:inv-concat}. The first depends only on $k_{A}$ and the second only on $k_{B}$, so
\begin{align*}
S[\xi^{A},\xi^{B}]&=S[k_{A},k_{B}]+S[\xi^{A}|k_{A}]+S[\xi^{B}|k_{B}],\\
I(\xi^{A};\xi^{B})&=S[\xi^{A}]+S[\xi^{B}]-S[\xi^{A},\xi^{B}]\\
&=S[k_{A}]+S[\xi^{A}|k_{A}]+S[k_{B}]+S[\xi^{B}|k_{B}]-S[k_{A},k_{B}]-S[\xi^{A}|k_{A}]-S[\xi^{B}|k_{B}]\\
&=S[k_{A}]+S[k_{B}]-S[k_{A},k_{B}] .
\end{align*}
For the quantum state, $S(\rho_{A})=S[k_{A}]$ and $S(\rho_{AB})=S[k_{A}+k_{B}]$ by \eqref{eq:coh1} and \eqref{eq:consistent}. Decomposition \eqref{eq:schmidt} gives, on tracing over the first $n$ spins,
\begin{align*}
\rho_{B}&=\sum_{k}\pi_{n+m;x,y}(k)\sum_{j}\mathfrak{h}_{n,m;k}(j)\,\DS{m}{k-j}\DB{m}{k-j}=\sum_{r=0}^{m}\PP(k_{B}=r)\,\DS{m}{r}\DB{m}{r},
\end{align*}
whence $S(\rho_{B})=S[k_{B}]$ and \eqref{eq:Iq}. The difference is $S[k_{A},k_{B}]-S[k_{A}+k_{B}]=S[k_{A}|k_{A}+k_{B}]$, and \eqref{eq:EE1} expresses it through the entanglement entropies, strictly positive for $1\leq k\leq n+m-1$. \hfill\(\Box\)

The state $\rho_{n+m;x,y}$ is separable, and yet it contains more mutual information than the measurement of all its spins reveals. The excess is exactly the mean entanglement entropy of the Dicke states that compose it. Two decompositions of the same state thus face each other: into product states, at given fugacity and phase, and into entangled states, at given particle number.

The Fermi gas admits two hidden variables: the index $L$, which carries the fugacity $\zeta$ of the Fermi-Dirac representation, and the index $J$, which carries the fugacity $w$ of the representation by dependent trials. The information on $J$ is evaluated in \cite{PA}; here is that on $L$.

\begin{theorem}[Accessible information on the fugacity]\label{thm:accessible}
Suppose $\Hphi$, $x,y>0$ and $n\in\mathbb{N}$, and let $\xi$, $L$, $\zeta=\fq^{x+y+L}$ be those of Theorem~\ref{thm:FD-urn}. Then
\begin{align}
I(L;\xi)&=I(L;k_{n})=S[k_{n}]-\EE\big[S[b^{(2)}_{n,\zeta}]\big]\nn\\
&=S[\xi]-\sum_{i=0}^{n-1}\EE\Big[h\Big(\frac{\zeta\,\phi_{2}^{i}}{\phi_{1}^{i}+\zeta\,\phi_{2}^{i}}\Big)\Big],\label{eq:acc1}\\
I(L;\xi)&<S(\rho_{n;x,y})=S[k_{n}],\label{eq:acc2}\\
S(\rho_{n;x,y})-I(L;\xi)&=\EE\big[S[b^{(2)}_{n,\zeta}]\big],\nn\\
S[b^{(2)}_{n,\zeta}]&=\sum_{i=0}^{n-1}h\big(\varrho(x+y+L+i)\big)-\sum_{k=0}^{n}b^{(2)}_{n,\zeta}(k)\Big(\log\qbin{n}{k}+\beta\delta\,\iota_{n,k}\Big).\label{eq:acc3}
\end{align}
\end{theorem}
{\it Proof.}
Given $k_{n}$, the configuration $\xi$ does not depend on $\zeta$ \cite{PA}, whence the first equality. Given $L$, $k_{n}$ has law $b^{(2)}_{n,\zeta}$, and
\begin{align*}
I(L;k_{n})&=S[k_{n}]-S[k_{n}|L]=S[k_{n}]-\EE\big[S[b^{(2)}_{n,\zeta}]\big],\\
I(L;\xi)&=S[\xi]-S[\xi|L]=S[\xi]-\sum_{i=0}^{n-1}\EE\big[h(\rho_{i}(\zeta))\big],
\end{align*}
the levels being independent given $L$, with occupations $\rho_{i}(\zeta)=\zeta\fq^{i}/(1+\zeta\fq^{i})=\varrho(x+y+L+i)$. The entropy $S[b^{(2)}_{n,\zeta}]$ is strictly positive, whence \eqref{eq:acc2}. At fixed $\zeta$, the chain rule $\sum_{i}h(\rho_{i})=S[b^{(2)}_{n,\zeta}]+\sum_{k}b^{(2)}_{n,\zeta}(k)\,S[\xi|N=k]$ and \eqref{eq:cent-F} give \eqref{eq:acc3}. \hfill\(\Box\)

The quantity $S(\rho_{n;x,y})$ is the entropy of the mixture of the pure states $\ket{z}_{n}$, where $z=\sqrt{\zeta}\,e^{\mathrm{i}\theta}$ encodes the fugacity and a phase. The measurement of the $\sz_{i}$ ignores the phase, and \eqref{eq:acc3} evaluates what is thereby lost: it is the fluctuation of the number of particles at fixed fugacity.

\subsection{Entropies of the density operator and of the reproducing kernel}\label{subsec:ent-kernel}

We compute the entropies of $\rho_{n;x,y}$ from its density function, and then the entropy of its Husimi function, called the Wehrl entropy \cite{Wehrl1979}. The deformed beta laws of the second kind appear there by themselves. Let $\omega_{n}(l)$ be the masses \eqref{eq:def-omega} and, for $Q$ nonnegative on $\mathbb{C}$,
\begin{align}
\SW[Q]&:=-\int Q(z)\,\log Q(z)\,d\omega_{n}(z),\qquad \SW(\rho):=\SW[\QQ_{\rho}] .\label{eq:def-wehrl}
\end{align}

\begin{theorem}[Entropies through the density function and the kernel]\label{thm:ent-dens}
Suppose $\Hphi$, $n\in\mathbb{N}$, $x,y>0$, $a>0$, $r\in\mathbb{N}$, $r\geq2$, and put $\mathcal{T}_{a}:=\int\rho_{n;x,y}^{\,a}(z,z)\,d\omega_{n}(z)$. Then
\begin{align}
\mathcal{T}_{a}&=\sum_{k=0}^{n}\bigg(\phi_{1}^{(n-k)(x+y)+k}\,\phi_{2}^{k(x+y)}\,\ww_{n,k}^{2}\,\frac{\BB(x+k,y+n-k)}{\BB(x,y)}\bigg)^{a},\nn\\
\lim_{a\to0^{+}}\mathcal{T}_{a}&=\int\KK_{n}(z,z)\,d\omega_{n}(z)=n+1,\label{eq:ed1}\\
S(\rho_{n;x,y})&=-\frac{d}{da}\mathcal{T}_{a}\Big|_{a=1},\qquad \SR(\rho_{n;x,y})=-\partial_{\mathcal{R}(p,q),a}\,\mathcal{T}_{a}\Big|_{a=1}=\frac{\mathcal{T}_{\phi_{2}}-\mathcal{T}_{\phi_{1}}}{\phi_{1}-\phi_{2}},\label{eq:ed2}\\
S(\rho_{n;x,y})&=\log\BB(x,y)-\sum_{k=0}^{n}\pi_{n;x,y}(k)\,\log\Big(\phi_{1}^{(n-k)(x+y)+k}\,\phi_{2}^{k(x+y)}\,\ww_{n,k}^{2}\,\BB(x+k,y+n-k)\Big),\label{eq:ed3}\\
S(\rho_{n;x,y})&\geq-\log\iint|\rho_{n;x,y}(z',z)|^{2}\,d\omega_{n}(z')\,d\omega_{n}(z),\qquad S(\rho_{n;x,y})\leq\log(n+1),\label{eq:ed4}\\
\log\rho_{n;x,y}&=\sum_{k=0}^{n}\log\pi_{n;x,y}(k)\;\DS{n}{k}\DB{n}{k},\qquad
S(\rho_{n;x,y})=-\int\bra{z}\,\rho_{n;x,y}\log\rho_{n;x,y}\,\ket{z}\,d\omega_{n}(z).\label{eq:ed5}
\end{align}
\end{theorem}
{\it Proof.}
By \eqref{eq:sr3} and \eqref{eq:dp1}, $\mathcal{T}_{a}=\mathrm{Tr}\,\rho_{n;x,y}^{a}=\sum_{k}\pi_{n;x,y}(k)^{a}$, and the value of $\pi_{n;x,y}(k)$ is that in the proof of Theorem~\ref{thm:diag-rep}. The limit $a\to0^{+}$ is \eqref{eq:kr1}, with $\KK_{n}(z,z)=1$ and \eqref{eq:om2}. Differentiating,
\begin{align*}
-\frac{d}{da}\mathcal{T}_{a}\Big|_{a=1}&=-\sum_{k=0}^{n}\pi_{n;x,y}(k)\,\log\pi_{n;x,y}(k)=S(\rho_{n;x,y}),\\
-\partial_{\mathcal{R}(p,q),a}\,\mathcal{T}_{a}\Big|_{a=1}&=-\frac{\mathcal{T}_{\phi_{1}}-\mathcal{T}_{\phi_{2}}}{\phi_{1}-\phi_{2}}=\SR(\rho_{n;x,y}),
\end{align*}
which is \eqref{eq:ed2}. The logarithm of the general term gives \eqref{eq:ed3}, where $\log\BB(x,y)$ comes out of the sum. Jensen's inequality for the logarithm gives $\sum_{k}\pi(k)\log\pi(k)\leq\log\sum_{k}\pi(k)^{2}$, and \eqref{eq:sr3} writes the purity as a double integral; the upper bound is that of the entropy of a law on $n+1$ points. Finally \eqref{eq:ed5} is \eqref{eq:sr3} for $A=-\rho_{n;x,y}\log\rho_{n;x,y}$. \hfill\(\Box\)

The von Neumann entropy and the $\mathcal{R}(p,q)-$deformed entropy are therefore the ordinary derivative and the deformed derivative of one and the same function, the trace of the powers of the density function. The reproducing kernel is its limiting value at exponent zero. We turn to the Husimi function.

\begin{theorem}[Husimi laws are deformed beta laws]\label{thm:husimi}
Suppose $\Hphi$, $n\in\mathbb{N}$, $0\leq k\leq n$, $x,y>0$, $l\in\mathbb{Z}$ and $|z|^{2}=\fq^{1+l}$. Then
\begin{align}
\QQ_{\DS{n}{k}\DB{n}{k}}(z)\;\omega_{n}(l)&=\PP\big(L_{1+k,1+n-k}=l\big),\qquad
\QQ_{\rho_{n;x,y}}(z)\;\omega_{n}(l)=\sum_{k=0}^{n}\pi_{n;x,y}(k)\,\PP\big(L_{1+k,1+n-k}=l\big),\label{eq:hu1}\\
\QQ_{\rho_{n;x,y}}(z)&=\frac{1}{(1\oplus|z|^{2})^{n}_{\mathcal{R}(p,q)}}\sum_{k=0}^{n}\phi_{1}^{(n-k)(x+y)+k}\,\phi_{2}^{k(x+y)}\,\ww_{n,k}^{4}\,\frac{\BB(x+k,y+n-k)}{\BB(x,y)}\,|z|^{2k},\label{eq:hu2}\\
\QQ_{\rho_{n;1,1}}(z)&=\frac{\phi_{1}^{n}}{\pn{n+1}}\,\prod_{i=0}^{n-1}\frac{\phi_{1}^{i}+\fq\,\phi_{2}^{i}|z|^{2}}{\phi_{1}^{i}+\phi_{2}^{i}|z|^{2}}=\frac{1}{\pn{n+1}}\,\frac{\phi_{1}^{n}+\phi_{2}^{n}|z|^{2}}{1+|z|^{2}},\label{eq:hu3}\\
\EE\big[\log|z|^{2}\big]&=-\beta\delta\,\big(1+\EE[L_{1+k,1+n-k}]\big)\qquad\text{under}\ \QQ_{\DS{n}{k}\DB{n}{k}}\,d\omega_{n},\label{eq:hu4}
\end{align}
and the Husimi law of $\rho_{n;1,1}$ is that of $L_{1,1}$.
\end{theorem}
{\it Proof.}
One has $\QQ_{\DS{n}{k}\DB{n}{k}}(z)=|\braket{D_{n,k}}{z}|^{2}=b^{(2)}_{n,|z|^{2}}(k)$, and \eqref{eq:om1} gives the first relation of \eqref{eq:hu1}; the second is its mixture by \eqref{eq:rho}. Relation \eqref{eq:hu2} is \eqref{eq:kr4} for $z'=z$, and \eqref{eq:kr5} gives the first form of \eqref{eq:hu3}. The product telescopes:
\begin{align*}
\prod_{i=0}^{n-1}\frac{1+\fq^{i+1}|z|^{2}}{1+\fq^{i}|z|^{2}}&=\frac{1+\fq^{n}|z|^{2}}{1+|z|^{2}}=\phi_{1}^{-n}\,\frac{\phi_{1}^{n}+\phi_{2}^{n}|z|^{2}}{1+|z|^{2}} .
\end{align*}
Multiplying by $\omega_{n}(l)$, \eqref{eq:def-omega} gives $\QQ_{\rho_{n;1,1}}(z)\,\omega_{n}(l)=\PP(L_{1,1}=l)$. Finally $\log|z|^{2}=(1+l)\log\fq$. \hfill\(\Box\)

\begin{theorem}[Wehrl entropy and coherent information]\label{thm:wehrl}
Suppose $\Hphi$, $n\in\mathbb{N}$, $0\leq k\leq n$, $x,y>0$, and let $\Lambda$ be a variable such that $\Lambda$ given $k_{n}=k$ has the law of $L_{1+k,1+n-k}$, with $k_{n}$ of law $\pi_{n;x,y}$. Then
\begin{align}
\SW\big(\DS{n}{k}\DB{n}{k}\big)&=\EE\bigg[\sum_{i=0}^{n-1}\log\big(1+\fq^{1+i+L_{1+k,1+n-k}}\big)\bigg]+\beta\delta\,k\,\big(1+\EE[L_{1+k,1+n-k}]\big)-\log\bigg(\fq^{\binom k2}\qbin{n}{k}\bigg),\label{eq:we1}\\
\SW(\rho_{n;x,y})&=I(k_{n};\Lambda)+\sum_{k=0}^{n}\pi_{n;x,y}(k)\,\SW\big(\DS{n}{k}\DB{n}{k}\big),\label{eq:we2}\\
I(k_{n};\Lambda)&=S[k_{n}]-S[k_{n}|\Lambda]<S(\rho_{n;x,y})\leq\SW(\rho_{n;x,y}),\label{eq:we3}\\
\SW(\rho_{n;1,1})&=\log\pn{n+1}-\EE\bigg[\log\frac{\phi_{1}^{n}+\phi_{2}^{n}\fq^{1+L_{1,1}}}{1+\fq^{1+L_{1,1}}}\bigg],\label{eq:we4}\\
\SW\big(\ket{z_{0}}\bra{z_{0}}\big)&=-\int|\KK_{n}(z_{0},z)|^{2}\,\log|\KK_{n}(z_{0},z)|^{2}\,d\omega_{n}(z)>0,\qquad z_{0}\in\mathbb{C}.\label{eq:we5}
\end{align}
\end{theorem}
{\it Proof.}
By \eqref{eq:hu1}, the integral of $\QQ_{\DS{n}{k}\DB{n}{k}}$ against $\omega_{n}$ is an expectation under the law of $L_{1+k,1+n-k}$:
\begin{align*}
\SW\big(\DS{n}{k}\DB{n}{k}\big)&=-\EE\Big[\log b^{(2)}_{n,\fq^{1+l}}(k)\big|_{l=L_{1+k,1+n-k}}\Big],\qquad
b^{(2)}_{n,\fq^{1+l}}(k)=\qbin{n}{k}\,\fq^{\binom k2}\,\frac{\fq^{k(1+l)}}{\prod_{i=0}^{n-1}(1+\fq^{1+l+i})},
\end{align*}
whence \eqref{eq:we1}. For \eqref{eq:we2}, write $Q_{k}=\QQ_{\DS{n}{k}\DB{n}{k}}$, $Q=\sum_{k}\pi(k)Q_{k}$ with $\pi=\pi_{n;x,y}$. The joint law of $(k_{n},\Lambda)$ is $\pi(k)Q_{k}\omega_{n}(l)$ and that of $\Lambda$ is $Q\,\omega_{n}(l)$, so
\begin{align*}
I(k_{n};\Lambda)&=\sum_{k=0}^{n}\sum_{l\in\mathbb{Z}}\pi(k)\,Q_{k}\,\omega_{n}(l)\,\log\frac{\pi(k)\,Q_{k}\,\omega_{n}(l)}{\pi(k)\,Q\,\omega_{n}(l)}\\
&=\sum_{k=0}^{n}\pi(k)\int Q_{k}\log Q_{k}\,d\omega_{n}-\int Q\log Q\,d\omega_{n}\\
&=-\sum_{k=0}^{n}\pi(k)\,\SW\big(\DS{n}{k}\DB{n}{k}\big)+\SW(\rho_{n;x,y}).
\end{align*}
In \eqref{eq:we3}, $S[k_{n}|\Lambda]>0$ because all the values of $k$ have strictly positive probability given $\Lambda$, and $S[k_{n}]=S(\rho_{n;x,y})$. For the last inequality, which is that of Berezin and Lieb \cite{Lieb1973} in this setting, let $\varphi(t)=-t\log t$, strictly concave. Jensen's inequality for the spectral measure $|\braket{D_{n,k}}{z}|^{2}$ gives
\begin{align*}
\bra{z}\varphi(\rho_{n;x,y})\ket{z}&=\sum_{k=0}^{n}|\braket{D_{n,k}}{z}|^{2}\,\varphi(\pi(k))\leq\varphi\Big(\sum_{k=0}^{n}|\braket{D_{n,k}}{z}|^{2}\,\pi(k)\Big)=\varphi\big(\QQ_{\rho_{n;x,y}}(z)\big),\\
S(\rho_{n;x,y})&=\int\bra{z}\varphi(\rho_{n;x,y})\ket{z}\,d\omega_{n}(z)\leq\int\varphi\big(\QQ_{\rho_{n;x,y}}(z)\big)\,d\omega_{n}(z)=\SW(\rho_{n;x,y}),
\end{align*}
with equality if and only if $\pi$ is constant, since all the masses $|\braket{D_{n,k}}{z}|^{2}$ are strictly positive. Relation \eqref{eq:we4} comes from \eqref{eq:hu3}, whose Husimi function has the law of $L_{1,1}$, and \eqref{eq:we5} from $\QQ_{\ket{z_{0}}\bra{z_{0}}}(z)=|\KK_{n}(z_{0},z)|^{2}\in[0,1]$, which is not almost everywhere equal to $0$ or $1$. \hfill\(\Box\)

The inequality $S(\rho_{n;x,y})\leq\SW(\rho_{n;x,y})$ is an equality if and only if $\pi_{n;x,y}$ is the uniform law. The deformed beta law enters twice here: with parameters $(x,y)$, it prepares the state; with parameters $(1+k,1+n-k)$, it describes the coherent measurement of the multiplet. The information $I(k_{n};\Lambda)$ that this measurement delivers on the number of fermions is the difference between the Wehrl entropy of the state and the mean of those of the Dicke states.

For two blocks, equip $\mathfrak{D}_{n}\otimes\mathfrak{D}_{m}$ with the states $\ket{z}_{n}\otimes\ket{v}_{m}$, with independent parameters $z$ and $v$, and with the measure $\omega_{n}\otimes\omega_{m}$. By \eqref{eq:schmidt}, $\mathfrak{D}_{n+m}\subset\mathfrak{D}_{n}\otimes\mathfrak{D}_{m}$.

\begin{theorem}[Conditional entropies through the kernel]\label{thm:cond-kernel}
Suppose $\Hphi$, $n,m\in\mathbb{N}$, and let $\rho_{AB}$ be a density operator carried by $\mathfrak{D}_{n}\otimes\mathfrak{D}_{m}$, with reductions $\rho_{A}$, $\rho_{B}$. Put $\QQ_{AB}(z,v)=\bra{z,v}\rho_{AB}\ket{z,v}$, and, if $\QQ_{\rho_{B}}(v)>0$, $\rho_{A|v}:=\QQ_{\rho_{B}}(v)^{-1}(1\otimes\bra{v})\rho_{AB}(1\otimes\ket{v})$. Then
\begin{align}
\rho_{A}(z',z)&=\int\bra{z',v}\,\rho_{AB}\,\ket{z,v}\,d\omega_{m}(v),\qquad
\QQ_{\rho_{A}}(z)=\int\QQ_{AB}(z,v)\,d\omega_{m}(v),\label{eq:ck1}\\
\SW(A|B)&:=\SW[\QQ_{AB}]-\SW(\rho_{B})=\int\QQ_{\rho_{B}}(v)\,\SW(\rho_{A|v})\,d\omega_{m}(v)\nn\\
&\geq\int\QQ_{\rho_{B}}(v)\,S(\rho_{A|v})\,d\omega_{m}(v)\geq0,\label{eq:ck2}\\
S(\rho_{AB})-S(\rho_{B})&=-\,\mathcal{E}_{n,m}(k)<0\qquad\text{if}\ \rho_{AB}=\DS{n+m}{k}\DB{n+m}{k},\ 1\leq k\leq n+m-1,\label{eq:ck3}\\
S(\rho_{AB})-S(\rho_{B})&=S[k_{n+m}]-S[k_{n+m}-k_{n}]\geq0\qquad\text{if}\ \rho_{AB}=\rho_{n+m;x,y},\ x,y>0 .\label{eq:ck4}
\end{align}
\end{theorem}
{\it Proof.}
Relation \eqref{eq:ck1} is the partial trace $\mathrm{Tr}_{B}X=\int(1\otimes\bra{v})X(1\otimes\ket{v})\,d\omega_{m}(v)$, a consequence of \eqref{eq:om2} for the block $B$. For \eqref{eq:ck2}, $\QQ_{AB}(z,v)=\QQ_{\rho_{B}}(v)\,\QQ_{\rho_{A|v}}(z)$, and $\int\QQ_{\rho_{A|v}}\,d\omega_{n}=1$, so
\begin{align*}
\SW[\QQ_{AB}]&=-\iint\QQ_{\rho_{B}}(v)\,\QQ_{\rho_{A|v}}(z)\,\big(\log\QQ_{\rho_{B}}(v)+\log\QQ_{\rho_{A|v}}(z)\big)\,d\omega_{n}(z)\,d\omega_{m}(v)\\
&=\SW(\rho_{B})+\int\QQ_{\rho_{B}}(v)\,\SW(\rho_{A|v})\,d\omega_{m}(v),
\end{align*}
and the inequality $\SW\geq S$ in the proof of Theorem~\ref{thm:wehrl}, valid for every density operator on $\mathfrak{D}_{n}$ with its own eigenbasis, applies to $\rho_{A|v}$. For the pure state $\DS{n+m}{k}$, $S(\rho_{AB})=0$ and $S(\rho_{B})=S(\rho_{A})=\mathcal{E}_{n,m}(k)>0$ by \eqref{eq:EE4}. For $\rho_{n+m;x,y}$, $S(\rho_{B})=S[k_{n+m}-k_{n}]$ (proof of Theorem~\ref{thm:excess}), and positivity is obtained like that of \eqref{eq:qcond}, exchanging the blocks. \hfill\(\Box\)

The quantum conditional entropy is negative on the Dicke states and nonnegative on the gases with random fugacity: its sign follows that of the covariance in Theorem~\ref{thm:entangle}. The conditional Wehrl entropy, on the other hand, stays nonnegative in all cases, because the local coherent measurement destroys entanglement. Let us finally compare two density operators.

\begin{theorem}[Relative entropy of two density operators]\label{thm:rel-dens}
Suppose $\Hphi$, $n\in\mathbb{N}$, $x,y,x',y'>0$ and $x+y=x'+y'$, and write $S(\rho\|\rho')=\mathrm{Tr}\,\rho(\log\rho-\log\rho')$. Then
\begin{align}
S(\rho_{n;x,y}\|\rho_{n;x',y'})&=\log\frac{\BB(x',y')}{\BB(x,y)}+\sum_{k=0}^{n}\pi_{n;x,y}(k)\,\log\frac{\BB(x+k,y+n-k)}{\BB(x'+k,y'+n-k)}\label{eq:rd1}\\
&=D\big(\mu^{(2)}_{x,y}\,\big\|\,\mu^{(2)}_{x',y'}\big)-\sum_{k=0}^{n}\pi_{n;x,y}(k)\,D\big(\mu^{(2)}_{x+k,y+n-k}\,\big\|\,\mu^{(2)}_{x'+k,y'+n-k}\big),\label{eq:rd2}\\
S(\rho_{n;x,y}\|\rho_{n;x',y'})&\leq S(\rho_{n+1;x,y}\|\rho_{n+1;x',y'})\leq D\big(\mu^{(2)}_{x,y}\,\big\|\,\mu^{(2)}_{x',y'}\big).\label{eq:rd3}
\end{align}
\end{theorem}
{\it Proof.}
Both operators are diagonal in the same basis, so $S(\rho_{n;x,y}\|\rho_{n;x',y'})=\sum_{k}\pi_{n;x,y}(k)\log\frac{\pi_{n;x,y}(k)}{\pi_{n;x',y'}(k)}$. Since $x+y=x'+y'$, the powers of $\phi_{1}$, $\phi_{2}$ and the binomial coefficient of \eqref{eq:bayes2} cancel in the quotient, whence \eqref{eq:rd1}. For \eqref{eq:rd2}, the fugacity is $\zeta=\fq^{x+y+L}$ in both cases, so the law of $k_{n}$ given $L=l$ is the same for the two pairs of parameters. The chain rule for the relative entropy of the joint laws of $(L,k_{n})$ gives, in both orders,
\begin{align*}
D\big(\PP_{(L,k_{n})}\big\|\PP'_{(L,k_{n})}\big)&=D\big(\mu^{(2)}_{x,y}\big\|\mu^{(2)}_{x',y'}\big)+0\\
&=D\big(\pi_{n;x,y}\big\|\pi_{n;x',y'}\big)+\sum_{k=0}^{n}\pi_{n;x,y}(k)\,D\big(\mu^{(2)}_{x+k,y+n-k}\big\|\mu^{(2)}_{x'+k,y'+n-k}\big),
\end{align*}
the laws of $L$ given $k_{n}=k$ being given by Theorem~\ref{thm:FD-bayes}. The second inequality of \eqref{eq:rd3} follows, and the first is the monotonicity of relative entropy under the partial trace \eqref{eq:consistent}; here it is elementary, since $\pi_{n;x,y}$ is the image of $\pi_{n+1;x,y}$ under the retrodiction \eqref{eq:retro}, which does not depend on the parameters. \hfill\(\Box\)

Two density operators are thus the better distinguished the longer the chain, without ever exceeding the divergence \eqref{eq:breg2} of the two deformed beta laws that prepare them. The beta function of the second kind suffices to compute this limit.

We end with the small chains, where all the entropies are written with deformed numbers.

\begin{theorem}[One spin, two spins]\label{thm:small}
Suppose $\Hphi$ and $x,y>0$, and put $s=x+y$. Then, $A$ and $B$ denoting the first and the second spin,
\begin{align}
S(\rho_{1;x,y})&=h\bigg(\frac{\phi_{2}^{y}\,\pn{x}}{\pn{s}}\bigg),\qquad
\QQ_{\rho_{1;x,y}}(z)=\frac{\phi_{1}^{x}\,\pn{y}+\phi_{2}^{y}\,\pn{x}\,|z|^{2}}{\pn{s}\,(1+|z|^{2})},\label{eq:sm1}\\
S(\rho_{2;x,y})&=\log\big(\pn{s}\pn{s+1}\big)-\pi_{2;x,y}(0)\,\log\big(\phi_{1}^{2x}\pn{y}\pn{y+1}\big)\nn\\
&\quad-\pi_{2;x,y}(1)\,\log\big(\pn{2}\,\phi_{1}^{x}\phi_{2}^{y}\pn{x}\pn{y}\big)-\pi_{2;x,y}(2)\,\log\big(\phi_{2}^{2y}\pn{x}\pn{x+1}\big),\label{eq:sm2}\\
S(B|A)&=S(\rho_{2;x,y})-S(\rho_{1;x,y})\nn\\
&=\sum_{e\in\{0,1\}}\PP(\xi_{0}=e)\,h\bigg(\frac{\phi_{2}^{\,y+1-e}\,\pn{x+e}}{\pn{s+1}}\bigg)-\pi_{2;x,y}(1)\,h\Big(\frac{\phi_{1}}{\phi_{1}+\phi_{2}}\Big)\geq0,\label{eq:sm3}\\
S(B|A)&=-h\Big(\frac{\phi_{1}}{\phi_{1}+\phi_{2}}\Big)\qquad\text{in the state}\ \DS{2}{1}.\label{eq:sm4}
\end{align}
\end{theorem}
{\it Proof.}
The eigenvalues of $\rho_{1;x,y}$ and $\rho_{2;x,y}$ were given in the proof of Theorem~\ref{thm:matrix}, whence \eqref{eq:sm1} and \eqref{eq:sm2}, separating the common denominator. For \eqref{eq:sm3}, the classical entropy $S[\xi_{0},\xi_{1}]$ is computed in two ways. Conditioning on $\xi_{0}$, with the law of $\xi_{1}$ in \eqref{eq:chain-level},
\begin{align*}
S[\xi_{0},\xi_{1}]&=S(\rho_{1;x,y})+\sum_{e\in\{0,1\}}\PP(\xi_{0}=e)\,h\bigg(\frac{\phi_{2}^{\,y+1-e}\,\pn{x+e}}{\pn{s+1}}\bigg),
\end{align*}
and conditioning on $k_{2}=\xi_{0}+\xi_{1}$, which leaves uncertainty only if $k_{2}=1$,
\begin{align*}
S[\xi_{0},\xi_{1}]&=S[k_{2}]+\pi_{2;x,y}(1)\,h\Big(\frac{\phi_{1}}{\phi_{1}+\phi_{2}}\Big)=S(\rho_{2;x,y})+\pi_{2;x,y}(1)\,h\Big(\frac{\phi_{1}}{\phi_{1}+\phi_{2}}\Big).
\end{align*}
The difference gives \eqref{eq:sm3}, nonnegative by \eqref{eq:qcond}. In the pure state $\DS{2}{1}$, $S(\rho_{AB})=0$ and $S(\rho_{A})=h(\phi_{1}/(\phi_{1}+\phi_{2}))$ by \eqref{eq:EE5}. \hfill\(\Box\)

Relation \eqref{eq:sm3} reads as follows: the quantum conditional entropy is the classical conditional entropy of the occupations, minus the mean entanglement carried by the sector with one up spin. When this sector alone is present, only the negative term \eqref{eq:sm4} remains.

\begin{corollary}[Deformed entropy of the density operators]\label{cor:SR-rho}
Suppose $\Hphi$, $x,y>0$, $n,m\in\mathbb{N}$ and $0\leq k\leq n+m$, and set $\sigma_{\mathcal{R}(p,q)}(u):=(u^{\phi_{2}}-u^{\phi_{1}})/(\phi_{1}-\phi_{2})$ for $0\leq u\leq1$. Then, $\SR[k_{n}]$ being the deformed entropy of the law $\pi_{n;x,y}$ \cite{PA},
\begin{align}
\SR(\rho_{n;x,y})&:=\frac{\mathrm{Tr}\,\rho_{n;x,y}^{\,\phi_{2}}-\mathrm{Tr}\,\rho_{n;x,y}^{\,\phi_{1}}}{\phi_{1}-\phi_{2}}=\SR[k_{n}]\leq\frac{(n+1)^{1-\phi_{2}}-(n+1)^{1-\phi_{1}}}{\phi_{1}-\phi_{2}},\label{eq:SRs4}\\
\SR\big(\mathrm{Tr}_{m}\DS{n+m}{k}\DB{n+m}{k}\big)&=\sum_{j}\sigma_{\mathcal{R}(p,q)}\big(\mathfrak{h}_{n,m;k}(j)\big),\label{eq:SRs5}
\end{align}
the bound \eqref{eq:SRs4} assuming $\phi_{2}\leq1\leq\phi_{1}$.
\end{corollary}
{\it Proof.}
The eigenvalues of $\rho_{n;x,y}$ are the $\pi_{n;x,y}(k)$ and those of \eqref{eq:reduced} the $\mathfrak{h}_{n,m;k}(j)$, whence
\begin{align*}
\frac{\mathrm{Tr}\,\rho_{n;x,y}^{\,\phi_{2}}-\mathrm{Tr}\,\rho_{n;x,y}^{\,\phi_{1}}}{\phi_{1}-\phi_{2}}&=\sum_{k=0}^{n}\frac{\pi_{n;x,y}(k)^{\phi_{2}}-\pi_{n;x,y}(k)^{\phi_{1}}}{\phi_{1}-\phi_{2}}=\sum_{k=0}^{n}\sigma_{\mathcal{R}(p,q)}\big(\pi_{n;x,y}(k)\big),
\end{align*}
and similarly for \eqref{eq:SRs5}. If $\phi_{2}\leq1\leq\phi_{1}$, $u\mapsto u^{\phi_{2}}$ is concave and $u\mapsto u^{\phi_{1}}$ convex, so that $\sigma_{\mathcal{R}(p,q)}$ is concave, and Jensen's inequality on $n+1$ values with sum $1$ gives
\begin{align*}
\sum_{k=0}^{n}\sigma_{\mathcal{R}(p,q)}\big(\pi_{n;x,y}(k)\big)&\leq(n+1)\,\sigma_{\mathcal{R}(p,q)}\Big(\frac{1}{n+1}\Big)=\frac{(n+1)^{1-\phi_{2}}-(n+1)^{1-\phi_{1}}}{\phi_{1}-\phi_{2}} .
\end{align*}
\hfill\(\Box\)

\section{Gauged hypothesis and particular cases}\label{sec:II-gauge}

\emph{We check that the states, the kernel and the entanglement see only the ratio $\fq$, and then write the main formulas for the usual deformations, in the same order as \cite{PA}, where the parameters of the two gases are given.}

Let $c=c(p,q)>0$, meromorphic in $(p,q)$ like $\mathcal{R}(p,q)$, $\phi_{1}$ and $\phi_{2}$. Suppose
\begin{align}
\Hgauge\qquad \mathcal{R}(p^{n},q^{n})&=c\,[n]_{\phi},\qquad [a]_{\phi}:=\frac{\phi_{1}^{a}-\phi_{2}^{a}}{\phi_{1}-\phi_{2}},\qquad \pn{a}:=c\,[a]_{\phi},\qquad \pn{1}=c,\label{eq:II-Hc}
\end{align}
so that $\partial_{\mathcal{R}(p,q)}=c\,\partial_{\phi}$, $\BR=c^{-1}\mathfrak{B}_{\phi}$ and $\BB=c^{-1}\mathcal{B}_{\phi}$ \cite{PI}, the index $\phi$ denoting the objects built on $[a]_{\phi}$. The operators $\SPM$ remain defined by \eqref{eq:def-S}.

\begin{proposition}[Gauged spin operators and Dicke states]\label{prop:spin-gauge}
Suppose $\Hgauge$, $n\in\mathbb{N}$ and $0\leq k\leq n$. Then
\begin{align}
[\SP,\SM]&=\frac{(\phi_{1}\phi_{2})^{n-\SN}\,\pn{2\SN-n}}{\pn{1}},\nn\\
\SP\,\DS{n}{k}&=\frac{\sqrt{\pn{k+1}\,\pn{n-k}}}{\pn{1}}\;\DS{n}{k+1},\label{eq:gc4}\\
\Delta&=\frac{\pn{2}}{2\,\pn{1}\sqrt{\phi_{1}\phi_{2}}}=\frac{\fq^{\frac12}+\fq^{-\frac12}}{2} .\nn
\end{align}
The states $\DS{n}{k}$ depend only on $\fq$, $n$ and $k$.
\end{proposition}
{\it Proof.}
The operator $\SP$ contains only $\phi_{1}$ and $\phi_{2}$, and \eqref{eq:su2}, \eqref{eq:Splus} are both of degree $1$ in the deformed numbers, with $[a]_{\phi}=c^{-1}\pn{a}$, whence \eqref{eq:gc4}. One has $\phi_{1}+\phi_{2}=[2]_{\phi}=\pn{2}/c$. The form in $\fq$ of Definition~\ref{def:dicke} contains neither $c$ nor $\phi_{1}$. \hfill\(\Box\)

\begin{proposition}[Gauged kernel, density operator and entanglement]\label{prop:kernel-gauge}
Suppose $\Hgauge$, $n\in\mathbb{N}$, $0\leq k\leq n$, $x,y>0$ and $u,u'\in\mathbb{C}$. Relations \eqref{eq:dr1}--\eqref{eq:dr4}, \eqref{eq:kd1}--\eqref{eq:kd3}, \eqref{eq:kr2}--\eqref{eq:kr4}, \eqref{eq:sy1}--\eqref{eq:sy3} and \eqref{eq:wit1}--\eqref{eq:wit2} are unchanged. Moreover,
\begin{align}
\mathrm{Tr}\big(\rho_{n;x,y}\,\SP\SM\big)&=\frac{1}{\pn{1}^{2}}\sum_{k=0}^{n}\pi_{n;x,y}(k)\,\pn{k}\,\pn{n-k+1},\label{eq:gk1}\\
\KK_{n}(z',z)&=\frac{\pn{n+1}}{\pn{1}\,\phi_{1}^{n}}\,\bra{z'}\,\fq^{-\SN}\rho_{n;1,1}\,\ket{z},\qquad z,z'\in\mathbb{C},\label{eq:gk4}\\
\lim_{n\to\infty}\KK_{n}\bigg(\sqrt{\tfrac{1-\fq}{\pn{1}}}\,u',\sqrt{\tfrac{1-\fq}{\pn{1}}}\,u\bigg)&=\frac{\mathrm{Exp}_{\mathcal{R}(p,q)}(\bar{u}'u)}{\sqrt{\mathrm{Exp}_{\mathcal{R}(p,q)}(|u'|^{2})\,\mathrm{Exp}_{\mathcal{R}(p,q)}(|u|^{2})}} .\label{eq:gk2}
\end{align}
The kernel $\KK_{n}$, the measure $\omega_{n}$, the Husimi functions, the Wehrl entropies, the negativities and the criterion of Theorem~\ref{thm:hankel} depend on the deformations only through $\fq$.
\end{proposition}
{\it Proof.}
The product $(1\oplus u)^{n}_{\mathcal{R}(p,q)}$ and the binomial coefficients do not contain $c$, and
\begin{align*}
\big(\partial_{\mathcal{R}(p,q)}\big)^{r}&=c^{r}\,\big(\partial_{\phi}\big)^{r},\qquad \pf{r}=c^{r}\,[r]_{\phi}!,\\
\frac{\BB(x+k,y+n-k)}{\BB(x,y)}&=\frac{\mathcal{B}_{\phi}(x+k,y+n-k)}{\mathcal{B}_{\phi}(x,y)},\qquad
\mathrm{Exp}_{\mathcal{R}(p,q)}(t)=\sum_{k\geq0}\frac{\phi_{2}^{\binom{k}{2}}\,t^{k}}{c^{k}\,[k]_{\phi}!}=\mathrm{Exp}_{\phi}\Big(\frac tc\Big),
\end{align*}
so that $c^{r}$ cancels in \eqref{eq:dr1}--\eqref{eq:dr4} and appears on both sides of \eqref{eq:kd1}--\eqref{eq:kd3}; \eqref{eq:gk2} is \eqref{eq:bl1} for $\phi$, with $u/\sqrt{c}$ and $u'/\sqrt{c}$. The other relations quoted are homogeneous of degree $0$ in the deformed numbers, while \eqref{eq:dp5} is of degree $2$ and $\pn{n+1}$ in \eqref{eq:kr1} is of degree $1$. Finally
\begin{align*}
\KK_{n}(z',z)&=\prod_{i=0}^{n-1}\frac{1+\fq^{i}\bar{z}'z}{\sqrt{(1+\fq^{i}|z'|^{2})(1+\fq^{i}|z|^{2})}},\qquad \omega_{n}(l)=[n+1]_{\fq}\,\frac{1+\fq^{1+l}}{1+\fq^{n+1+l}}\;\PP(L_{1,1}=l)
\end{align*}
contain only $\fq$, and $\gamma_{k}$ is, up to the constant $\phi_{1}^{-\binom N2}$, $p_{k}\fq^{-\binom k2}/\qbins{N}{k}$. \hfill\(\Box\)

\begin{proposition}[Gauged two-point operator and series]\label{prop:tp-gauge}
Suppose $\Hgauge$. Relations \eqref{eq:tp1}--\eqref{eq:tp6}, \eqref{eq:wk1}--\eqref{eq:wk4}, \eqref{eq:rc1}--\eqref{eq:rc5}, \eqref{eq:ct1}--\eqref{eq:ct5}, \eqref{eq:hB-K}--\eqref{eq:hB-w}, \eqref{eq:hB-diff}, \eqref{eq:hB-lim} and \eqref{eq:hB-tr}--\eqref{eq:hB-durf2} are unchanged. The states $\ket{z}_{n}$ and $\rho_{n;x,y}$, the operator $\rho_{n}(z,z')$, the von Neumann entropies, the concurrences and the entanglement entropies depend only on $\fq$, $x$, $y$, $z$, $z'$, $n$ and $k$.
\end{proposition}
{\it Proof.}
In \eqref{eq:rc1} and \eqref{eq:rc2}, the derivatives and the factorials give opposite factors, $\big(\partial_{\mathcal{R}(p,q)}\big)^{k}/\pf{k}=\big(c\,\partial_{\phi}\big)^{k}/(c^{k}[k]_{\phi}!)=\big(\partial_{\phi}\big)^{k}/[k]_{\phi}!$. In \eqref{eq:wk3}, $[\SN]_{r,\mathcal{R}(p,q)}$ and $\pf{n}/\pf{n-r}$ both carry $c^{r}$. The general term of a series ${}_{r}F_{r-1}^{\mathcal{R}(p,q)}$ contains
\begin{align*}
\frac{(c^{k})^{r}}{(c^{k})^{r-1}\,c^{k}}&=1,
\end{align*}
and the prefactors are of degree $0$ in the deformed numbers. The other relations involve only the kernel, whose invariance is established in Proposition~\ref{prop:kernel-gauge}. The forms in $\fq$ of Definitions~\ref{def:coherent} and~\ref{def:two-point} and of the laws $\pi_{n;x,y}$ and $\mathfrak{h}_{n,m;k}$ contain neither $c$ nor $\phi_{1}$. \hfill\(\Box\)

Table~\ref{tab:cases} gives, for each deformation \cite{ChakrabartiJagannathan, Mahouton_Kyemba_Rpq_calculs, HounkonnouNgompe, JagannathanSrinivasa}, the zeros of the kernel in the variable $v=\bar{z}'z$, the concurrence of the state $\DS{2}{1}$ and the argument of the binary entropy that gives its entanglement of formation \eqref{eq:tm4}. The concurrence of $\DS{2}{1}$ is the inverse of the anisotropy $\Delta$ of the chain \eqref{eq:XXZ}. Two deformations with the same ratio $\fq$ describe the same spin chain.

\begin{table}[ht]
\centering
\caption{Kernel and entanglement of two spins for the usual deformations, $0\leq i\leq n-1$.}\label{tab:cases}
\renewcommand{\arraystretch}{1.5}
\resizebox{\linewidth}{!}{%
\begin{tabular}{lllllll}
\hline
Deformation & $(\phi_{1},\phi_{2},c)$ & $\fq$ & $\Delta$ & Zeros of $\KK_{n}$ & $\mathcal{C}(\DS{2}{1})$ & $\tfrac{\phi_{1}}{\phi_{1}+\phi_{2}}$\\
\hline
Jagannathan-Srinivasa Rao, $0<q<p$ & $(p,q,1)$ & $q/p$ & $\tfrac{p+q}{2\sqrt{pq}}$ & $-(p/q)^{i}$ & $\tfrac{2\sqrt{pq}}{p+q}$ & $\tfrac{p}{p+q}$\\
Jackson, $0<q<1$ & $(1,q,1)$ & $q$ & $\tfrac{1+q}{2\sqrt{q}}$ & $-q^{-i}$ & $\tfrac{2\sqrt{q}}{1+q}$ & $\tfrac{1}{1+q}$\\
Chakrabarti-Jagannathan, $pq<1$ & $(p^{-1},q,1)$ & $pq$ & $\tfrac{1+pq}{2\sqrt{pq}}$ & $-(pq)^{-i}$ & $\tfrac{2\sqrt{pq}}{1+pq}$ & $\tfrac{1}{1+pq}$\\
Generalized $q-$Quesne, $pq<1$ & $(q^{-1},p,p/q)$ & $pq$ & $\tfrac{1+pq}{2\sqrt{pq}}$ & $-(pq)^{-i}$ & $\tfrac{2\sqrt{pq}}{1+pq}$ & $\tfrac{1}{1+pq}$\\
Hounkonnou-Ngompe, $pq<1$ & $(p^{-\mu}q^{\nu-1},\,p^{1-\mu}q^{\nu},\,hp^{1-\mu}q^{\nu-1})$ & $pq$ & $\tfrac{1+pq}{2\sqrt{pq}}$ & $-(pq)^{-i}$ & $\tfrac{2\sqrt{pq}}{1+pq}$ & $\tfrac{1}{1+pq}$\\
\hline
\end{tabular}}
\end{table}

\medskip\noindent\textbf{Jagannathan-Srinivasa Rao deformation.}
For $0<q<p$, $\phi_{1}=p$, $\phi_{2}=q$ and $[a]_{p,q}=(p^{a}-q^{a})/(p-q)$. With $s=x+y$ and $v=\bar{z}'z$,
\begin{align*}
\ket{z}_{n}&=\bigotimes_{i=0}^{n-1}\frac{p^{\frac i2}\ket{0}+z\,q^{\frac i2}\ket{1}}{\sqrt{p^{i}+|z|^{2}q^{i}}},\qquad
\rho_{n}(z,z')=\prod_{i=0}^{n-1}\frac{\sqrt{(p^{i}+|z|^{2}q^{i})(p^{i}+|z'|^{2}q^{i})}}{p^{i}+v\,q^{i}}\;\ket{z}\bra{z'},\\
\rho_{n;x,y}(z',z)&=\frac{p^{\binom n2+nx}}{\prod_{i=0}^{n-1}\sqrt{(p^{i}+|z|^{2}q^{i})(p^{i}+|z'|^{2}q^{i})}}\prod_{i=0}^{n-1}\frac{[y+i]_{p,q}}{[s+i]_{p,q}}\\
&\qquad\times{}_{3}F_{2}^{(p,q)}\left(\begin{matrix}-n,\,-n,\,x\\ 1,\,1-n-y\end{matrix}\,\middle|\,-p^{2-s}q^{n+1}v\right) .
\end{align*}
The Dicke state with one up spin is
\begin{align*}
\DS{n}{1}&=\frac{1}{\sqrt{[n]_{p,q}}}\sum_{i=0}^{n-1}p^{\frac{n-1-i}{2}}\,q^{\frac i2}\,\ket{0\cdots0\,1_{i}\,0\cdots0} .
\end{align*}
The entanglement entropy of this state between $n$ and $m$ spins is the binary entropy of $p^{m}[n]_{p,q}/[n+m]_{p,q}$, and its negativity is $\sqrt{p^{m}q^{n}[n]_{p,q}[m]_{p,q}}/[n+m]_{p,q}$.

\medskip\noindent\textbf{Jackson's case.}
For $\phi_{1}=1$ and $\phi_{2}=q$, the prefactors in $\phi_{1}$ disappear, and the representations of Subsection~\ref{subsec:hyp-B} take the form
\begin{align*}
\KK_{n}(z',z)&=\frac{(-v;q)_{n}}{\sqrt{(-|z'|^{2};q)_{n}(-|z|^{2};q)_{n}}},\\
\rho_{n;x,y}(z',z)&=\frac{(q^{y};q)_{n}}{(q^{x+y};q)_{n}}\,\frac{1}{\sqrt{(-|z'|^{2};q)_{n}(-|z|^{2};q)_{n}}}\;{}_{3}\phi_{2}\left(\begin{matrix}q^{-n},\,q^{-n},\,q^{x}\\ q,\,q^{1-n-y}\end{matrix}\,\middle|\,q;\,-q^{n+1}v\right),\\
\mathrm{Tr}\,\rho_{n;x,y}^{2}&=\frac{(q^{y};q)_{n}^{2}}{(q^{x+y};q)_{n}^{2}}\;{}_{4}\phi_{3}\left(\begin{matrix}q^{-n},\,q^{-n},\,q^{x},\,q^{x}\\ q,\,q^{1-n-y},\,q^{1-n-y}\end{matrix}\,\middle|\,q;\,q^{2}\right),
\end{align*}
and the deformed entropy \eqref{eq:ed2} of $\rho_{n;x,y}$ is its Tsallis entropy of index $q$. With $[a]_{q}=(1-q^{a})/(1-q)$, one has $[\SP,\SM]=q^{\,n-\SN}\,[2\SN-n]_{q}$.

\medskip\noindent\textbf{Deformations with ratio $pq$.}
For $pq<1$, the Chakrabarti-Jagannathan, generalized $q-$Quesne and Hounkonnou-Ngompe deformations have the same ratio $\fq=pq$. By Proposition~\ref{prop:tp-gauge}, they have the same spin chain, the same coherent states, the same kernel, the same operator $\rho_{n}(z,z')$ and the same entanglement. In particular,
\begin{align*}
\rho_{n}(z,z')&=\prod_{i=0}^{n-1}\frac{\sqrt{(1+(pq)^{i}|z|^{2})(1+(pq)^{i}|z'|^{2})}}{1+(pq)^{i}v}\;\ket{z}\bra{z'},\\
E_{F}\big(\DS{2}{1}\DB{2}{1}\big)&=h\Big(\frac{1}{1+pq}\Big),\qquad \mathcal{E}_{n,m}(1)=h\bigg(\frac{1-(pq)^{n}}{1-(pq)^{n+m}}\bigg) .
\end{align*}
For Chakrabarti-Jagannathan, $\phi_{1}\phi_{2}=q/p$, whence $[\SP,\SM]=\Big(\frac qp\Big)^{n-\SN}\pn{2\SN-n}$. For the other two deformations, the factor $\pn{1}=c$ of Proposition~\ref{prop:spin-gauge} enters. Only the deformed entropy \eqref{eq:ed2} and the normalization of the spin operators, hence the mean value \eqref{eq:gk1} of $\SP\SM$, distinguish them.

\section{Berezin-Klauder-Toeplitz quantization}\label{sec:bkt}

\emph{The resolution of the identity \eqref{eq:om2} makes it possible to associate an operator with every function on the plane. We follow the approach applied in \cite{LankpetreAremuaBukweliAdewi2026} to the bosonic sector of the super-coherent states, and carry it out for the chain of spins $\left(\frac{1}{2}\right)$: quantized operators, mean values, dispersions, and then hypergeometric representations. Since the space is here finite-dimensional, each formula of the bosonic limit receives an explicit boundary term.}

\subsection{Quantization map, observables and spin operators}\label{subsec:bkt-map}

\begin{definition}[Quantization map]\label{def:bkt}
Suppose $\Hphi$ and $n\in\mathbb{N}$. For $f:\mathbb{C}\to\mathbb{C}$, set, when the coefficients converge,
\begin{align}
\mathsf{A}_{f}&:=\int f(z)\,\ket{z}\bra{z}\,d\omega_{n}(z),\qquad \check{f}(z):=\bra{z}\,\mathsf{A}_{f}\,\ket{z}=\int f(v)\,|\KK_{n}(v,z)|^{2}\,d\omega_{n}(v).\label{eq:bk-def}
\end{align}
The function $f$ is the contravariant symbol of $\mathsf{A}_{f}$, and $\check{f}$, its Berezin transform, is the covariant symbol. For $a,b,m\in\mathbb{N}\cup\{0\}$, consider the symbols
\begin{align}
\mathsf{f}^{(m)}_{a,b}(z)&:=\frac{z^{a}\,\bar{z}^{\,b}}{(-\fq^{n+1}|z|^{2};\fq)_{m}},\qquad \mathsf{f}^{(0)}_{a,b}(z)=z^{a}\,\bar{z}^{\,b} .\label{eq:bk-sym}
\end{align}
If a coefficient of indices $(k,k')$ diverges, it is replaced by $0$.
\end{definition}

For $f$ radial and bounded, $\mathsf{A}_{f}$ is the operator of Theorem~\ref{thm:toeplitz}. The contravariant and covariant symbols are those of Berezin \cite{Berezin1975}; quantization by a continuous family resolving the identity goes back to Klauder \cite{Klauder1963}, and $\mathsf{A}_{f}$ is the compression to $\mathfrak{D}_{n}$ of multiplication by $f$, hence a Toeplitz operator \cite{AliEnglis2005, Schlichenmaier2010}.

\begin{lemma}[Moments of the measure]\label{lem:bk-mom}
Suppose $\Hphi$, $n\in\mathbb{N}$ and $K,m\in\mathbb{N}\cup\{0\}$. The following integral converges if and only if $K\leq n+m$, and then
\begin{align}
I_{n}(K,m)&:=\int\frac{|z|^{2K}}{(1\oplus|z|^{2})^{n}_{\mathcal{R}(p,q)}\,(-\fq^{n+1}|z|^{2};\fq)_{m}}\,d\omega_{n}(z)
=\phi_{1}^{-\binom n2}\,\fq^{-\binom K2}\,\frac{(\fq;\fq)_{K}\,(\fq^{n+1};\fq)_{m-K}}{(\fq^{n+2};\fq)_{m}},\label{eq:bk-mom}\\
I_{n}(K,0)&=\frac{1}{\ww_{n,K}^{2}},\qquad 0\leq K\leq n .\label{eq:bk-mom0}
\end{align}
\end{lemma}
{\it Proof.}
Set $u=\fq^{1+l}$. By \eqref{eq:def-omega} and \eqref{eq:J-law-q} for $x=y=1$, and since $(-1;\fq)_{l}/(-\fq^{2};\fq)_{l}=(-1;\fq)_{2}/(-\fq^{l};\fq)_{2}$,
\begin{align*}
\omega_{n}(l)&=[n+1]_{\fq}\,\frac{1+u}{1+\fq^{n}u}\cdot\frac{(-1;\fq)_{2}}{\psi_{1,1}}\,\frac{\fq^{l}}{(1+u/\fq)(1+u)}
=C\,\frac{u}{(1+u/\fq)\,(1+\fq^{n}u)},
\end{align*}
where $C$ does not depend on $l$. With $(1\oplus u)^{n}_{\mathcal{R}(p,q)}=\phi_{1}^{\binom n2}(-u;\fq)_{n}$,
\begin{align*}
I_{n}(K,m)&=C\,\phi_{1}^{-\binom n2}\sum_{l\in\mathbb{Z}}\frac{u^{1+K}}{(1+u/\fq)\,(-u;\fq)_{n}\,(1+\fq^{n}u)\,(-\fq^{n+1}u;\fq)_{m}}\\
&=C\,\phi_{1}^{-\binom n2}\sum_{l\in\mathbb{Z}}\frac{\fq^{(1+l)(1+K)}}{(-\fq^{l};\fq)_{n+m+2}} .
\end{align*}
When $l\to+\infty$ the general term is equivalent to $\fq^{(1+l)(1+K)}$, and when $l\to-\infty$ it is of order $\fq^{-l(n+m+1-K)}$, whence the condition $K\leq n+m$. For $x=1+K$, $y=1+n+m-K$ and $s=x+y$, the equality $(-\fq^{l};\fq)_{s}=(-1;\fq)_{s}(-\fq^{s};\fq)_{l}/(-1;\fq)_{l}$ and Ramanujan's ${}_{1}\psi_{1}$ summation \cite{GasperRahman} give
\begin{align*}
\sum_{l\in\mathbb{Z}}\frac{\fq^{(1+l)x}}{(-\fq^{l};\fq)_{s}}&=\frac{\fq^{x}}{(-1;\fq)_{s}}\sum_{l\in\mathbb{Z}}\frac{(-1;\fq)_{l}}{(-\fq^{s};\fq)_{l}}\,\fq^{lx}
=\frac{\fq^{x}}{(-1;\fq)_{s}}\,\frac{(\fq,\fq^{s},-\fq^{x},-\fq^{1-x};\fq)_{\infty}}{(-\fq^{s},-\fq,\fq^{x},\fq^{y};\fq)_{\infty}} .
\end{align*}
Divide by the same expression for $K=m=0$, that is $x=1$, $y=n+1$. The factors $(-1;\fq)_{s}(-\fq^{s};\fq)_{\infty}=(-1;\fq)_{\infty}$ cancel, and $(-\fq^{1+K},-\fq^{-K};\fq)_{\infty}=\fq^{-K-\binom K2}(-\fq,-1;\fq)_{\infty}$, so that
\begin{align*}
\frac{I_{n}(K,m)}{I_{n}(0,0)}&=\fq^{K}\,\fq^{-K-\binom K2}\,\frac{(\fq^{n+m+2};\fq)_{\infty}}{(\fq^{n+2};\fq)_{\infty}}\,\frac{(\fq;\fq)_{\infty}}{(\fq^{1+K};\fq)_{\infty}}\,\frac{(\fq^{n+1};\fq)_{\infty}}{(\fq^{n+1+m-K};\fq)_{\infty}}\\
&=\fq^{-\binom K2}\,\frac{(\fq;\fq)_{K}\,(\fq^{n+1};\fq)_{m-K}}{(\fq^{n+2};\fq)_{m}} .
\end{align*}
Finally, $1=\DB{n}{0}\big(\int\ket{z}\bra{z}d\omega_{n}\big)\DS{n}{0}=\ww_{n,0}^{2}\,I_{n}(0,0)$ and $\ww_{n,0}^{2}=\phi_{1}^{\binom n2}$. For $m=0$, $(\fq^{n+1};\fq)_{-K}=1/(\fq^{n+1-K};\fq)_{K}=(\fq;\fq)_{n-K}/(\fq;\fq)_{n}$, and \eqref{eq:hB-ww} gives
\begin{align*}
I_{n}(K,0)&=\frac{1}{\phi_{1}^{\binom n2}\,\fq^{\binom K2}}\,\frac{(\fq;\fq)_{K}(\fq;\fq)_{n-K}}{(\fq;\fq)_{n}}=\frac{1}{\phi_{1}^{\binom n2}\,\fq^{\binom K2}\,\qbins{n}{K}}=\frac{1}{\ww_{n,K}^{2}} .
\end{align*}
\hfill\(\Box\)

The moments \eqref{eq:bk-mom0} play here the role of the moment condition of an oscillator. The condition $K\leq n+m$ tells which symbols are allowed: one factor of the denominator of \eqref{eq:bk-sym} compensates one degree.

\begin{proposition}[Properties of the quantization]\label{prop:bk-prop}
Suppose $\Hphi$, $n\in\mathbb{N}$, $f,g:\mathbb{C}\to\mathbb{C}$ bounded, $\alpha,\beta\in\mathbb{C}$, $\tau\in\mathbb{R}$, $z,z'\in\mathbb{C}$, and $\rho$ a density operator on $\mathfrak{D}_{n}$. Then
\begin{align}
\mathsf{A}_{\alpha f+\beta g}&=\alpha\,\mathsf{A}_{f}+\beta\,\mathsf{A}_{g},\qquad \mathsf{A}_{1}=P_{\mathfrak{D}_{n}},\qquad \mathsf{A}_{f}^{*}=\mathsf{A}_{\bar{f}},\label{eq:bk-p1}\\
f\geq0&\Longrightarrow\mathsf{A}_{f}\geq0,\qquad \|\mathsf{A}_{f}\|\leq\sup|f|,\label{eq:bk-p2}\\
\mathrm{Tr}\,\mathsf{A}_{f}&=\int f\,d\omega_{n},\qquad \mathrm{Tr}(\rho\,\mathsf{A}_{f})=\int f\,\QQ_{\rho}\,d\omega_{n},\label{eq:bk-p3}\\
\mathsf{A}_{f}(z',z)&=\int f(v)\,\KK_{n}(z',v)\,\KK_{n}(v,z)\,d\omega_{n}(v),\label{eq:bk-p4}\\
\mathrm{e}^{\mathrm{i}\tau\delta\SN}\,\mathsf{A}_{f}\,\mathrm{e}^{-\mathrm{i}\tau\delta\SN}&=\mathsf{A}_{f_{\tau}},\qquad f_{\tau}(z):=f\big(\mathrm{e}^{-\mathrm{i}\tau\delta}z\big) .\label{eq:bk-p5}
\end{align}
Moreover, every operator on $\mathfrak{D}_{n}$ is of the form $\mathsf{A}_{f}$ with $f$ bounded.
\end{proposition}
{\it Proof.}
Linearity, the adjoint and \eqref{eq:bk-p4} follow from \eqref{eq:bk-def}, and $\mathsf{A}_{1}$ is \eqref{eq:om2}. For $\psi,\chi\in\mathfrak{D}_{n}$,
\begin{align*}
\bra{\psi}\mathsf{A}_{f}\ket{\psi}&=\int f(z)\,|\braket{z}{\psi}|^{2}\,d\omega_{n}(z)\geq0\qquad(f\geq0),\\
|\bra{\chi}\mathsf{A}_{f}\ket{\psi}|&\leq\sup|f|\int|\braket{\chi}{z}|\,|\braket{z}{\psi}|\,d\omega_{n}(z)\\
&\leq\sup|f|\Big(\int|\braket{\chi}{z}|^{2}d\omega_{n}\Big)^{\frac12}\Big(\int|\braket{z}{\psi}|^{2}d\omega_{n}\Big)^{\frac12}=\sup|f|\,\|\chi\|\,\|\psi\| .
\end{align*}
The traces follow from $\mathrm{Tr}(\rho\ket{z}\bra{z})=\QQ_{\rho}(z)$ and $\braket{z}{z}=1$. By \eqref{eq:dp4} and the rotation invariance of $\omega_{n}$,
\begin{align*}
\mathrm{e}^{\mathrm{i}\tau\delta\SN}\,\mathsf{A}_{f}\,\mathrm{e}^{-\mathrm{i}\tau\delta\SN}&=\int f(z)\,\big|\mathrm{e}^{\mathrm{i}\tau\delta}z\big\rangle\big\langle\mathrm{e}^{\mathrm{i}\tau\delta}z\big|\,d\omega_{n}(z)=\int f\big(\mathrm{e}^{-\mathrm{i}\tau\delta}z\big)\,\ket{z}\bra{z}\,d\omega_{n}(z) .
\end{align*}
Finally, let $B$ be an operator orthogonal, for the inner product $\mathrm{Tr}(B^{*}A)$, to all $\mathsf{A}_{f}$, $f$ bounded. Then
\begin{align*}
0&=\mathrm{Tr}(B^{*}\mathsf{A}_{f})=\int f(z)\,\overline{\bra{z}B\ket{z}}\,d\omega_{n}(z)\qquad\text{for every bounded $f$,}
\end{align*}
so that $\bra{z}B\ket{z}=0$ for $|z|^{2}=\fq^{1+l}$, $l\in\mathbb{Z}$, and every argument of $z$. The polynomial $\sum_{k,k'}\ww_{n,k}\ww_{n,k'}\DB{n}{k}B\DS{n}{k'}\,\bar{z}^{k}z^{k'}$ vanishes on these circles. Integration against $\mathrm{e}^{-\mathrm{i}d\theta}$ isolates the terms $k'-k=d$, which form a polynomial in $|z|$ with infinitely many zeros. All coefficients of $B$ are therefore zero. The set of the $\mathsf{A}_{f}$, being a subspace of a finite-dimensional space, equals the whole space. \hfill\(\Box\)

An entangled state is therefore also a quantized operator $\mathsf{A}_{f}$, but its symbol $f$ cannot be positive, since a positive symbol gives a mixture of product states. Relation \eqref{eq:bk-p5} is the Heisenberg evolution: quantizing and then evolving amounts to rotating the symbol.

\begin{theorem}[Quantized elementary symbols]\label{thm:bk-elem}
Suppose $\Hphi$, $n\in\mathbb{N}$, $a,b,m,r\in\mathbb{N}\cup\{0\}$ and $r\leq m$. Then
\begin{align}
\mathsf{A}_{\mathsf{f}^{(m)}_{a,b}}&=\sum_{\substack{0\leq k,k'\leq n\\ k+a=k'+b\leq n+m}}\ww_{n,k}\,\ww_{n,k'}\,I_{n}(k+a,m)\;\DS{n}{k}\DB{n}{k'},\label{eq:bk-el1}\\
\mathsf{A}_{\mathsf{f}^{(m)}_{r,r}}&=\frac{\fq^{-\binom r2}}{(\fq^{n+2};\fq)_{m}}\sum_{k=0}^{n}\fq^{-kr}\,(\fq^{k+1};\fq)_{r}\,(\fq^{n-k+1};\fq)_{m-r}\;\DS{n}{k}\DB{n}{k},\label{eq:bk-el2}\\
\rho_{n;r+1,m-r+1}&=\frac{[m+1]_{\fq}}{[n+1]_{\fq}}\,\qbin{m}{r}\,\fq^{\binom r2}\;\fq^{(m+1)\SN}\,\mathsf{A}_{\mathsf{f}^{(m)}_{r,r}} .\label{eq:bk-el3}
\end{align}
\end{theorem}
{\it Proof.}
By \eqref{eq:ww}, $\ket{z}\bra{z}=\sum_{k,k'}\ww_{n,k}\ww_{n,k'}\,z^{k}\bar{z}^{\,k'}\DS{n}{k}\DB{n}{k'}/(1\oplus|z|^{2})^{n}_{\mathcal{R}(p,q)}$. The angular integral of $z^{k+a}\bar{z}^{\,k'+b}$ vanishes unless $k+a=k'+b$, whence \eqref{eq:bk-el1}. For $a=b=r$, \eqref{eq:hB-ww} and \eqref{eq:bk-mom} give
\begin{align*}
\ww_{n,k}^{2}\,I_{n}(k+r,m)&=\fq^{\binom k2-\binom{k+r}{2}}\,\frac{(\fq;\fq)_{n}}{(\fq;\fq)_{k}(\fq;\fq)_{n-k}}\,\frac{(\fq;\fq)_{k+r}\,(\fq^{n+1};\fq)_{m-k-r}}{(\fq^{n+2};\fq)_{m}}\\
&=\fq^{-kr-\binom r2}\,\frac{(\fq;\fq)_{k+r}}{(\fq;\fq)_{k}}\,\frac{(\fq;\fq)_{n+m-k-r}}{(\fq;\fq)_{n-k}}\,\frac{1}{(\fq^{n+2};\fq)_{m}}\\
&=\fq^{-kr-\binom r2}\,\frac{(\fq^{k+1};\fq)_{r}\,(\fq^{n-k+1};\fq)_{m-r}}{(\fq^{n+2};\fq)_{m}},
\end{align*}
which is \eqref{eq:bk-el2}. For $x=r+1$ and $y=m-r+1$, $(\fq^{x};\fq)_{k}=(\fq;\fq)_{k+r}/(\fq;\fq)_{r}$ and $(\fq^{y};\fq)_{n-k}=(\fq;\fq)_{n-k+m-r}/(\fq;\fq)_{m-r}$, so that \eqref{eq:polya-q} gives
\begin{align*}
\pi_{n;r+1,m-r+1}(k)&=\frac{(\fq;\fq)_{n}}{(\fq;\fq)_{k}(\fq;\fq)_{n-k}}\,\fq^{(m-r+1)k}\,\frac{(\fq;\fq)_{k+r}\,(\fq;\fq)_{n-k+m-r}}{(\fq;\fq)_{r}(\fq;\fq)_{m-r}\,(\fq^{m+2};\fq)_{n}}\\
&=\frac{(\fq;\fq)_{n}\,(\fq^{n+2};\fq)_{m}\,\fq^{\binom r2}}{(\fq;\fq)_{r}(\fq;\fq)_{m-r}\,(\fq^{m+2};\fq)_{n}}\;\fq^{(m+1)k}\,\DB{n}{k}\mathsf{A}_{\mathsf{f}^{(m)}_{r,r}}\DS{n}{k},\\
\frac{(\fq;\fq)_{n}\,(\fq^{n+2};\fq)_{m}}{(\fq^{m+2};\fq)_{n}}&=\frac{(\fq;\fq)_{n}\,(\fq;\fq)_{n+m+1}\,(\fq;\fq)_{m+1}}{(\fq;\fq)_{n+1}\,(\fq;\fq)_{n+m+1}}=\frac{(\fq;\fq)_{m+1}}{1-\fq^{n+1}} .
\end{align*}
The coefficient is $\fq^{\binom r2}\frac{(\fq;\fq)_{m+1}}{(1-\fq^{n+1})(\fq;\fq)_{r}(\fq;\fq)_{m-r}}=\fq^{\binom r2}\frac{[m+1]_{\fq}}{[n+1]_{\fq}}\qbins{m}{r}$. \hfill\(\Box\)

Relation \eqref{eq:bk-el3} links the two families of the article. The beta mixtures with integer parameters are, up to the operator $\fq^{(m+1)\SN}$, the quantized operators of rational functions of $|z|^{2}$. For $m=r=0$, it gives back \eqref{eq:resolution}.

\medskip\noindent\textbf{Quantized observables.}

Set $\lambda_{n,0}:=0$, $\lambda_{n,n+1}:=0$ and, for $1\leq k\leq n$,
\begin{align}
\lambda_{n,k}&:=\frac{\ww_{n,k-1}}{\ww_{n,k}},\qquad \lambda_{n,k}^{2}=\fq^{1-k}\,\frac{[k]_{\fq}}{[n-k+1]_{\fq}}=\frac{\phi_{1}^{\,n-k}}{\phi_{2}^{\,k-1}}\,\frac{\pn{k}}{\pn{n-k+1}} .\label{eq:bk-lam}
\end{align}

\begin{theorem}[Quantized $z$, $\bar z$ and their products]\label{thm:bk-z}
Suppose $\Hphi$, $n\in\mathbb{N}$, $a,b\in\mathbb{N}\cup\{0\}$, $z\in\mathbb{C}$, and $g$ a bounded function. Then
\begin{align}
\mathsf{A}_{z}&=\sum_{k=1}^{n}\lambda_{n,k}\,\DS{n}{k-1}\DB{n}{k},\qquad \mathsf{A}_{\bar{z}}=\sum_{k=1}^{n}\lambda_{n,k}\,\DS{n}{k}\DB{n}{k-1}=(\mathsf{A}_{z})^{*},\label{eq:bk-z1}\\
\mathsf{A}_{z^{a}\bar{z}^{b}}&=(\mathsf{A}_{z})^{a}\,(\mathsf{A}_{\bar{z}})^{b}=\sum_{\substack{0\leq k,k'\leq n\\ k+a=k'+b\leq n}}\frac{\ww_{n,k}\,\ww_{n,k'}}{\ww_{n,k+a}^{2}}\,\DS{n}{k}\DB{n}{k'},\label{eq:bk-z2}\\
\mathsf{A}_{|z|^{2}}&=\mathsf{A}_{z}\,\mathsf{A}_{\bar{z}}=\sum_{k=0}^{n-1}\lambda_{n,k+1}^{2}\,\DS{n}{k}\DB{n}{k},\label{eq:bk-z3}\\
\mathsf{A}_{z}\,\ket{z}_{n}&=z\,\big(1-\DS{n}{n}\DB{n}{n}\big)\,\ket{z}_{n},\qquad
\mathsf{A}_{z}\,\mathsf{A}_{g}=\big(1-\DS{n}{n}\DB{n}{n}\big)\,\mathsf{A}_{zg} .\label{eq:bk-z4}
\end{align}
\end{theorem}
{\it Proof.}
By \eqref{eq:bk-el1} for $m=0$ and \eqref{eq:bk-mom0}, the coefficient of indices $(k,k')$ of $\mathsf{A}_{z^{a}\bar{z}^{b}}$ is $\ww_{n,k}\ww_{n,k'}/\ww_{n,k+a}^{2}$ for $k+a=k'+b\leq n$, and $0$ otherwise. For $(a,b)=(1,0)$, $k'=k+1$ and this coefficient is $\ww_{n,k}/\ww_{n,k+1}=\lambda_{n,k+1}$. With \eqref{eq:hB-ww},
\begin{align*}
\lambda_{n,k}^{2}&=\frac{\fq^{\binom{k-1}{2}}\,\qbins{n}{k-1}}{\fq^{\binom k2}\,\qbins{n}{k}}=\fq^{1-k}\,\frac{1-\fq^{k}}{1-\fq^{n-k+1}}
=\frac{\phi_{1}^{k-1}}{\phi_{2}^{k-1}}\cdot\frac{\phi_{1}^{1-k}\,\pn{k}}{\phi_{1}^{k-n}\,\pn{n-k+1}}=\frac{\phi_{1}^{n-k}}{\phi_{2}^{k-1}}\,\frac{\pn{k}}{\pn{n-k+1}} .
\end{align*}
The products of the $\lambda$ telescope:
\begin{align*}
(\mathsf{A}_{z})^{a}&=\sum_{k=0}^{n-a}\frac{\ww_{n,k}}{\ww_{n,k+1}}\,\frac{\ww_{n,k+1}}{\ww_{n,k+2}}\cdots\frac{\ww_{n,k+a-1}}{\ww_{n,k+a}}\,\DS{n}{k}\DB{n}{k+a}=\sum_{k=0}^{n-a}\frac{\ww_{n,k}}{\ww_{n,k+a}}\,\DS{n}{k}\DB{n}{k+a},\\
(\mathsf{A}_{z})^{a}(\mathsf{A}_{\bar{z}})^{b}&=\sum_{k+a=k'+b\leq n}\frac{\ww_{n,k}}{\ww_{n,k+a}}\,\frac{\ww_{n,k'}}{\ww_{n,k'+b}}\,\DS{n}{k}\DB{n}{k'},
\end{align*}
whence \eqref{eq:bk-z2} and \eqref{eq:bk-z3}. With $\mathcal{N}=(1\oplus|z|^{2})^{n}_{\mathcal{R}(p,q)}$,
\begin{align*}
\mathsf{A}_{z}\ket{z}&=\frac{1}{\sqrt{\mathcal{N}}}\sum_{k=1}^{n}\frac{\ww_{n,k-1}}{\ww_{n,k}}\,\ww_{n,k}\,z^{k}\,\DS{n}{k-1}=\frac{z}{\sqrt{\mathcal{N}}}\sum_{k=0}^{n-1}\ww_{n,k}\,z^{k}\,\DS{n}{k} .
\end{align*}
Finally, for $0\leq k\leq n-1$,
\begin{align*}
\DB{n}{k}\mathsf{A}_{zg}\DS{n}{k'}&=\ww_{n,k}\,\ww_{n,k'}\int g(v)\,\frac{v^{k+1}\,\bar{v}^{\,k'}}{(1\oplus|v|^{2})^{n}_{\mathcal{R}(p,q)}}\,d\omega_{n}(v)\\
&=\frac{\ww_{n,k}}{\ww_{n,k+1}}\,\DB{n}{k+1}\mathsf{A}_{g}\DS{n}{k'}=\DB{n}{k}\mathsf{A}_{z}\mathsf{A}_{g}\DS{n}{k'},
\end{align*}
and $\DB{n}{n}\mathsf{A}_{z}=0$. \hfill\(\Box\)

The operator $\mathsf{A}_{z}$ lowers the number of up spins and $\mathsf{A}_{\bar z}$ raises it. Rule \eqref{eq:bk-z2} is antinormal ordering: the quantized operator of a monomial is the product of the quantized operators, all factors $\mathsf{A}_{z}$ being placed on the left. The coherent state is an eigenvector of $\mathsf{A}_{z}$ up to a boundary term, carried by the state $\DS{n}{n}$ in which all spins are up. The next theorem shows that the spin operators themselves are quantized bounded functions.

\begin{theorem}[The spin operators as quantized functions]\label{thm:bk-spin}
Suppose $\Hphi$ and $n\in\mathbb{N}$. Then, on $\mathfrak{D}_{n}$,
\begin{align}
\SM&=\phi_{1}^{-\frac{n+3}{2}}\,\pn{n+2}\;\fq^{\frac{\SN}{2}}\,\mathsf{A}_{\frac{z}{1+\fq^{n+1}|z|^{2}}},\qquad
\SP=\phi_{1}^{-\frac{n+3}{2}}\,\pn{n+2}\;\mathsf{A}_{\frac{\bar{z}}{1+\fq^{n+1}|z|^{2}}}\,\fq^{\frac{\SN}{2}},\label{eq:bk-s1}\\
\fq^{-\SN}&=\mathsf{A}_{\fq+\frac{(1-\fq^{n+2})\,|z|^{2}}{1+\fq^{n+1}|z|^{2}}},\qquad
\frac{[n+1-\SN]_{\fq}}{[n+2]_{\fq}}=\mathsf{A}_{\frac{1}{1+\fq^{n+1}|z|^{2}}},\label{eq:bk-s2}\\
\mathsf{A}_{z}\,\DS{n}{k}&=\frac{\phi_{1}^{\frac{n-k}{2}}\,\phi_{2}^{-\frac{k-1}{2}}}{\pn{n-k+1}}\;\SM\,\DS{n}{k},\qquad 0\leq k\leq n .\label{eq:bk-s3}
\end{align}
\end{theorem}
{\it Proof.}
For $\mathsf{f}^{(1)}_{1,0}$, \eqref{eq:bk-el1} with $k'=k+1$, and then \eqref{eq:bk-mom}, give, for $0\leq k\leq n-1$,
\begin{align*}
\DB{n}{k}\mathsf{A}_{\mathsf{f}^{(1)}_{1,0}}\DS{n}{k+1}&=\frac{\ww_{n,k}}{\ww_{n,k+1}}\;\ww_{n,k+1}^{2}\,I_{n}(k+1,1)
=\lambda_{n,k+1}\,\frac{1-\fq^{n-k}}{1-\fq^{n+2}}\\
&=\fq^{-\frac k2}\Big(\frac{[k+1]_{\fq}}{[n-k]_{\fq}}\Big)^{\frac12}\frac{[n-k]_{\fq}}{[n+2]_{\fq}}
=\fq^{-\frac k2}\,\frac{\sqrt{[k+1]_{\fq}\,[n-k]_{\fq}}}{[n+2]_{\fq}} .
\end{align*}
Now \eqref{eq:Sminus} gives $\DB{n}{k}\SM\DS{n}{k+1}=\sqrt{\pn{k+1}\pn{n-k}}=\phi_{1}^{\frac{n-1}{2}}\sqrt{[k+1]_{\fq}[n-k]_{\fq}}$, hence
\begin{align*}
\SM&=\phi_{1}^{\frac{n-1}{2}}\,[n+2]_{\fq}\;\fq^{\frac{\SN}{2}}\,\mathsf{A}_{\mathsf{f}^{(1)}_{1,0}},\qquad
\phi_{1}^{\frac{n-1}{2}}\,[n+2]_{\fq}=\phi_{1}^{\frac{n-1}{2}-(n+1)}\,\pn{n+2}=\phi_{1}^{-\frac{n+3}{2}}\,\pn{n+2},
\end{align*}
and $\SP=(\SM)^{*}$. Formula \eqref{eq:bk-el2} for $(m,r)=(1,0)$ gives the second relation of \eqref{eq:bk-s2}, and for $(m,r)=(1,1)$,
\begin{align*}
\fq+(1-\fq^{n+2})\,\DB{n}{k}\mathsf{A}_{\mathsf{f}^{(1)}_{1,1}}\DS{n}{k}&=\fq+\fq^{-k}\,(1-\fq^{k+1})=\fq^{-k} .
\end{align*}
Finally, \eqref{eq:bk-lam} and \eqref{eq:Sminus} give
\begin{align*}
\lambda_{n,k}&=\Big(\frac{\phi_{1}^{n-k}}{\phi_{2}^{k-1}}\Big)^{\frac12}\frac{\sqrt{\pn{k}\,\pn{n-k+1}}}{\pn{n-k+1}} .
\end{align*}
\hfill\(\Box\)

The deformed spin algebra of Theorem~\ref{thm:spin-alg} is thus the image, on the multiplet, of the three functions $z$, $\bar{z}$ and $|z|^{2}$ divided by $1+\fq^{n+1}|z|^{2}$. These three functions are the deformed coordinates of a sphere. Formula \eqref{eq:bk-s3} expresses $\mathsf{A}_{z}$ by $\SM$ and a function of the number of up spins, in the spirit of the representation of Holstein and Primakoff \cite{HolsteinPrimakoff1940}.

Write $z=\frac{\mathsf{x}+\mathrm{i}\mathsf{y}}{\sqrt2}$, with $\mathsf{x},\mathsf{y}\in\mathbb{R}$. The position and momentum operators of the chain are
\begin{align}
\mathsf{X}_{n}&:=\mathsf{A}_{\mathsf{x}}=\frac{1}{\sqrt2}\big(\mathsf{A}_{z}+\mathsf{A}_{\bar{z}}\big),\qquad
\mathsf{Y}_{n}:=\mathsf{A}_{\mathsf{y}}=\frac{1}{\mathrm{i}\sqrt2}\big(\mathsf{A}_{z}-\mathsf{A}_{\bar{z}}\big) .\label{eq:bk-xy}
\end{align}

\begin{theorem}[Commutators and evolution]\label{thm:bk-comm}
Suppose $\Hphi$, $n\in\mathbb{N}$, $0\leq k\leq n-1$ and $\tau\in\mathbb{R}$. Then
\begin{align}
[\mathsf{A}_{z},\mathsf{A}_{\bar{z}}]\,\DS{n}{k}&=\frac{\phi_{1}^{\,n-k-1}}{\phi_{2}^{\,k}}\,\frac{\pn{n+1}}{\pn{n-k}\,\pn{n-k+1}}\;\DS{n}{k},\label{eq:bk-c1}\\
[\mathsf{A}_{z},\mathsf{A}_{\bar{z}}]\,\DS{n}{n}&=-\phi_{2}^{\,1-n}\,\pn{n}\;\DS{n}{n},\qquad \mathrm{Tr}\,[\mathsf{A}_{z},\mathsf{A}_{\bar{z}}]=0,\label{eq:bk-c2}\\
[\mathsf{X}_{n},\mathsf{Y}_{n}]&=\mathrm{i}\,[\mathsf{A}_{z},\mathsf{A}_{\bar{z}}],\qquad
\mathsf{X}_{n}^{2}+\mathsf{Y}_{n}^{2}=\mathsf{A}_{z}\mathsf{A}_{\bar{z}}+\mathsf{A}_{\bar{z}}\mathsf{A}_{z},\label{eq:bk-c3}\\
[\SN,\mathsf{A}_{z}]&=-\mathsf{A}_{z},\qquad \mathrm{e}^{\mathrm{i}\tau\delta\SN}\,\mathsf{X}_{n}\,\mathrm{e}^{-\mathrm{i}\tau\delta\SN}=\cos(\tau\delta)\,\mathsf{X}_{n}+\sin(\tau\delta)\,\mathsf{Y}_{n} .\label{eq:bk-c4}
\end{align}
\end{theorem}
{\it Proof.}
By \eqref{eq:bk-z1}, $[\mathsf{A}_{z},\mathsf{A}_{\bar{z}}]\DS{n}{k}=(\lambda_{n,k+1}^{2}-\lambda_{n,k}^{2})\DS{n}{k}$. For $k\leq n-1$,
\begin{align*}
\lambda_{n,k+1}^{2}-\lambda_{n,k}^{2}&=\fq^{-k}\,\frac{[k+1]_{\fq}}{[n-k]_{\fq}}-\fq^{1-k}\,\frac{[k]_{\fq}}{[n-k+1]_{\fq}}\\
&=\fq^{-k}\,\frac{[k+1]_{\fq}\,[n-k+1]_{\fq}-\fq\,[k]_{\fq}\,[n-k]_{\fq}}{[n-k]_{\fq}\,[n-k+1]_{\fq}},
\end{align*}
\begin{align*}
&(1-\fq^{k+1})(1-\fq^{n-k+1})-\fq\,(1-\fq^{k})(1-\fq^{n-k})\\
&\qquad=1-\fq^{k+1}-\fq^{n-k+1}+\fq^{n+2}-\fq+\fq^{k+1}+\fq^{n-k+1}-\fq^{n+1}\\
&\qquad=1-\fq-\fq^{n+1}+\fq^{n+2}=(1-\fq)\,(1-\fq^{n+1}),
\end{align*}
so that the difference is $\fq^{-k}[n+1]_{\fq}/([n-k]_{\fq}[n-k+1]_{\fq})$. With $[a]_{\fq}=\phi_{1}^{1-a}\pn{a}$, the exponent of $\phi_{1}$ is $k-n+(n-k-1)+(n-k)=n-k-1$, whence \eqref{eq:bk-c1}. For $k=n$, there remains $-\lambda_{n,n}^{2}=-\fq^{1-n}[n]_{\fq}=-\phi_{2}^{1-n}\pn{n}$, and the trace is a vanishing telescoping sum. Moreover,
\begin{align*}
[\mathsf{X}_{n},\mathsf{Y}_{n}]&=\frac{1}{2\mathrm{i}}\big([\mathsf{A}_{\bar{z}},\mathsf{A}_{z}]-[\mathsf{A}_{z},\mathsf{A}_{\bar{z}}]\big)=-\frac{1}{\mathrm{i}}\,[\mathsf{A}_{z},\mathsf{A}_{\bar{z}}]=\mathrm{i}\,[\mathsf{A}_{z},\mathsf{A}_{\bar{z}}],\\
\mathsf{X}_{n}^{2}+\mathsf{Y}_{n}^{2}&=\frac12\big(\mathsf{A}_{z}+\mathsf{A}_{\bar{z}}\big)^{2}-\frac12\big(\mathsf{A}_{z}-\mathsf{A}_{\bar{z}}\big)^{2}=\mathsf{A}_{z}\mathsf{A}_{\bar{z}}+\mathsf{A}_{\bar{z}}\mathsf{A}_{z} .
\end{align*}
Finally, \eqref{eq:bk-p5} and \eqref{eq:bk-z1} give $\mathrm{e}^{\mathrm{i}\tau\delta\SN}\mathsf{A}_{z}\mathrm{e}^{-\mathrm{i}\tau\delta\SN}=\mathrm{e}^{-\mathrm{i}\tau\delta}\mathsf{A}_{z}$, hence
\begin{align*}
\frac{\mathrm{e}^{-\mathrm{i}\tau\delta}\mathsf{A}_{z}+\mathrm{e}^{\mathrm{i}\tau\delta}\mathsf{A}_{\bar{z}}}{\sqrt2}&=\cos(\tau\delta)\,\frac{\mathsf{A}_{z}+\mathsf{A}_{\bar{z}}}{\sqrt2}-\mathrm{i}\sin(\tau\delta)\,\frac{\mathsf{A}_{z}-\mathsf{A}_{\bar{z}}}{\sqrt2}=\cos(\tau\delta)\,\mathsf{X}_{n}+\sin(\tau\delta)\,\mathsf{Y}_{n} .
\end{align*}
\hfill\(\Box\)

The commutator is strictly positive on all Dicke states except the last, which alone carries the compensation required by the vanishing trace. The eigenvalue in \eqref{eq:bk-c1} grows with $k$, at least like $\fq^{-k}$: noncommutativity increases with the filling.

\subsection{Mean values, intelligent states and hypergeometric series}\label{subsec:bkt-mean}

For $z\in\mathbb{C}$, write $u:=|z|^{2}=\frac{\mathsf{x}^{2}+\mathsf{y}^{2}}{2}$, $\langle A\rangle:=\bra{z}A\ket{z}$, and denote by $\eta_{n}$ and $\eta_{n}'$ the probabilities of finding $n$ and $n-1$ up spins in the state $\ket{z}$, that is
\begin{align}
\eta_{n}&:=b^{(2)}_{n,u}(n)=\prod_{i=0}^{n-1}\frac{u\,\phi_{2}^{i}}{\phi_{1}^{i}+u\,\phi_{2}^{i}},\qquad
\eta_{n}':=b^{(2)}_{n,u}(n-1),\qquad \mathcal{G}_{n}(u):=\sum_{k=0}^{n-1}b^{(2)}_{n,u}(k)\,\lambda_{n,k+1}^{2} .\label{eq:bk-eta}
\end{align}

\begin{theorem}[Mean values]\label{thm:bk-mean}
Suppose $\Hphi$, $n\in\mathbb{N}$, $z\in\mathbb{C}$ and $0\leq a\leq n$. Then
\begin{align}
\langle\mathsf{A}_{z^{a}}\rangle&=z^{a}\sum_{k=0}^{n-a}b^{(2)}_{n,u}(k),\qquad \langle\mathsf{A}_{\bar{z}^{a}}\rangle=\bar{z}^{\,a}\sum_{k=0}^{n-a}b^{(2)}_{n,u}(k),\label{eq:bk-m1}\\
\langle\mathsf{A}_{z}\rangle&=z\,(1-\eta_{n}),\qquad \langle\mathsf{X}_{n}\rangle=\mathsf{x}\,(1-\eta_{n}),\qquad \langle\mathsf{Y}_{n}\rangle=\mathsf{y}\,(1-\eta_{n}),\label{eq:bk-m2}\\
\langle\mathsf{A}_{z}\mathsf{A}_{\bar{z}}\rangle&=\mathcal{G}_{n}(u),\qquad \langle\mathsf{A}_{\bar{z}}\mathsf{A}_{z}\rangle=u\,(1-\eta_{n}),\label{eq:bk-m3}\\
\langle[\mathsf{X}_{n},\mathsf{Y}_{n}]\rangle&=\mathrm{i}\,\big(\mathcal{G}_{n}(u)-u\,(1-\eta_{n})\big) .\label{eq:bk-m4}
\end{align}
\end{theorem}
{\it Proof.}
With $\mathcal{N}=(1\oplus u)^{n}_{\mathcal{R}(p,q)}$ and $b^{(2)}_{n,u}(k)=\ww_{n,k}^{2}u^{k}/\mathcal{N}$,
\begin{align*}
\bra{z}(\mathsf{A}_{z})^{a}\ket{z}&=\frac{1}{\mathcal{N}}\sum_{k=0}^{n-a}\ww_{n,k}\,\bar{z}^{\,k}\;\frac{\ww_{n,k}}{\ww_{n,k+a}}\;\ww_{n,k+a}\,z^{k+a}=z^{a}\sum_{k=0}^{n-a}\frac{\ww_{n,k}^{2}\,u^{k}}{\mathcal{N}},
\end{align*}
and conjugate. For $a=1$, the sum is $1-\eta_{n}$. The value of $\langle\mathsf{A}_{z}\mathsf{A}_{\bar{z}}\rangle$ is \eqref{eq:bk-z3}, and, by \eqref{eq:bk-z4},
\begin{align*}
\langle\mathsf{A}_{\bar{z}}\mathsf{A}_{z}\rangle&=\big\|\mathsf{A}_{z}\ket{z}\big\|^{2}=u\,\big\|\big(1-\DS{n}{n}\DB{n}{n}\big)\ket{z}\big\|^{2}=u\,(1-\eta_{n}) .
\end{align*}
The last relation results from \eqref{eq:bk-c3}. Since the occupations of the $n$ levels, of probabilities $\rho_{i}(u)$, are independent in the product state $\ket{z}$, $\eta_{n}=\prod_{i}\rho_{i}(u)$. \hfill\(\Box\)

Berezin quantization of an oscillator gives back exactly the point $z$ as mean value. Here, it gives it back multiplied by $1-\eta_{n}$, where $\eta_{n}$ is the probability that all levels of the Fermi gas of fugacity $u$ are occupied. The deviation is therefore an exclusion effect.

\begin{theorem}[Dispersions and uncertainty relation]\label{thm:bk-disp}
Suppose $\Hphi$, $n\in\mathbb{N}$ and $z\in\mathbb{C}$, and set $\mathcal{W}_{n}(u):=\frac12\big(\mathcal{G}_{n}(u)-u(1-\eta_{n})\big)$. Then
\begin{align}
(\Delta\mathsf{X}_{n})^{2}&=\mathcal{W}_{n}(u)+\mathsf{x}^{2}\,\eta_{n}(1-\eta_{n})-\frac{\mathsf{x}^{2}-\mathsf{y}^{2}}{2}\,\eta_{n}',\label{eq:bk-d1}\\
(\Delta\mathsf{Y}_{n})^{2}&=\mathcal{W}_{n}(u)+\mathsf{y}^{2}\,\eta_{n}(1-\eta_{n})+\frac{\mathsf{x}^{2}-\mathsf{y}^{2}}{2}\,\eta_{n}',\label{eq:bk-d2}\\
(\Delta\mathsf{X}_{n})^{2}(\Delta\mathsf{Y}_{n})^{2}&-\frac14\big|\langle[\mathsf{X}_{n},\mathsf{Y}_{n}]\rangle\big|^{2}
=2u\,\eta_{n}(1-\eta_{n})\,\mathcal{W}_{n}(u)+\mathsf{x}^{2}\mathsf{y}^{2}\,\eta_{n}^{2}(1-\eta_{n})^{2}\nn\\
&\qquad+\frac{(\mathsf{x}^{2}-\mathsf{y}^{2})^{2}}{2}\,\eta_{n}'\,\Big(\eta_{n}(1-\eta_{n})-\frac{\eta_{n}'}{2}\Big)\geq0 .\label{eq:bk-d3}
\end{align}
\end{theorem}
{\it Proof.}
By \eqref{eq:bk-m1} for $a=2$ and $2\,\mathrm{Re}(z^{2})=\mathsf{x}^{2}-\mathsf{y}^{2}$ (both sides being zero for $n=1$, where $1-\eta_{1}-\eta_{1}'=0$),
\begin{align*}
\langle\mathsf{X}_{n}^{2}\rangle&=\frac12\Big(\langle(\mathsf{A}_{z})^{2}\rangle+\langle(\mathsf{A}_{\bar{z}})^{2}\rangle+\langle\mathsf{A}_{z}\mathsf{A}_{\bar{z}}\rangle+\langle\mathsf{A}_{\bar{z}}\mathsf{A}_{z}\rangle\Big)\\
&=\frac12\Big((\mathsf{x}^{2}-\mathsf{y}^{2})(1-\eta_{n}-\eta_{n}')+\mathcal{G}_{n}(u)+u(1-\eta_{n})\Big)\\
&=\mathcal{W}_{n}(u)+u(1-\eta_{n})+\frac{\mathsf{x}^{2}-\mathsf{y}^{2}}{2}\,(1-\eta_{n})-\frac{\mathsf{x}^{2}-\mathsf{y}^{2}}{2}\,\eta_{n}'\\
&=\mathcal{W}_{n}(u)+\mathsf{x}^{2}(1-\eta_{n})-\frac{\mathsf{x}^{2}-\mathsf{y}^{2}}{2}\,\eta_{n}',
\end{align*}
since $u+\frac{\mathsf{x}^{2}-\mathsf{y}^{2}}{2}=\mathsf{x}^{2}$. Subtract $\langle\mathsf{X}_{n}\rangle^{2}=\mathsf{x}^{2}(1-\eta_{n})^{2}$, with $(1-\eta_{n})-(1-\eta_{n})^{2}=\eta_{n}(1-\eta_{n})$. For $\mathsf{Y}_{n}$, the first two terms change sign, which exchanges $\mathsf{x}$ and $\mathsf{y}$. Set $e=\eta_{n}(1-\eta_{n})$, $d=\frac{\mathsf{x}^{2}-\mathsf{y}^{2}}{2}\eta_{n}'$ and $\mathcal{W}=\mathcal{W}_{n}(u)$. By \eqref{eq:bk-m4}, $\frac14|\langle[\mathsf{X}_{n},\mathsf{Y}_{n}]\rangle|^{2}=\mathcal{W}^{2}$, and
\begin{align*}
(\mathcal{W}+\mathsf{x}^{2}e-d)(\mathcal{W}+\mathsf{y}^{2}e+d)-\mathcal{W}^{2}&=\mathcal{W}\,(\mathsf{x}^{2}+\mathsf{y}^{2})\,e+\mathsf{x}^{2}\mathsf{y}^{2}e^{2}+(\mathsf{x}^{2}-\mathsf{y}^{2})\,e\,d-d^{2}\\
&=2u\,e\,\mathcal{W}+\mathsf{x}^{2}\mathsf{y}^{2}e^{2}+\frac{(\mathsf{x}^{2}-\mathsf{y}^{2})^{2}}{2}\,\eta_{n}'\Big(e-\frac{\eta_{n}'}{2}\Big) .
\end{align*}
Positivity is Robertson's inequality \cite{Robertson1929}. \hfill\(\Box\)

A state is called intelligent when it achieves equality in the uncertainty relation \cite{Aragone1974}. The defect \eqref{eq:bk-d3} is exact. Each of its terms contains $\eta_{n}$ or $\eta_{n}'$, the probabilities of a full or almost full gas, so that the coherent state is intelligent up to this boundary effect. It is exactly so at $z=0$, and Theorem~\ref{thm:bk-lim} will show that it is so for every $z$ in the bosonic limit, in agreement with \cite{LankpetreAremuaBukweliAdewi2026}.

\begin{theorem}[Bosonic limit]\label{thm:bk-lim}
Suppose $\Hphi$, $k\in\mathbb{N}\cup\{0\}$, $v\in\mathbb{C}$, and set $U=|v|^{2}$, $z=\sqrt{1-\fq}\,v$. Then
\begin{align}
\lim_{n\to\infty}\frac{\lambda_{n,k+1}}{\sqrt{1-\fq}}&=\phi_{2}^{-\frac k2}\sqrt{\pn{k+1}}=:\lambda_{\infty,k+1},\label{eq:bk-l1}\\
\lambda_{\infty,k+1}^{2}-\fq^{-1}\lambda_{\infty,k}^{2}&=1,\qquad \lambda_{\infty,k+1}^{2}-\lambda_{\infty,k}^{2}=\fq^{-k},\nn\\
\lim_{n\to\infty}\frac{\langle\mathsf{A}_{z}\rangle}{\sqrt{1-\fq}}&=v,\qquad \lim_{n\to\infty}\frac{\mathcal{G}_{n}(|z|^{2})}{1-\fq}=1+\frac{U}{\fq},\label{eq:bk-l2}\\
\lim_{n\to\infty}\frac{(\Delta\mathsf{X}_{n})^{2}}{1-\fq}&=\lim_{n\to\infty}\frac{(\Delta\mathsf{Y}_{n})^{2}}{1-\fq}=\lim_{n\to\infty}\frac{\big|\langle[\mathsf{X}_{n},\mathsf{Y}_{n}]\rangle\big|}{2\,(1-\fq)}=\frac12\bigg(1+\frac{\phi_{1}-\phi_{2}}{\phi_{2}}\,U\bigg) .\label{eq:bk-l3}
\end{align}
\end{theorem}
{\it Proof.}
When $n\to\infty$, $\lambda_{n,k+1}^{2}=\fq^{-k}(1-\fq^{k+1})/(1-\fq^{n-k})\to\fq^{-k}(1-\fq^{k+1})$, and
\begin{align*}
\fq^{-k}\,[k+1]_{\fq}&=\frac{\phi_{1}^{k}}{\phi_{2}^{k}}\,\phi_{1}^{-k}\,\pn{k+1}=\phi_{2}^{-k}\,\pn{k+1},\\
\fq^{-k}[k+1]_{\fq}-\fq^{-1}\fq^{1-k}[k]_{\fq}&=\fq^{-k}\big([k+1]_{\fq}-[k]_{\fq}\big)=1,\\
\fq^{-k}[k+1]_{\fq}-\fq^{1-k}[k]_{\fq}&=\fq^{-k}\big([k+1]_{\fq}-\fq\,[k]_{\fq}\big)=\fq^{-k} .
\end{align*}
With $V=(1-\fq)U=|z|^{2}$, $b^{(2)}_{n,V}(k)=\fq^{\binom k2}\qbins{n}{k}V^{k}/(-V;\fq)_{n}\leq\fq^{\binom k2}V^{k}/(\fq;\fq)_{\infty}$, so that $\eta_{n}\to0$ and $\eta_{n}'\to0$. For $k\leq n-1$, $\lambda_{n,k+1}^{2}\leq\fq^{-k}/(1-\fq)$, and the series $\sum_{k}\fq^{\binom k2-k}V^{k}$ converges. Dominated convergence gives
\begin{align*}
\lim_{n\to\infty}\mathcal{G}_{n}(V)&=\frac{1}{(-V;\fq)_{\infty}}\sum_{k\geq0}\frac{\fq^{\binom k2}V^{k}}{(\fq;\fq)_{k}}\,\big(\fq^{-k}-\fq\big)
=\frac{(-V/\fq;\fq)_{\infty}-\fq\,(-V;\fq)_{\infty}}{(-V;\fq)_{\infty}}\\
&=1+\frac{V}{\fq}-\fq=(1-\fq)\Big(1+\frac{U}{\fq}\Big),
\end{align*}
by Euler's identity $\sum_{k}\fq^{\binom k2}t^{k}/(\fq;\fq)_{k}=(-t;\fq)_{\infty}$ and $(-V/\fq;\fq)_{\infty}=(1+V/\fq)(-V;\fq)_{\infty}$. Finally, $\mathcal{W}_{n}(V)/(1-\fq)\to\frac12\big(1+U/\fq-U\big)$, $\frac1\fq-1=\frac{\phi_{1}-\phi_{2}}{\phi_{2}}$, and the other terms of \eqref{eq:bk-d1} and \eqref{eq:bk-d2} tend to $0$. \hfill\(\Box\)

\begin{remark}\label{rem:bk-moments}
The limiting states of \eqref{eq:bl2} have coefficients $\phi_{2}^{\frac12\binom k2}v^{k}/\sqrt{\pf{k}}$, up to normalization. A measure $\nu$ that resolves the identity for these states must therefore satisfy the moment condition
\begin{align*}
\int\frac{|v|^{2k}}{\mathrm{Exp}_{\mathcal{R}(p,q)}(|v|^{2})}\,d\nu(v)&=\phi_{2}^{-\binom k2}\,\pf{k},\qquad k\in\mathbb{N}\cup\{0\},
\end{align*}
and the coefficients of $\mathsf{A}_{v}$ are then $\phi_{2}^{\frac12\binom k2+\frac12\binom{k+1}{2}-\binom{k+1}{2}}\,\pf{k+1}/\sqrt{\pf{k}\,\pf{k+1}}=\phi_{2}^{-\frac k2}\sqrt{\pn{k+1}}$, in agreement with \eqref{eq:bk-l1}. The relation $\lambda_{\infty,k+1}^{2}-\fq^{-1}\lambda_{\infty,k}^{2}=1$ is that of a deformed oscillator with base $\fq^{-1}$.
\end{remark}

We turn to the hypergeometric representations.

\begin{theorem}[Berezin transform]\label{thm:bk-hyp}
Suppose $\Hphi$, $n\in\mathbb{N}$, $m,r\in\mathbb{N}\cup\{0\}$, $r\leq m$, $z,z'\in\mathbb{C}$, $x,y>0$, $s=x+y$, and set $\mathfrak{c}_{m,r}:=\fq^{-\binom r2}\frac{(\fq;\fq)_{r}\,(\fq^{n+1};\fq)_{m-r}}{(\fq^{n+2};\fq)_{m}}$ and $\mathcal{D}:=\sqrt{(1\oplus|z'|^{2})^{n}_{\mathcal{R}(p,q)}(1\oplus|z|^{2})^{n}_{\mathcal{R}(p,q)}}$. Then
\begin{align}
\bra{z'}\,\mathsf{A}_{\mathsf{f}^{(m)}_{r,r}}\,\ket{z}&=\frac{\phi_{1}^{\binom n2}\,\mathfrak{c}_{m,r}}{\mathcal{D}}\;\Rhyp{3}{2}{-n,\,-n,\,r+1}{1,\,r-n-m}{-\phi_{1}\,\phi_{2}^{\,n-m}\,\bar{z}'z},\label{eq:bk-h1}\\
\check{\mathsf{f}}^{(m)}_{r,r}(z)&=\mathfrak{c}_{m,r}\;\frac{\Rhyp{3}{2}{-n,\,-n,\,r+1}{1,\,r-n-m}{-\phi_{1}\,\phi_{2}^{\,n-m}\,|z|^{2}}}{\Rhyp{1}{0}{-n}{\text{---}}{-\phi_{1}\,\phi_{2}^{\,n}\,|z|^{2}}},\label{eq:bk-h2}\\
\mathrm{Tr}\big(\rho_{n;x,y}\,\mathsf{A}_{\mathsf{f}^{(m)}_{r,r}}\big)&=\mathfrak{c}_{m,r}\,\phi_{1}^{nx}\,\frac{\Pch{\pn{y}}{n}}{\Pch{\pn{s}}{n}}\;\Rhyp{4}{3}{-n,\,-n,\,x,\,r+1}{1,\,1-n-y,\,r-n-m}{\phi_{1}^{1-s}\,\phi_{2}^{1-m}} .\label{eq:bk-h3}
\end{align}
\end{theorem}
{\it Proof.}
Write the coefficients of \eqref{eq:bk-el2} with shifted factorials of index $k$:
\begin{align*}
(\fq^{k+1};\fq)_{r}&=\frac{(\fq;\fq)_{k+r}}{(\fq;\fq)_{k}}=(\fq;\fq)_{r}\,\frac{(\fq^{r+1};\fq)_{k}}{(\fq;\fq)_{k}},\\
(\fq^{n-k+1};\fq)_{m-r}&=\frac{(\fq;\fq)_{n+m-r-k}}{(\fq;\fq)_{n-k}}
=\frac{(\fq;\fq)_{n+m-r}}{(\fq;\fq)_{n}}\,\frac{(\fq^{-n};\fq)_{k}}{(\fq^{r-n-m};\fq)_{k}}\,\fq^{nk-(n+m-r)k}\\
&=(\fq^{n+1};\fq)_{m-r}\,\frac{(\fq^{-n};\fq)_{k}}{(\fq^{r-n-m};\fq)_{k}}\,\fq^{-(m-r)k},
\end{align*}
where $(\fq;\fq)_{N-k}=(-1)^{k}\fq^{\binom k2-Nk}(\fq;\fq)_{N}/(\fq^{-N};\fq)_{k}$ was used. Hence
\begin{align}
\DB{n}{k}\mathsf{A}_{\mathsf{f}^{(m)}_{r,r}}\DS{n}{k}&=\mathfrak{c}_{m,r}\,\frac{(\fq^{r+1};\fq)_{k}\,(\fq^{-n};\fq)_{k}}{(\fq;\fq)_{k}\,(\fq^{r-n-m};\fq)_{k}}\,\fq^{-mk} .\label{eq:bk-h4}
\end{align}
The product with \eqref{eq:hB-ww} and with $(\bar{z}'z)^{k}$, summed over $k$, is
\begin{align*}
\mathcal{D}\,\bra{z'}\mathsf{A}_{\mathsf{f}^{(m)}_{r,r}}\ket{z}&=\phi_{1}^{\binom n2}\,\mathfrak{c}_{m,r}\sum_{k=0}^{n}\frac{(\fq^{-n};\fq)_{k}^{2}\,(\fq^{r+1};\fq)_{k}}{(\fq;\fq)_{k}\,(\fq^{r-n-m};\fq)_{k}}\,\frac{\big(-\fq^{n-m}\,\bar{z}'z\big)^{k}}{(\fq;\fq)_{k}}\\
&=\phi_{1}^{\binom n2}\,\mathfrak{c}_{m,r}\;\qhyp{3}{2}{\fq^{-n},\,\fq^{-n},\,\fq^{r+1}}{\fq,\,\fq^{r-n-m}}{-\fq^{n-m}\,\bar{z}'z} .
\end{align*}
In \eqref{eq:hB-conv}, the difference of the sums of parameters minus $1$ is $(-2n+r+1)-(1+r-n-m)-1=m-n-1$, and $\phi_{1}^{n-m+1}\,\fq^{n-m}=\phi_{1}\,\phi_{2}^{n-m}$, whence \eqref{eq:bk-h1}. For $z'=z$, divide by $(1\oplus|z|^{2})^{n}_{\mathcal{R}(p,q)}$, written with \eqref{eq:hB-K}. For the trace, the product of \eqref{eq:bk-h4} and \eqref{eq:hB-pi} gives
\begin{align*}
\sum_{k=0}^{n}\pi_{n;x,y}(k)\,\DB{n}{k}\mathsf{A}_{\mathsf{f}^{(m)}_{r,r}}\DS{n}{k}&=\mathfrak{c}_{m,r}\,\frac{(\fq^{y};\fq)_{n}}{(\fq^{s};\fq)_{n}}\sum_{k=0}^{n}\frac{(\fq^{-n};\fq)_{k}^{2}\,(\fq^{x};\fq)_{k}\,(\fq^{r+1};\fq)_{k}}{(\fq;\fq)_{k}\,(\fq^{1-n-y};\fq)_{k}\,(\fq^{r-n-m};\fq)_{k}}\,\frac{\fq^{(1-m)k}}{(\fq;\fq)_{k}},
\end{align*}
the exponent is $(-2n+x+r+1)-(1+1-n-y+r-n-m)-1=s+m-2$, and $\phi_{1}^{2-m-s}\,\fq^{1-m}=\phi_{1}^{1-s}\,\phi_{2}^{1-m}$. \hfill\(\Box\)

Quantization thus adds a single parameter in the numerator, $r+1$, and a single one in the denominator, $r-n-m$. For $m=r=0$, these two parameters are $1$ and $-n$: they cancel, and \eqref{eq:bk-h1} gives back the kernel \eqref{eq:hB-K}.

\begin{corollary}[Transforms of the bounded coordinates]\label{cor:bk-spinmean}
Suppose $\Hphi$, $n\in\mathbb{N}$, $z\in\mathbb{C}$ and $u=|z|^{2}$. Then
\begin{align}
\check{\mathsf{f}}^{(1)}_{1,0}(z)&=\frac{[n]_{\fq}}{[n+2]_{\fq}}\;\frac{z}{1+\fq^{n-1}|z|^{2}},\label{eq:bk-sm1}\\
\check{\mathsf{f}}^{(1)}_{0,0}(z)&=\frac{[n+1]_{\fq}+\fq^{n-1}|z|^{2}}{[n+2]_{\fq}\,\big(1+\fq^{n-1}|z|^{2}\big)},\qquad
\check{\mathsf{f}}^{(1)}_{1,1}(z)=\frac{1+\fq^{-1}[n+1]_{\fq}\,|z|^{2}}{[n+2]_{\fq}\,\big(1+\fq^{n-1}|z|^{2}\big)} .\label{eq:bk-sm2}
\end{align}
\end{corollary}
{\it Proof.}
The matrix elements in the proof of Theorem~\ref{thm:bk-spin} are $\lambda_{n,k+1}[n-k]_{\fq}/[n+2]_{\fq}$, and $\ww_{n,k}\,\ww_{n,k+1}\,\lambda_{n,k+1}=\ww_{n,k}^{2}$. With $[n-k]_{\fq}\qbins{n}{k}=[n]_{\fq}\qbins{n-1}{k}$,
\begin{align*}
\check{\mathsf{f}}^{(1)}_{1,0}(z)&=\sum_{k=0}^{n-1}\frac{\ww_{n,k}\,\ww_{n,k+1}\,\bar{z}^{\,k}z^{k+1}}{(1\oplus u)^{n}_{\mathcal{R}(p,q)}}\,\lambda_{n,k+1}\,\frac{[n-k]_{\fq}}{[n+2]_{\fq}}
=\frac{z}{[n+2]_{\fq}}\sum_{k=0}^{n-1}\frac{\fq^{\binom k2}\,u^{k}}{(-u;\fq)_{n}}\,\qbin{n}{k}\,[n-k]_{\fq}\\
&=\frac{z\,[n]_{\fq}}{[n+2]_{\fq}\,(-u;\fq)_{n}}\sum_{k=0}^{n-1}\fq^{\binom k2}\,\qbin{n-1}{k}\,u^{k}=\frac{z\,[n]_{\fq}}{[n+2]_{\fq}}\,\frac{(-u;\fq)_{n-1}}{(-u;\fq)_{n}} .
\end{align*}
Since $[n+1-k]_{\fq}=1+\fq\,[n-k]_{\fq}$, \eqref{eq:bk-s2} gives
\begin{align*}
\check{\mathsf{f}}^{(1)}_{0,0}(z)&=\frac{1}{[n+2]_{\fq}}\bigg(1+\frac{\fq\,[n]_{\fq}}{1+\fq^{n-1}u}\bigg)=\frac{[n+1]_{\fq}+\fq^{n-1}u}{[n+2]_{\fq}\,(1+\fq^{n-1}u)} .
\end{align*}
Finally, \eqref{eq:bk-s2} and $\langle\fq^{-\SN}\rangle=(-u/\fq;\fq)_{n}/(-u;\fq)_{n}=(1+u/\fq)/(1+\fq^{n-1}u)$ give
\begin{align*}
\check{\mathsf{f}}^{(1)}_{1,1}(z)&=\frac{\langle\fq^{-\SN}\rangle-\fq}{1-\fq^{n+2}}=\frac{1+\frac u\fq-\fq-\fq^{n}u}{(1-\fq^{n+2})\,(1+\fq^{n-1}u)}
=\frac{(1-\fq)+\frac u\fq\,(1-\fq^{n+1})}{(1-\fq^{n+2})\,(1+\fq^{n-1}u)} .
\end{align*}
\hfill\(\Box\)

The Berezin transform thus preserves the form of the three bounded coordinates: it replaces $\fq^{n+1}$ by $\fq^{n-1}$ in the denominator, and contracts the first one in the ratio $[n]_{\fq}/[n+2]_{\fq}$.

\begin{theorem}[Series of the mean values]\label{thm:bk-G}
Suppose $\Hphi$, $n\in\mathbb{N}$, $1\leq a\leq n$, $z\in\mathbb{C}\setminus\{0\}$ and $u=|z|^{2}$. Then
\begin{align}
\langle\mathsf{A}_{z^{a}}\rangle&=z^{a}\left(1-b^{(2)}_{n,u}(n-a+1)\;\Rhyp{2}{1}{1-a,\,1}{n-a+2}{-\phi_{1}\,\phi_{2}^{\,n}\,u}\right),\label{eq:bk-g1}\\
\mathcal{G}_{n}(u)&=\phi_{2}^{\,1-n}\,\pn{n}\;\eta_{n}'\;\Rhyp{4}{3}{1-n,\,1-n,\,1,\,1}{2,\,2,\,-n}{-\frac{\phi_{1}^{\,n}\,\phi_{2}}{u}} .\label{eq:bk-g2}
\end{align}
\end{theorem}
{\it Proof.}
Set $K=n-a+1$, so that $1-\sum_{k=0}^{n-a}b^{(2)}_{n,u}(k)=\sum_{i=0}^{a-1}b^{(2)}_{n,u}(K+i)$. With $\binom{K+i}{2}=\binom K2+Ki+\binom i2$,
\begin{align*}
\frac{b^{(2)}_{n,u}(K+i)}{b^{(2)}_{n,u}(K)}&=\fq^{Ki+\binom i2}\,u^{i}\,\frac{(\fq;\fq)_{K}\,(\fq;\fq)_{n-K}}{(\fq;\fq)_{K+i}\,(\fq;\fq)_{n-K-i}}
=\fq^{Ki+\binom i2}\,u^{i}\,\frac{(-1)^{i}\,\fq^{(n-K)i-\binom i2}\,(\fq^{K-n};\fq)_{i}}{(\fq^{K+1};\fq)_{i}}\\
&=\frac{(\fq^{1-a};\fq)_{i}\,(\fq;\fq)_{i}}{(\fq^{n-a+2};\fq)_{i}}\,\frac{(-\fq^{n}u)^{i}}{(\fq;\fq)_{i}} .
\end{align*}
For \eqref{eq:bk-g2}, set $k=n-1-i$, $0\leq i\leq n-1$. With $\binom{n-1-i}{2}=\binom{n-1}{2}-(n-1)i+\binom i2+i$,
\begin{align*}
\frac{b^{(2)}_{n,u}(n-1-i)}{b^{(2)}_{n,u}(n-1)}&=\fq^{-(n-1)i+\binom i2+i}\,u^{-i}\,\frac{(\fq;\fq)_{1}\,(\fq;\fq)_{n-1}}{(\fq;\fq)_{i+1}\,(\fq;\fq)_{n-1-i}}\\
&=\fq^{-(n-1)i+\binom i2+i}\,u^{-i}\,\frac{(-1)^{i}\,\fq^{(n-1)i-\binom i2}\,(\fq^{1-n};\fq)_{i}}{(\fq^{2};\fq)_{i}}
=\frac{(\fq^{1-n};\fq)_{i}}{(\fq^{2};\fq)_{i}}\,\Big(-\frac{\fq}{u}\Big)^{i},\\
\lambda_{n,n-i}^{2}&=\fq^{1-n+i}\,\frac{[n-i]_{\fq}}{[i+1]_{\fq}}=\fq^{1-n+i}\,[n]_{\fq}\,\frac{\fq^{-i}\,(\fq^{1-n};\fq)_{i}}{(\fq^{-n};\fq)_{i}}\,\frac{(\fq;\fq)_{i}}{(\fq^{2};\fq)_{i}},
\end{align*}
so that
\begin{align*}
\mathcal{G}_{n}(u)&=\fq^{1-n}\,[n]_{\fq}\;\eta_{n}'\sum_{i=0}^{n-1}\frac{(\fq^{1-n};\fq)_{i}^{2}\,(\fq;\fq)_{i}^{2}}{(\fq^{2};\fq)_{i}^{2}\,(\fq^{-n};\fq)_{i}}\,\frac{(-\fq/u)^{i}}{(\fq;\fq)_{i}} .
\end{align*}
One has $\fq^{1-n}[n]_{\fq}=\phi_{2}^{1-n}\pn{n}$. In \eqref{eq:hB-conv}, the exponent is $(2-a)-(n-a+2)-1=-n-1$ for the first series, and $(4-2n)-(4-n)-1=-n-1$ for the second. Hence $\phi_{1}^{n+1}\fq^{n}=\phi_{1}\phi_{2}^{n}$ and $\phi_{1}^{n+1}\fq=\phi_{1}^{n}\phi_{2}$. \hfill\(\Box\)

The dispersions \eqref{eq:bk-d1} and \eqref{eq:bk-d2} are thus entirely explicit: they contain only $\eta_{n}$, $\eta_{n}'$ and the ${}_{4}\phi_{3}$ series of \eqref{eq:bk-g2}. The position operator $\mathsf{X}_{n}$ quantizes an unbounded function. Its bounded version has a computable spectrum, with $\fq-$orthogonal polynomials as eigenvectors.

\begin{theorem}[Spectrum of the bounded position]\label{thm:bk-pos}
Suppose $\Hphi$, $n\in\mathbb{N}$, $0\leq j,k\leq n$, and set
\begin{align}
\mathsf{B}_{n}&:=[n+2]_{\fq}\,\mathsf{A}_{\frac{z+\bar{z}}{1+\fq^{n+1}|z|^{2}}}=\phi_{1}^{\frac{1-n}{2}}\Big(\fq^{-\frac{\SN}{2}}\,\SM+\SP\,\fq^{-\frac{\SN}{2}}\Big),\label{eq:bk-b1}\\
\mathsf{c}_{k}(j)&:=(-1)^{k}\,\fq^{\frac12\binom k2-\frac{k(n-1)}{2}}\,\qbin{n}{k}^{\frac12}\;\qhyp{3}{1}{\fq^{-k},\,\fq^{-j},\,-\fq^{j-n}}{\fq^{-n}}{-\fq^{k}} .\label{eq:bk-b2}
\end{align}
Then the spectrum of $\mathsf{B}_{n}$ is simple, and consists of the $n+1$ numbers
\begin{align}
x_{j}&=\frac{\fq^{\frac n2-j}-\fq^{j-\frac n2}}{\fq^{-\frac12}-\fq^{\frac12}}=\frac{\sinh\big((j-\frac n2)\beta\delta\big)}{\sinh\big(\frac{\beta\delta}{2}\big)},\qquad
\mathsf{B}_{n}\,\ket{x_{j}}=x_{j}\,\ket{x_{j}},\qquad \braket{D_{n,k}}{x_{j}}=\sqrt{\mathsf{m}_{j}}\;\mathsf{c}_{k}(j),\label{eq:bk-b3}\\
\mathsf{m}_{j}&=\qbin{n}{j}\,\fq^{\binom j2-j(n-j)}\,\frac{1+\fq^{2j-n}}{(-\fq^{j-n};\fq)_{n+1}},\qquad
\sum_{j=0}^{n}\mathsf{m}_{j}\,\mathsf{c}_{k}(j)\,\mathsf{c}_{k'}(j)=\delta_{kk'} .\label{eq:bk-b4}
\end{align}
\end{theorem}
{\it Proof.}
Relation \eqref{eq:bk-b1} is \eqref{eq:bk-s1}. By the proof of Theorem~\ref{thm:bk-spin}, $\mathsf{B}_{n}$ is the Jacobi matrix with off-diagonal coefficients $\alpha_{k}:=\DB{n}{k-1}\mathsf{B}_{n}\DS{n}{k}=\fq^{-\frac{k-1}{2}}\sqrt{[k]_{\fq}[n-k+1]_{\fq}}$, $1\leq k\leq n$, and zero diagonal. Set $Q=\fq^{-1}$ and
\begin{align*}
\mathsf{k}_{k}(j)&:=\sum_{i=0}^{k}\frac{(Q^{-k};Q)_{i}\,(Q^{-j};Q)_{i}\,(-Q^{j-n};Q)_{i}}{(Q^{-n};Q)_{i}\,(Q;Q)_{i}}\,Q^{i} .
\end{align*}
With $(\alpha;\fq^{-1})_{i}=(\alpha^{-1};\fq)_{i}(-\alpha)^{i}\fq^{-\binom i2}$, the general term becomes
\begin{align*}
&\frac{(\fq^{-k};\fq)_{i}(\fq^{-j};\fq)_{i}(-\fq^{j-n};\fq)_{i}}{(\fq^{-n};\fq)_{i}(\fq;\fq)_{i}}\,\frac{(-\fq^{k})^{i}(-\fq^{j})^{i}(\fq^{n-j})^{i}\,\fq^{-3\binom i2}}{(-\fq^{n})^{i}(-\fq^{-1})^{i}\,\fq^{-2\binom i2}}\,\fq^{-i}
=\frac{(\fq^{-k};\fq)_{i}(\fq^{-j};\fq)_{i}(-\fq^{j-n};\fq)_{i}}{(\fq^{-n};\fq)_{i}(\fq;\fq)_{i}}\,\fq^{ki-\binom i2},
\end{align*}
so that $\mathsf{k}_{k}(j)$ is the ${}_{3}\phi_{1}$ series of \eqref{eq:bk-b2}. It is a dual $\fq-$Krawtchouk polynomial with base $Q$ and parameter $-1$. Its recurrence relation \cite{KoekoekLeskySwarttouw2010}, a rational identity in the base, is
\begin{align*}
\big(Q^{-j}-Q^{j-n}\big)\,\mathsf{k}_{k}(j)&=\big(1-Q^{k-n}\big)\,\mathsf{k}_{k+1}(j)-Q^{-n}\big(1-Q^{k}\big)\,\mathsf{k}_{k-1}(j),\\
\big(\fq^{j}-\fq^{n-j}\big)\,\mathsf{k}_{k}(j)&=\big(1-\fq^{n-k}\big)\,\mathsf{k}_{k+1}(j)+\fq^{n-k}\big(1-\fq^{k}\big)\,\mathsf{k}_{k-1}(j) .
\end{align*}
Set $\sigma_{k}=\fq^{\frac12\binom k2-\frac{k(n-1)}{2}}\qbins{n}{k}^{\frac12}$, so that $\mathsf{c}_{k}=(-1)^{k}\sigma_{k}\mathsf{k}_{k}$ and $\frac{\sigma_{k+1}}{\sigma_{k}}=\fq^{\frac{k-n+1}{2}}\Big(\frac{[n-k]_{\fq}}{[k+1]_{\fq}}\Big)^{\frac12}$. Since $x_{j}=-\fq^{\frac{1-n}{2}}(\fq^{j}-\fq^{n-j})/(1-\fq)$,
\begin{align*}
x_{j}\,\mathsf{c}_{k}(j)&=\fq^{\frac{1-n}{2}}\bigg([n-k]_{\fq}\,\frac{\sigma_{k}}{\sigma_{k+1}}\,\mathsf{c}_{k+1}(j)+\fq^{n-k}\,[k]_{\fq}\,\frac{\sigma_{k}}{\sigma_{k-1}}\,\mathsf{c}_{k-1}(j)\bigg)\\
&=\fq^{-\frac k2}\sqrt{[k+1]_{\fq}[n-k]_{\fq}}\;\mathsf{c}_{k+1}(j)+\fq^{\frac{1-k}{2}}\sqrt{[k]_{\fq}[n-k+1]_{\fq}}\;\mathsf{c}_{k-1}(j)\\
&=\alpha_{k+1}\,\mathsf{c}_{k+1}(j)+\alpha_{k}\,\mathsf{c}_{k-1}(j),
\end{align*}
the first term being zero for $k=n$ and the second for $k=0$. Hence $\big(\mathsf{c}_{k}(j)\big)_{0\leq k\leq n}$ is an eigenvector, nonzero since $\mathsf{c}_{0}(j)=1$. The $x_{j}$ are strictly increasing in $j$, whence a simple spectrum, and since the matrix is real symmetric, the vectors are orthogonal. It remains to compute their norms. Let $\mathsf{c}_{k}(x)$ be the sequence of polynomials defined by the same recurrence, $\mathsf{c}_{0}=1$, and $\Pi(x):=\alpha_{1}\cdots\alpha_{n}\,\big(x\,\mathsf{c}_{n}(x)-\alpha_{n}\mathsf{c}_{n-1}(x)\big)=\prod_{i=0}^{n}(x-x_{i})$. The Christoffel-Darboux formula gives
\begin{align*}
\sum_{k=0}^{n}\mathsf{c}_{k}(j)^{2}&=\frac{\mathsf{c}_{n}(j)\,\Pi'(x_{j})}{\alpha_{1}\cdots\alpha_{n}},\qquad
\alpha_{1}\cdots\alpha_{n}=\fq^{-\frac12\binom n2}\,\frac{(\fq;\fq)_{n}}{(1-\fq)^{n}} .
\end{align*}
For $k=n$, the parameters $\fq^{-n}$ cancel, and the Chu-Vandermonde formula ${}_{2}\phi_{0}\big(\fq^{-j},b;\text{---}\,|\,\fq;\fq^{j}/b\big)=b^{-j}$ \cite{GasperRahman} for $b=-\fq^{j-n}$ gives
\begin{align*}
\mathsf{c}_{n}(j)&=(-1)^{n}\,\fq^{\frac12\binom n2-\binom n2}\,(-1)^{j}\,\fq^{j(n-j)}=(-1)^{n+j}\,\fq^{-\frac12\binom n2+j(n-j)} .
\end{align*}
On the other hand, $x_{j}-x_{i}=\frac{\fq^{\frac12}}{1-\fq}\,\big(\fq^{\frac n2-j}-\fq^{\frac n2-i}\big)\big(1+\fq^{i+j-n}\big)$, so that
\begin{align*}
\Pi'(x_{j})&=\frac{\fq^{\frac n2}}{(1-\fq)^{n}}\prod_{i=0}^{j-1}\fq^{\frac n2-j}\big(1-\fq^{j-i}\big)\prod_{i=j+1}^{n}(-1)\,\fq^{\frac n2-i}\big(1-\fq^{i-j}\big)\prod_{\substack{i=0\\ i\neq j}}^{n}\big(1+\fq^{i+j-n}\big)\\
&=\frac{(-1)^{n-j}\,\fq^{e_{j}}}{(1-\fq)^{n}}\,(\fq;\fq)_{j}\,(\fq;\fq)_{n-j}\,\frac{(-\fq^{j-n};\fq)_{n+1}}{1+\fq^{2j-n}},\\
e_{j}&=\frac n2+j\Big(\frac n2-j\Big)+(n-j)\,\frac n2-\binom{n+1}{2}+\binom{j+1}{2}=-j^{2}+\frac{j(j+1)}{2}=-\binom j2 .
\end{align*}
Multiplying,
\begin{align*}
\sum_{k=0}^{n}\mathsf{c}_{k}(j)^{2}&=\fq^{j(n-j)-\binom j2}\,\frac{(\fq;\fq)_{j}\,(\fq;\fq)_{n-j}}{(\fq;\fq)_{n}}\,\frac{(-\fq^{j-n};\fq)_{n+1}}{1+\fq^{2j-n}}=\frac{1}{\mathsf{m}_{j}} .
\end{align*}
The matrix $\big(\sqrt{\mathsf{m}_{j}}\,\mathsf{c}_{k}(j)\big)_{k,j}$ is therefore orthogonal, and the relation in \eqref{eq:bk-b4} is the orthogonality of its rows. The hyperbolic sine form comes from $\fq=\mathrm{e}^{-\beta\delta}$. \hfill\(\Box\)

The number $\mathsf{m}_{j}$ is the probability of obtaining the value $x_{j}$ when $\mathsf{B}_{n}$ is measured on the empty chain $\DS{n}{0}$. When $\beta\delta\to0$, $x_{j}\to2j-n$, which is the spectrum of twice a component of spin $\left(\frac n2\right)$, and $\mathsf{m}_{j}\to2^{-n}\binom nj$. Quantization thus deforms an evenly spaced spectrum into one whose spacing grows away from the centre, without degeneracy.

\begin{proposition}[Gauged quantization]\label{prop:bk-gauge}
Suppose $\Hgauge$ and $n\in\mathbb{N}$. The map $f\mapsto\mathsf{A}_{f}$, the operators $\mathsf{X}_{n}$, $\mathsf{Y}_{n}$ and $\mathsf{B}_{n}$, the functions $\check{f}$ and $\mathcal{G}_{n}$, the dispersions and the spectrum $\{x_{j}\}$ depend on the deformations only through $\fq$. Relations \eqref{eq:bk-mom}--\eqref{eq:bk-z4}, \eqref{eq:bk-s2}, \eqref{eq:bk-c3}--\eqref{eq:bk-c4}, \eqref{eq:bk-m1}--\eqref{eq:bk-d3}, \eqref{eq:bk-l2}--\eqref{eq:bk-g1} and \eqref{eq:bk-b1}--\eqref{eq:bk-b4} are unchanged. Moreover, for $0\leq k\leq n-1$,
\begin{align}
\SM&=\phi_{1}^{-\frac{n+3}{2}}\,\frac{\pn{n+2}}{\pn{1}}\;\fq^{\frac{\SN}{2}}\,\mathsf{A}_{\frac{z}{1+\fq^{n+1}|z|^{2}}},\label{eq:bk-j0}\\
\mathsf{A}_{z}\,\DS{n}{k+1}&=\frac{\phi_{1}^{\frac{n-k-1}{2}}\,\phi_{2}^{-\frac{k}{2}}\,\pn{1}}{\pn{n-k}}\;\SM\,\DS{n}{k+1},\label{eq:bk-j1}\\
[\mathsf{A}_{z},\mathsf{A}_{\bar{z}}]\,\DS{n}{k}&=\frac{\phi_{1}^{\,n-k-1}}{\phi_{2}^{\,k}}\,\frac{\pn{1}\,\pn{n+1}}{\pn{n-k}\,\pn{n-k+1}}\;\DS{n}{k},\label{eq:bk-j2}\\
[\mathsf{A}_{z},\mathsf{A}_{\bar{z}}]\,\DS{n}{n}&=-\phi_{2}^{\,1-n}\,\frac{\pn{n}}{\pn{1}}\;\DS{n}{n},\nn\\
\mathcal{G}_{n}(u)&=\phi_{2}^{\,1-n}\,\frac{\pn{n}}{\pn{1}}\;\eta_{n}'\;\Rhyp{4}{3}{1-n,\,1-n,\,1,\,1}{2,\,2,\,-n}{-\frac{\phi_{1}^{\,n}\,\phi_{2}}{u}},\label{eq:bk-j3}\\
\lim_{n\to\infty}\frac{\lambda_{n,k+1}}{\sqrt{1-\fq}}&=\phi_{2}^{-\frac k2}\sqrt{\frac{\pn{k+1}}{\pn{1}}} .\nn
\end{align}
\end{proposition}
{\it Proof.}
The state $\ket{z}_{n}$ and the measure $\omega_{n}$ contain only $\fq$ (Propositions~\ref{prop:kernel-gauge} and~\ref{prop:tp-gauge}), hence so does $\mathsf{A}_{f}$. In \eqref{eq:bk-mom} and \eqref{eq:bk-mom0}, the factor $\phi_{1}^{-\binom n2}$ comes from $(1\oplus u)^{n}_{\mathcal{R}(p,q)}$, which does not contain $c$. The relations declared unchanged are of degree $0$ in the deformed numbers. In those of other degrees, replace $\pn{a}$ by $[a]_{\phi}=\pn{a}/\pn{1}$:
\begin{align*}
[n+2]_{\phi}&=\frac{\pn{n+2}}{\pn{1}},\qquad \frac{1}{[n-k]_{\phi}}=\frac{\pn{1}}{\pn{n-k}},\\
\frac{[n+1]_{\phi}}{[n-k]_{\phi}\,[n-k+1]_{\phi}}&=\frac{\pn{1}\,\pn{n+1}}{\pn{n-k}\,\pn{n-k+1}} .
\end{align*}
The operator $\SM$ contains only $\phi_{1}$ and $\phi_{2}$, and the general term of the series ${}_{r}F_{r-1}^{\mathcal{R}(p,q)}$ is of degree $0$. \hfill\(\Box\)

\medskip\noindent\textbf{Jagannathan-Srinivasa Rao deformation.}
For $0<q<p$, $\phi_{1}=p$, $\phi_{2}=q$ and $0\leq k\leq n-1$,
\begin{align*}
\mathsf{A}_{z}\,\DS{n}{k+1}&=\bigg(\frac{p^{\,n-k-1}}{q^{\,k}}\,\frac{[k+1]_{p,q}}{[n-k]_{p,q}}\bigg)^{\frac12}\DS{n}{k},\\
[\mathsf{A}_{z},\mathsf{A}_{\bar{z}}]\,\DS{n}{k}&=\frac{p^{\,n-k-1}}{q^{\,k}}\,\frac{[n+1]_{p,q}}{[n-k]_{p,q}\,[n-k+1]_{p,q}}\,\DS{n}{k},\\
\langle\mathsf{A}_{z}\rangle&=z\bigg(1-\prod_{i=0}^{n-1}\frac{|z|^{2}\,q^{i}}{p^{i}+|z|^{2}q^{i}}\bigg),\\
x_{j}&=\frac{\big(\frac pq\big)^{j-\frac n2}-\big(\frac qp\big)^{j-\frac n2}}{\big(\frac pq\big)^{\frac12}-\big(\frac qp\big)^{\frac12}}=(pq)^{\frac{n+1}{2}-j}\,[2j-n]_{p,q} .
\end{align*}

\medskip\noindent\textbf{Jackson's case.}
For $\phi_{1}=1$ and $\phi_{2}=q$,
\begin{align*}
\mathsf{A}_{z}\,\DS{n}{k+1}&=q^{-\frac k2}\bigg(\frac{1-q^{k+1}}{1-q^{n-k}}\bigg)^{\frac12}\DS{n}{k},\qquad
\mathcal{G}_{n}(u)=q^{1-n}\,[n]_{q}\;\eta_{n}'\;{}_{4}\phi_{3}\left(\begin{matrix}q^{1-n},\,q^{1-n},\,q,\,q\\ q^{2},\,q^{2},\,q^{-n}\end{matrix}\,\middle|\,q;\,-\frac qu\right),
\end{align*}
\begin{align*}
\check{\mathsf{f}}^{(m)}_{r,r}(z)&=\frac{q^{-\binom r2}\,(q;q)_{r}\,(q^{n+1};q)_{m-r}}{(q^{n+2};q)_{m}\,(-|z|^{2};q)_{n}}\;{}_{3}\phi_{2}\left(\begin{matrix}q^{-n},\,q^{-n},\,q^{r+1}\\ q,\,q^{r-n-m}\end{matrix}\,\middle|\,q;\,-q^{n-m}|z|^{2}\right) .
\end{align*}

\medskip\noindent\textbf{Deformations with ratio $pq$.}
For $pq<1$, the Chakrabarti-Jagannathan, generalized $q-$Quesne and Hounkonnou-Ngompe deformations have, by Proposition~\ref{prop:bk-gauge}, the same quantization. In particular,
\begin{align*}
\langle\mathsf{A}_{z}\rangle&=z\bigg(1-\prod_{i=0}^{n-1}\frac{(pq)^{i}|z|^{2}}{1+(pq)^{i}|z|^{2}}\bigg),\qquad
\lim_{n\to\infty}\frac{(\Delta\mathsf{X}_{n})^{2}}{1-pq}=\frac12\bigg(1+\frac{1-pq}{pq}\,|v|^{2}\bigg),\qquad z=\sqrt{1-pq}\;v .
\end{align*}
Only the normalization in \eqref{eq:bk-j0}, through the factor $\pn{1}$ and the powers of $\phi_{1}$, distinguishes the spin operators of these three deformations.

\section{Conclusion and open questions}\label{sec:II-concl}

The starting point was a chain of spins $\left(\frac{1}{2}\right)$ and its multiplet of deformed Dicke states, whose quantum symmetry and parent Hamiltonian we established (Theorems~\ref{thm:spin-alg} and~\ref{thm:parent}). We endowed it with coherent states, a measure drawn from the beta law of the second kind (Theorem~\ref{thm:omega}) and a reproducing kernel. The density operator of the beta mixture is a deformed Taylor expansion of the coherent projector (Theorem~\ref{thm:diag-rep}), and it is linked to the kernel in both directions (Theorem~\ref{thm:ker-rho}). The two-point operator $\rho_{n}(z,z')$ completes this construction. It gives up positivity, and gains two things: a reconstruction formula without angular integral, and a representation valid for all states, including those that the $P$ function cannot describe (Theorem~\ref{thm:tp-rec}). Its mean values extend the Fermi gas to complex fugacities, with poles at the zeros of the kernel. Hypergeometric series then arrange the objects by increasing complexity: ${}_{1}\phi_{0}$ for the kernel, ${}_{3}\phi_{2}$ for the density function, ${}_{4}\phi_{3}$ for the purity.

To the question raised, which of the correlations of the gas is entanglement, the answer can be read off classical data. Between two sites, the sign of a covariance settles the matter: negative at fixed particle number, it signals entanglement; zero at known fugacity, positive at fugacity drawn at random, it excludes it (Theorem~\ref{thm:entangle}). Between blocks, the boundary is that of a moment problem. The separable mixtures of Dicke states are those that a law of the fugacity can produce, and the threshold beyond which a mixture becomes entangled is explicit (Theorems~\ref{thm:hankel} and~\ref{thm:two-mix}). The entropies tell the same story. That of the gas given its particle number is exactly the coherence of the chain (Theorem~\ref{thm:coherence}). Even when separable, the state contains more mutual information than the measurement of the spins reveals, and the excess is the average entanglement of its components (Theorem~\ref{thm:excess}). The trace of the powers of the density operator gives the von Neumann entropy by ordinary differentiation and the deformed entropy by deformed differentiation (Theorem~\ref{thm:ent-dens}).

The Berezin-Klauder-Toeplitz quantization finally gives the beta measure a second use, that of producing observables. The functions $z$, $\bar{z}$ and $|z|^{2}$ divided by $1+\fq^{n+1}|z|^{2}$ have as quantized operators, up to explicit factors, the spin operators (Theorem~\ref{thm:bk-spin}). The function $z$ itself gives a lowering operator of which the coherent state is an eigenvector, except on the state where all spins are up. This single defect governs the rest: the mean value of the position is reduced by the factor $1-\eta_{n}$, where $\eta_{n}$ is the probability of a full gas, and the deviation from equality in the uncertainty relation is carried by $\eta_{n}$ and by the neighbouring probability $\eta_{n}'$ (Theorem~\ref{thm:bk-disp}). In the bosonic limit the defect disappears, and intelligent states are recovered (Theorem~\ref{thm:bk-lim}). The same hierarchy of series continues: ${}_{3}\phi_{2}$ for the Berezin transforms, ${}_{4}\phi_{3}$ for the dispersion, and dual $\fq-$Krawtchouk polynomials for the eigenvectors of the bounded position (Theorems~\ref{thm:bk-hyp}, \ref{thm:bk-G} and~\ref{thm:bk-pos}).

The scope of these results can be read in several fields. In quantum information, deciding separability is difficult in general. For this family, it suffices to examine two matrices of size close to $N/2$, whereas the space of $N$ spins has dimension $2^{N}$; the family can therefore serve as a benchmark for numerical methods. In analysis, the beta function of the second kind receives a new role, that of the measure of a space with reproducing kernel. In representation theory, the entanglement between blocks is read off the decomposition \eqref{eq:schmidt}, that is, off a coproduct rule. Finally, the two functions $\phi_{1}$ and $\phi_{2}$ are the jump rates of an exclusion dynamics (Theorem~\ref{thm:parent}). The limits are equally clear. The moment criterion concerns only states that are diagonal in the Dicke basis. The operator $\rho_{n}(z,z')$ applies beyond, but the complex density attached to it does not by itself supply a separability test. The interpretation as weak values remains formal: no measurement protocol is proposed here. As for the quantization, it is linear and reaches all operators, but a symbol of too high a degree must be divided by a factor of the type $(-\fq^{n+1}|z|^{2};\fq)_{m}$ for its coefficients to converge.

Several questions remain open. The first is the form that the separability criterion takes for an arbitrary state \eqref{eq:dr2}; the density $\mathcal{P}_{\rho}(z,z')$ of \eqref{eq:rc3} is a natural candidate for an answer, and the sign of the contravariant symbol is another. The growth of the limiting entropy \eqref{eq:durfee-S} as $\fq\to1^{-}$ should follow from the asymptotics of the ${}_{0}\phi_{1}$ series of \eqref{eq:hB-durf}. One may also seek to bring bosons and fermions together by means of the super-coherent states of \cite{LankpetreAremuaBukweliAdewi2026}, define the two-point operator there, quantize the two sectors together and compute the entropy of one given the other. In metrology, the metric \eqref{eq:met1} measures the fluctuations of the coherent states: it remains to know what advantage the deformed Dicke states and the superpositions $\ket{\Psi_{\chi}}$ give for estimating a phase, and how to prepare them on an XXZ chain. On the algebraic side, one would like to describe the entanglement between blocks directly by the coproduct of the Hopf structure, then to treat algebras of higher rank, where each site carries $d$ states instead of two, and to study the $\star$ product that the composition of operators induces on the covariant symbols. On the experimental side, on data from trapped atoms, the sign of the covariance \eqref{eq:concurrence} would suffice, within the model, to say whether a correlation comes from entanglement or from an imperfectly known fugacity; the implementation remains to be studied, as does the return to equilibrium of the exclusion process of Theorem~\ref{thm:parent} from a fugacity drawn at random. Two deformed integrals have thus become a measure on the plane, then an operator attached to two points of that plane, and then a rule that turns functions into observables. We hope that this construction will serve for other deformed special functions, to extract the states, the entanglement and the observables that they contain.

\end{document}